\documentclass[11pt,a4paper]{article}
\usepackage[T1]{fontenc}
\usepackage{lmodern}
\usepackage[margin=1in]{geometry}
\usepackage{amsmath,amssymb,amsthm,mathtools,physics}
\usepackage{microtype}
\usepackage{enumitem}
\usepackage{xcolor}
\usepackage{tikz}
\usepackage[colorlinks=true,linkcolor=purple,citecolor=gray!75!black,urlcolor=blue!55!black]{hyperref}
\usepackage[nameinlink,capitalize,noabbrev]{cleveref}
\usepackage{todonotes}
\usepackage{bbm}

\newtheorem{theorem}{Theorem}[section]
\newtheorem*{theorem*}{Informal theorem}
\newtheorem{lemma}[theorem]{Lemma}
\newtheorem{corollary}[theorem]{Corollary}

\theoremstyle{definition}
\newtheorem{definition}[theorem]{Definition}
\theoremstyle{remark}
\newtheorem{remark}[theorem]{Remark}
\numberwithin{equation}{section}
\AddToHook{env/lemma/begin}{\crefalias{theorem}{lemma}}
\AddToHook{env/corollary/begin}{\crefalias{theorem}{corollary}}
\AddToHook{env/proposition/begin}{\crefalias{theorem}{proposition}}
\AddToHook{env/definition/begin}{\crefalias{theorem}{definition}}
\AddToHook{env/remark/begin}{\crefalias{theorem}{remark}}

\DeclareMathOperator{\OPT}{OPT}
\DeclareMathOperator{\cost}{cost}
\DeclareMathOperator{\Law}{Law}
\DeclareMathOperator{\diam}{diam}
\DeclareMathOperator{\TV}{TV}
\DeclareMathOperator{\Var}{Var}

\DeclareMathOperator{\TWR}{twr}
\newcommand{\E}{\mathbb E}
\newcommand{\Prb}{\mathbb P}
\newcommand{\1}{\mathbbm 1}
\newcommand{\F}{\mathcal F}
\newcommand{\X}{\mathcal X}
\newcommand{\V}{\mathcal V}
\newcommand{\cA}{\mathcal A}
\newcommand{\cD}{\mathcal D}
\newcommand{\ind}{\mathbf 1}
\newcommand{\Tracker}{\textnormal{\textsc{Tracker}}}
\newcommand{\W}{W_1}
\newcommand{\eps}{\varepsilon}
\newcommand{\normtv}[1]{\left\lVert #1\right\rVert_{\TV}}
\newcommand{\pos}[1]{\left(#1\right)_+}
\setlist[enumerate]{itemsep=3pt,topsep=5pt}
\setlist[itemize]{itemsep=3pt,topsep=5pt}

\newcommand{\N}{\mathbb{N}}
\newcommand{\R}{\mathbb{R}}

\newcommand{\ALG}{\mathsf{ALG}}
\newcommand{\Pos}{\mathsf{Pos}}

\newcommand{\dc}{d_{\square}}

\newcommand{\cT}{\mathcal{T}}
\newcommand{\cP}{\mathcal{P}}
\newcommand{\cB}{\mathcal{B}}

\newcommand{\bB}{\mathbf{B}}

\DeclareMathOperator{\flipz}{flipz}

\title{A Competitive Algorithm for Generalized \texorpdfstring{$k$}{k}-Server\footnote{The presented result was discovered within the High-Energy TCS group at Bocconi \url{https://high-energy-tcs.github.io/}, who has produced its LEAN formalization in the beginning of November 2026 \url{https://palomar-registry.org/entry?id=PALOMAR-2026-11-03-000023&version=1}}}
\author{
Andrea Celli\footnote{Bocconi University, Milan, Italy},
Valerio Cini\footnotemark[2], 
Nemanja Dragani\'c\footnotemark[2],
Marek Eliáš\footnotemark[2],
Yichen Huang\footnote{Harvard University, Boston, USA},\\
Paul Lou\footnotemark[2],
Giulio Malavolta\footnotemark[2],
Emmanuela Orsini\footnotemark[2],
Laura Sanit\`a\footnotemark[2]
}
\date{}

\begin{document}
\maketitle

\begin{abstract}
In the generalized $k$-server problem, server $i$ moves in its own metric
space. At time $t$, a request $r_t=(r_t(1),\ldots,r_t(k))$ is served by
placing some server $i$ at $r_t(i)$. We prove that, on arbitrary finite coordinate metrics, there is
a deterministic online algorithm whose competitive ratio is a tower function with height proportional to $k$.
We give a lower bound showing that such a dependence on $k$ is necessary.
\end{abstract}
\setcounter{tocdepth}{2}
\tableofcontents \label{toc}
\section{Introduction}
\label{sec:intro}

The $k$-server problem, introduced by Manasse, McGeoch, and
Sleator~\cite{Manasse90}, is a classical problem in online algorithms.
We are given a metric space $M$ and initial positions
$s_1, \dotsc, s_k\in M$ for $k$ servers.
At each time step $t$, we receive a request $r_t\in M$ and we have
to choose one of the servers $i\in \{1,\dotsc, k\}$
and move it to $r_t$.
The requests arrive online: we must serve each request before learning
the next one.
The goal is to minimize the total distance travelled by the servers
over time.

The generalized $k$-server problem, introduced by Koutsoupias and
Taylor~\cite{KT04}, is a far-reaching generalization of $k$-server.
We are given $k$ metric spaces $M_1, \dotsc, M_k$,
each hosting a single server. Server $i$ starts at an initial position
$s_i \in M_i$.
At each time step $t$, we receive a request $r_t \in M_1 \times \dotsb \times M_k$
and we have to choose one server $i\in \{1, \dotsc, k\}$ and move
it to the position $r_t(i)\in M_i$.
The goal is again to minimize the total distance traveled by the servers.

The classical $k$-server problem on a metric space $M$ is the special case
where $M_1 = \dotsb = M_k = M$ and all coordinates of each request are equal,
i.e., $r_t(1)=\dotsb = r_t(k)$.
While the classical problem is well understood,
see~\cite{borodin-el-yaniv,Koutsoupias-survey}, much less is known about
generalized $k$-server.%
\footnote{We consider the recent results by Bienkowski \cite{bienkowski26}
and Mahrebi and Zhang \cite{maghrebi26} concurrent to our work.}
Before this work, competitive ratios depending only
on $k$ were known for $k=2$ on arbitrary metric spaces~\cite{SS06}, and
for arbitrary $k$ when each metric space is uniform \cite{BEKN18,BJS19,BMC26}.

\subsection{Previous work}

\paragraph{The classical $k$-server problem.}
Manasse, McGeoch, and Sleator~\cite{Manasse90} showed that no deterministic
algorithm can achieve a competitive ratio smaller than $k$ on a metric
space with at least $k+1$ points.
After a series of results on special classes of metric spaces~\cite{CKPV91,CL91},
Koutsoupias and Papadimitriou~\cite{KP95} proved that the work function
algorithm is $(2k-1)$-competitive. A recent preprint by Coester,
Koutsoupias, and Zbysi\'nski~\cite{CKZ26} shows that the same algorithm is
$k$-competitive, matching the lower bound.
We refer to the textbook by Borodin and El-Yaniv~\cite{borodin-el-yaniv} and
the survey by Koutsoupias~\cite{Koutsoupias-survey} for further background.

\paragraph{The weighted $k$-server problem.}
An important special case of generalized $k$-server is the weighted $k$-server
problem, introduced by Newberg~\cite{newberg1991k}.
Here, each $M_i$ is a copy of a common metric space $(M,d)$ with distances
scaled by a factor $w_i>0$, called the weight of server $i$, and every
request satisfies $r_t(1)=\dotsb = r_t(k)$.
Thus, moving server $i$ between $a,b\in M$ costs $w_i d(a,b)$.
Several algorithms for weighted $k$-server on uniform metrics extend to
generalized $k$-server on scaled uniform metrics~\cite{BEKN18,BMC26}.
Fiat and Ricklin~\cite{FR94} proposed a deterministic algorithm with
a competitive ratio doubly exponential in $k$ for uniform metrics.
Bansal, Eli\'a\v{s}, and Koumoutsos~\cite{BEK17} later proved that doubly
exponential dependence on $k$ is necessary for deterministic algorithms.
For randomized memoryless algorithms, Chrobak and Sgall~\cite{CS04} showed
that no finite competitive ratio is possible on the line, even with two
servers. On uniform metrics, Chiplunkar and Vishwanathan~\cite{CV20} gave
a randomized memoryless algorithm with a doubly exponential competitive
ratio.
For general randomized algorithms against an oblivious adversary,
Ayyadevara and Chiplunkar~\cite{AC21} proved an $\Omega(2^k)$ lower bound,
and Bijoy, Mondal, and Chiplunkar~\cite{BMC26} gave an
$\exp(O(k^2))$-competitive algorithm on uniform metrics.

\paragraph{The generalized $k$-server problem.}
For two servers on lines, this is the CNN problem
studied by Koutsoupias and Taylor~\cite{KT04}.
Sitters and Stougie~\cite{SS06,Sitters14} proved that generalized two-server has a
constant competitive ratio on arbitrary metric spaces.
Bansal et al.~\cite{BEKN18} studied generalized
$k$-server in uniform metric spaces.
When every pair of distinct points
in each $M_i$ is at distance $1$, they gave deterministic and randomized
algorithms with competitive ratios $O(k2^k)$ and $O(k^3\log k)$,
respectively. These were later improved by
Bienkowski, Je\.z, and Schmidt~\cite{BJS19}
and a recent preprint by Hwang~\cite{Hwang26} claims tight bounds.
For scaled uniform metrics, where every pair of distinct points in $M_i$
is at distance $w_i>0$, Bansal et al.~\cite{BEKN18} gave a
$2^{2^{O(k)}}$-competitive deterministic algorithm.
Bijoy, Mondal, and Chiplunkar~\cite{BMC26} later obtained a
randomized algorithm for this setting with a singly-exponential competitive ratio.

\medskip
For $k>2$, however, it remained open whether generalized $k$-server on
arbitrary metric spaces admits a competitive ratio depending only on
$k$~\cite{BEKN18,BMC26}.

\subsection{Results}

We measure the performance of algorithms using the competitive ratio.
Given a request sequence $\sigma$, we denote by $\ALG(\sigma)$ the cost
incurred by algorithm $\ALG$ while serving $\sigma$, and by $\OPT(\sigma)$
the cost of an optimal offline solution computed with knowledge
of the entire sequence $\sigma$ in advance.
We say that an algorithm $\ALG$ is $c$-competitive if
\[
\ALG(\sigma) \leq c \OPT(\sigma) + \beta,
\]
for every request sequence $\sigma$, where $\beta\geq0$
is independent of $\sigma$.
In fact, our algorithm achieves its bounds with $\beta=0$.
The competitive ratio achieved by our algorithm is a rapidly growing
function of $k$. We define $\TWR_1(x) = x$ and $\TWR_{i+1}(x) = 2^{\TWR_i(x)}$.

\begin{theorem}%
\label{thm:UB-det}
There is a deterministic $c(k)$-competitive algorithm for generalized
$k$-server, where $c(k)\leq \TWR_{k+2}(O(k))$.
\end{theorem}

The bound $c(k) \leq \TWR_{k+2}(O(k))$ is not optimal. It follows from
our proofs of two structural statements, the Witness Lemma
\mbox{(\cref{thm:witness})} and the Representative Pool Lemma
\mbox{(\cref{thm:pool})}.
Using AI, we have obtained improved bounds for these statements that yield
the sharper bound $c(k)\leq \TWR_k(4.755)$.
These improvements are not included in this version of the manuscript,
although the bound in the form $c(k)\leq \TWR_k(O(1))$
is included in our LEAN formalization \cite{LEAN-generalized}.
The following theorem shows that this bound is almost tight.

\begin{theorem}%
\label{thm:LB-det}
For every $k\ge2$, there is no deterministic algorithm
for generalized $k$-server with competitive ratio smaller than
$\TWR_k(2)-1$.
\end{theorem}

The lower-bound construction can be embedded in a line and
extended to the weighted $k$-server problem.

\begin{theorem}%
\label{thm:LB-wt}
For every $k\ge3$ and every $\varepsilon>0$,
there is no deterministic algorithm for weighted $k$-server
with competitive ratio smaller than
$\frac{\TWR_{k-1}(2)}{1+\varepsilon}$.
\end{theorem}

Finally, we prove a lower bound for randomized algorithms.

\begin{theorem}%
\label{thm:LB-rand}
There exists an absolute constant $c>0$ such that, for every $k\ge 2$, no
randomized algorithm for generalized $k$-server has competitive ratio smaller
than $c\cdot\TWR_{k-1}(2)$.
\end{theorem}
The best lower bound for randomized algorithms that we have obtained using AI so far
is $\TWR_k(1.7909)$.

\subsection{Technical overview}

The main part of the paper describes an existential argument: there exists
a deterministic competitive algorithm for generalized $k$-server.
This argument uses Yao's minimax principle, which is more commonly used to
prove lower bounds for randomized algorithms.
Recently, Kesselheim, Molinaro, Patton, and Singla~\cite{KMPS26} used a similar
approach to obtain optimal or nearly optimal competitive guarantees for
online fractional set cover, load balancing, and matching, as well as
randomized guarantees for weighted paging and metrical task systems on
star metrics. Their framework considers arbitrary correlated distributions
over input sequences and tracks posterior information about the offline
optimum. Our proof provides another application of this approach.

\paragraph{Yao's lemma and tracking OPT's position.}
We first show that there is a single distribution $\lambda$ over deterministic
algorithms such that $\E_\lambda \ALG(\sigma) \leq c(k)\OPT(\sigma)$ for every
request sequence $\sigma$.
Yao's lemma allows us to reverse the order of the quantifiers.
Equivalently, for every distribution $\cD$ over request sequences, there is
a deterministic algorithm $\ALG$ such that
\begin{equation}
\label{eq:TO_Yao}
\E_{\sigma\sim \cD} [\ALG(\sigma)] \leq c(k) \E_{\sigma \sim \cD}[\OPT(\sigma)].
\end{equation}
Thus, when designing $\ALG$, we may assume that it knows $\cD$.

For each possible request sequence $\sigma$, fix an optimal offline solution
$Z_1^\sigma, \dotsc, Z_T^\sigma$.
At time $t$, we have seen only the prefix $r_1,\dotsc,r_t$.
Knowing $\cD$, we can compute the conditional distribution $\mu_t$ of the
optimum's position $Z_t^\sigma$ given this prefix.
We construct a deterministic algorithm called Tracker that receives the
request $r_t$ and the distribution $\mu_t$ at each time $t$.
We show that Tracker satisfies \eqref{eq:TO_Yao}.

By Yao's lemma, this gives us a randomized $c(k)$-competitive algorithm $\ALG_R$.
At each time $t$, the random choices of $\ALG_R$ induce a distribution $\nu_t$
over its position after serving the requests seen so far.
The key observation is that Tracker's guarantee holds even when the
solution $Z_1^\sigma, \dotsc, Z_T^\sigma$ is not optimal.
We can therefore run Tracker a second time, giving it $r_t$ and
$\nu_t$ at each time $t$. This yields a deterministic algorithm at the
cost of another factor of $c(k)$ in the competitive ratio.
Section~\ref{sec:reduction} explains in detail how the properties of Tracker imply
the existence of a deterministic competitive algorithm for generalized $k$-server.

\paragraph{Algorithm Tracker.}
Given distribution $\mu_t$ of the optimum's position $Z_t^\sigma$, a natural idea is to
sample our position $x_t$ from $\mu_t$. We can use the standard approach of
sampling $x_t\sim \mu_t$ conditionally on $x_{t-1}$ so that
$\E[d(x_{t-1}, x_t)] = \W(\mu_{t-1},\mu_t)$,
where $\W$ denotes the Wasserstein distance.
This seems promising because it lets us bound our expected movement cost
at each step by the cost of moving probability mass from $\mu_{t-1}$ to
$\mu_t$. The difficulty is that new requests can change $\mu_t$
even when the optimum stays put.
As the following example illustrates,
$\E_{\sigma\sim\cD}[\sum_{t=1}^T \W(\mu_{t-1},\mu_t)]$ can be much larger
than the expected cost
$\E_{\sigma\sim\cD}[\sum_{t=1}^T d(Z_{t-1}^\sigma,Z_t^\sigma)]$
paid by the offline solution.

\medskip
\textsl{Toy example: tracking the movement of one server.}
We focus on the first server, which moves in the uniform metric space
on three points $s, a, b$, and ignore the other servers.
Suppose we draw $\sigma=(r_1,\dotsc,r_T)$ from $\cD$.
For every sequence in the support of $\cD$, the chosen optimal offline solution
moves the first server from $s$ to either $a$ or $b$ at time $1$.
This move costs $1$, and the server stays there for the rest of the sequence.

Let $p_t$ be the probability under $\mu_t$ that the first server is at $a$.
Adversary can choose $\delta>0$ and a distribution $\cD$
so that $p_1=1/2$ and $p_t$ follows a symmetric
random walk with step size $\delta$ until it first hits $0$ or $1$,
at time $\tau$.%
\footnote{Take $k=2$, start at $(s,u)$, and let $M_2=\{u,v\}$ with
$d_2(u,v)=2$. Set $r_1=(s,u)$ and start a symmetric walk at $1/2$.
For each step $+\delta$ or $-\delta$, issue $(a,u)$ or $(b,u)$,
respectively, replacing $u$ by $v$ on the absorbing step and stopping
there. The second server stays at $u$ and covers all but the last
request. At time $1$, the offline solution moves the first server
directly to $r_T(1)$. This costs $1$ and is optimal since the initial
configuration misses $r_T$. Given $r_1,\dotsc,r_t$,
the probability that $r_T(1)=a$ is the probability of absorption at $1$,
which equals the current value of the walk. Thus $\tau=T$.}

At each step of the walk, a probability mass of $\delta$ shifts from
$a$ to $b$ or vice versa. Since the two points are at distance $1$,
$\W(\mu_{t-1}, \mu_t) = \delta$ for $t=2, \dotsc, \tau$.
The expected number of steps until absorption is
$\E[\tau-1]=1/(4\delta^2)$. Thus,
\[
  \E_{\sigma\sim\cD}\sum_{t=2}^\tau \W(\mu_{t-1},\mu_t)
  = \delta\,\E[\tau-1] = \frac{1}{4\delta},
\]
which grows arbitrarily large as $\delta \to 0$, even though the first
server incurs a cost of just $1$ in either optimal solution.

Now consider an algorithm that maintains an estimate $q_t$ of $p_t$
with error at most $\eta$
(Assume that $\eta$ is a multiple of $\delta$ and $1/2$ is a multiple of $\eta$).
We set $q_1=p_1$ and update the estimate only
when the error reaches $\eta$. At each time $t>1$, we set $q_t = p_t$ if
$|q_{t-1} - p_t| \geq \eta$ and $q_t=q_{t-1}$ otherwise.
Let $I = \{t>1 \mid q_{t-1}\neq q_t\}$ be the set of update times.
The sequence $(q_t)_{t\in \{1\}\cup I}$ is itself a random walk with step size
$\eta$, so $\E[|I|] = \Theta(1/\eta^2)$.
If we choose $\eta$ to be a constant, even a simple deterministic
algorithm incurs only a constant expected cost: It places the server at $a$
if $q_t \geq 1/2$ and at $b$ otherwise.

\medskip
The dynamics in this example show that
a move by the offline solution can create
uncertainty about its new position and, as we observe more requests, this
uncertainty decreases in expectation. Meanwhile, we can limit our movement
cost by tracking a coarse approximation of $\mu_t$ whose precision is
controlled by $0<\eta<1$.
Turning this idea into a competitive algorithm takes two steps.
First, we use the structure of generalized $k$-server to choose $\eta$.
The competitive ratio then depends on $1/\eta$.
Second, we determine the scale of each move, a challenge in non-uniform
metrics. Both steps are easiest to explain in ultrametrics.

\subparagraph{Tracker in ultrametrics.}
Suppose each $M_i$ is a finite ultrametric space. Any two balls in $M_i$
are nested or disjoint, and the closed balls of any fixed radius $R$
partition $M_i$. We consider such partitions when $R$ is a power of two.
At each time step $t$, Tracker maintains a \emph{profile} $\nu_t$
such that, for each scale $R$, each server $i\in\{1,\dotsc, k\}$,
and each ball $B \subseteq M_i$ of radius $R$,
$\nu_t(B)$ approximates the probability that server $i$ lies in $B$
under $\mu_t$, with an error of at most $\eta$.
Tracker moves to $x_t=A(\nu_t)$ for a fixed map $A$, called the
\emph{selector}. Let $R_t$ be the largest scale at which an estimate
changes, or zero if none changes. We seek a Lipschitz selector that
serves $r_t$ and moves each server by at most $2R_t$.

If $\nu_{t-1}=\nu_t$, Tracker must stay put even if $\mu_t$ or $r_t$ changes.
Therefore, $A(\nu_t)$ can depend only on $\nu_t$.
Call a distribution $\mu$ \emph{compatible} with $\nu_t$ if
$|\mu(B)-\nu_t(B)|\leq\eta$ for every $B$.
We require $A(\nu_t)$ to serve every request that is served with
probability~$1$ under some compatible distribution. This includes $r_t$,
since $\mu_t$ is compatible and $Z_t^\sigma$ always serves $r_t$.

If $\eta=0$, the profile determines $\mu_t$ exactly, since at the finest
scale we track the probability of every configuration. Any $x$ with
$\mu_t(x)>0$ then serves all these requests.
However, $\eta=0$ leads to an unbounded competitive ratio, as suggested by
the example above.

For $\eta>0$, infinitely many distributions may be compatible with $\nu_t$,
but the probabilities they assign to each event $B$ differ by at most $2\eta$.
Thus, for any request $r$, any two compatible distributions serve $r$ with
probabilities that differ by at most $f(k)\eta$.

Now sample $x$ from any compatible distribution. For each of the $n$
requests that $A(\nu_t)$ must serve, the probability that $x$ fails to
serve it is at most $f(k)\eta$.
By the union bound, some $x$ serves all $n$ requests simultaneously if
\begin{equation}
\label{eq:TO_unionbound}
 1- f(k)\cdot \eta \cdot n > 0.
\end{equation}
Unfortunately, $n$ can grow arbitrarily large with the sizes of
$M_1,\dotsc,M_k$, whereas we need $\eta$ to depend only on $k$.

\textsl{Witness Lemma.} Our argument relies on the following dichotomy.
If no single configuration
$x$ serves all the requests in a set $Q$, then there is a subset
$S\subseteq Q$ of size at most $F(k)\leq \TWR_{k+1}(O(k))$ such that no single
$x$ serves all the requests in $S$.
This implies that it is enough to consider $n\leq F(k)$
in \eqref{eq:TO_unionbound}.
Therefore, choosing $\eta < 1/(F(k)\cdot f(k))$ ensures the existence
of a suitable $A(\nu_t)$. As the toy example suggests, $1/\eta^2$ can
serve as a proxy for the final competitive ratio. Thus, the competitive
ratio will be a tower function of height proportional to $k$.

\textsl{Reality is more complicated.}
First, we must also handle the case $\nu_{t-1}\neq \nu_t$.
We seek a single Lipschitz map $A$ that assigns to each profile $\nu$
a configuration $x$. For each profile, $A(\nu)$ must serve every request
served by some distribution $\mu$ compatible with $\nu$.
Fortunately, the Witness Lemma is more general than the version stated above.
It says that if no such map exists, then there is a set $S$ of pairs
$(\nu,r)$ with $|S|\leq F(k)\leq \TWR_{k+1}(O(k))$ such that every map
$A$ with the required Lipschitz bound fails on at least one pair
$(\nu,r)\in S$, meaning that $A(\nu)$ does not serve $r$.
The existence of a Lipschitz map $A$ then follows from a probabilistic
argument similar to the one in \eqref{eq:TO_unionbound}.

Second, proving that the final competitive ratio is proportional to
$1/\eta^2$ is more complicated than in the toy example. The changes
in $\mu_t$ need not follow a random walk, and the optimal offline
solution may move over time. To account for both effects, we use
the potential function
\[
\Phi_t = \sum_B r_B \big(\1_B(Z_t) - \nu_t(B)\big)^2,
\]
where the sum is over balls whose radius $r_B$ is a power of two.
The expectation of each squared term captures both the uncertainty
about whether the offline configuration belongs to $B$ and the
error in our estimate of this probability.

The potential $\Phi_t$ is always nonnegative, and $\Phi_0=0$.
We first show that moving the offline solution from $x$ to $y$ increases
the potential by at most $O_k(d(x,y))$. Here we use a key property of
ultrametrics. Such a move leaves membership in every ball of radius
greater than $d(x,y)$ unchanged. This gives
\begin{equation}
\label{eq:TO_PhiOPT}
\sum_B r_B\, |\1_B(x) - \1_B(y)|
\leq O_k(d(x,y)).
\end{equation}

We then show that updating an estimate $\nu_t(B)$ at scale $R$
decreases the potential by $\Omega(R\eta^2)$ in expectation.
By the Lipschitz property of the selector, if $R$ is the largest
scale at which an estimate is updated, Tracker moves by at most $2kR$.
Thus, the expected decrease in the potential pays for Tracker's
movement up to a factor depending only on $k$.

We prove the Witness Lemma in Section~\ref{sec:witness} and give the
complete analysis of Tracker in ultrametrics in Section~\ref{sec:ultra}.

\paragraph{Tracker in arbitrary metric spaces.}
In general metric spaces, the main difficulty is to bound changes in
the probability profile in terms of the distance traveled by the
offline solution. In particular, \eqref{eq:TO_PhiOPT} can fail because
even an arbitrarily small move can take $Z_t$ into or out of a ball
of arbitrarily large radius.

Our approach is to embed each server's metric space $M_i$,
$i\in\{1,\dotsc, k\}$, into an ultrametric space $U_i$ and run Tracker
in the resulting spaces. In general, however, we cannot embed all of
$M_i$ with distortion bounded solely in terms of $k$.
We therefore focus on the set $Q_t\subseteq M_i$ of important points,
namely those with mass at least $\theta>0$ under $\mu_t$.
We have $|Q|\leq 1/\theta$, and we can embed $Q_t$ into $U_i$ with
distortion proportional to $|Q_t|$. This approach poses two challenges.

First, even small changes in $\mu_t$ can cause $Q_t$ to change rapidly.
We therefore design an online algorithm that maintains a set
$S_t\subseteq M_i$ of $M=O(\exp(1/\theta))$ representatives with two
properties. We have $Q_t \subseteq S_t$ at every time $t$, and the
total distance traveled by the $M$ representatives is at most
$M\E[\sum_{t=1}^T d(Z_{t-1},Z_t)]$.

Second, if we ignore points with mass below $\theta$, the probability
of serving a request may drop from~1 under $\mu_t$ to $(1-\theta)$.
Fortunately, the ultrametric version of Tracker can
accommodate this loss. The condition in \eqref{eq:TO_unionbound} becomes
\[
1- f(k)\cdot \eta\cdot n - f(k) \cdot \theta \cdot n >0.
\]
Roughly speaking, we need to choose $\theta$ smaller than $1/(f(k)n)$,
where $n\leq F(k)\leq \TWR_{k+1}(O(k))$ by the Witness Lemma.

\subsection{How the results were found and the use of AI}
Generalized $k$-server was one of the problems proposed
at a weekly meeting of the \href{https://high-energy-tcs.github.io/}{High-Energy TCS group at Bocconi University}, which began as an experiment in using AI tools for collaborative research in theoretical computer science.
The problem was then considered within the group, while the authors were
sharing preliminary results and AI-generated proofs.
The progress was gradual over several weeks. The first non-trivial results were upper bounds for weighted star metrics with a constant number
of distinct weights and for HSTs of constant height: both bounds were doubly-exponential.
The next step was a competitive algorithm for $k=3$ in general metric spaces. This was followed by a triply-exponential lower bound in the line,
suggesting for the first time that doubly-exponential upper bound is not achievable.

Then, the authors focused on weighted $k$-server which captures the core difficulty of generalized $k$-server.
To handle four weighted servers, the authors suggested combining the two- and three-server algorithms so that both use the same low-weight server. They also proposed a matching argument based on Hall's condition. Over several days, they explored both ideas with ChatGPT and Codex and discussed the shared-server approach separately with Claude.

Through further exchanges with AI tools, the authors obtained the deterministic
tower lower bounds for the generalized and weighted $k$-server and the
randomized lower bound. They also used AI tools to check finite examples and
revise the exposition. Codex was also used to produce Lean formalization of
earlier versions of the deterministic upper and lower bounds for generalized
$k$-server.

\subsection{Organization of the paper.}
We start with a lower bound construction
on a hypercube in Section~\ref{sec:LB}, as it can be cleanly explained
without much specific terminology.
Section~\ref{sec:reduction} describes how does the existence of the
competitive algorithm follow from the properties of the Tracker algorithm.
In Section~\ref{sec:um-witness}, we prove
the Witness Lemma.
In Section~\ref{sec:ultra}, we analyze Tracker in ultrametrics,
and in Section~\ref{sec:general} in general metric spaces.
We extend the hypercube lower bound construction to
lines (Appendix~\ref{sec:lower-bound}), randomized algorithms
(Appendix~\ref{sec:randomized-lower-bound}) and weighted $k$-server
(Appendix~\ref{sec:weighted-lower-bound}).
\section{Preliminaries}
\label{sec:preliminaries}

\begin{definition}[Configurations and requests]\label{def:model}
Let $[k]=\{1,\ldots,k\}$. Server $i$ moves in a nonempty metric space $(M_i,d_i)$, and a configuration $x=(x(1),\ldots,x(k))\in \prod_{i=1}^kM_i$ specifies one position for each server. The cost of moving from $x$ to $y$ is
\[
  d(x,y)=\sum_{i=1}^k d_i(x(i),y(i)).
\]
A request $r \in \prod_{i=1}^kM_i$ is served by any configuration
$x$ such that $x(i) = r(i)$ for some $i=1, \dotsc, k$.
\end{definition}

\begin{definition}[Offline paths and optimum]
For a request sequence $\sigma=(r_1,\ldots,r_T)$, an \emph{offline path}
is a sequence of configurations $Z_0,\ldots,Z_T$ whose choice may depend
on the entire request sequence and on additional randomness. It is
\emph{feasible} if $Z_t$ serves $r_t$ for every $t$; a feasible offline path
is also called an \emph{offline solution}.

The offline optimum $\OPT_s(\sigma)$ is the infimum of the cost over all feasible paths that start at $s$ and may use the entire sequence $\sigma$ to choose their positions. When the start is understood we write $\OPT(\sigma)$. Both online and offline costs are zero on the empty sequence.
\end{definition}

On a finite instance the offline minimum is attained because there are finitely many paths of length $T$. Deleting requests and shortcutting a path by the triangle inequality cannot increase the optimum, while repeating the last request leaves it unchanged.

\begin{definition}[Deterministic and randomized competitive ratios]\label{def:ratio}
For $c\ge1$, a deterministic algorithm $\ALG$ is \emph{$c$-competitive}
if there is a constant $\beta\ge0$ such that
\begin{equation}\label{eq:competitive}
  \ALG(\sigma)\le c\,\OPT_s(\sigma)+\beta
\end{equation}
for every finite request sequence $\sigma$. The constant $\beta$ may depend on the policy and the instance, including its start, but must be the same for every sequence. When $\beta=0$ we call the bound \emph{strict}.
 
A randomized algorithm may also use private random choices $\omega$.
An \emph{oblivious adversary} fixes the request sequence
with the knowledge of the algorithm but independently of its randomness $\omega$. Against such an adversary the competitive guarantee is
\begin{equation}\label{eq:random-competitive}
  \E_{\omega}\!\left[\ALG_{\omega}(\sigma)\right]\le c\,\OPT_s(\sigma)+\beta
  \qquad\text{for every fixed finite sequence }\sigma,
\end{equation}
where $\ALG_\omega$ denotes the deterministic algorithm obtained by fixing
the random choices. In either model, the competitive ratio of an instance is the infimum of the factors $c\ge1$ achievable by policies in that model.
\end{definition}

\begin{definition}[Couplings and Wasserstein distance]\label{def:wasserstein}
A \emph{coupling} of distributions $\mu$ on $E$ and $\nu$ on $F$ is a distribution on $E\times F$ with marginals $\mu$ and $\nu$. We write $\Pi(\mu,\nu)$ for the set of all such couplings. When $E=F$ is a finite metric space with distance $d_E$, the \emph{$1$-Wasserstein distance} is the least expected distance between two points with these marginals,
\[
  \W(\mu,\nu)=\min_{\lambda\in\Pi(\mu,\nu)}\sum_{x,y\in E}d_E(x,y)\lambda(x,y).
\]
The minimum is attained because the set of couplings is a nonempty compact polytope and the objective is linear.
\end{definition}

The \emph{total variation distance} between two distributions on a finite set $E$ is $\normtv{\mu-\nu}=\frac12\sum_{x\in E}|\mu(x)-\nu(x)|$. Among all couplings $(X,Y)$ of these distributions, the smallest possible value of $\Prb(X\ne Y)$ is $\normtv{\mu-\nu}$. A coupling attaining this value is called a \emph{maximal coupling}~\cite[Chapter~4]{LP17}.

\section{Lower bound}
\label{sec:LB}

We describe a lower bound construction for any deterministic algorithm,
where each $M_i$ is a hypercube with weighted coordinates.
In Appendix~\ref{sec:lower-bound}, we show how to embed each $M_i$ in a line.

We take $M_1 = \{0,1\}$, a one-dimensional hypercube with two points at distance $1$.
For $i=2,\dotsc, k$, we choose $M_i := \{0,1\}^{M_{i-1}}$.
This way, points in $M_i$ have coordinates indexed by points in $M_{i-1}$
and $|M_k| = \TWR_k(2)$.
A configuration $x\in M_1\times \dotsb \times M_k$ is a binary vector
of $N=\sum_{i=1}^k \dim(M_i)$ coordinates.
We order the bits by increasing server index, fixing an arbitrary order
within each block.
For two configurations $x, y \in \{0,1\}^N$, we compute their distance as
$\sum_{j=1}^N \1(x_j\neq y_j) w_j$, where $w_1=1$ and $w_{j+1}=Lw_j$
for a parameter $L>2$ to be fixed later.
Thus, we call the larger indices the heavier indices and the smaller indices the lighter indices.

\begin{figure}[htbp]
  \centering
  \begin{tikzpicture}[
    x=1.35cm, y=1pt, inner sep=0pt, outer sep=0pt,
    bit/.style={minimum width=1.35cm, minimum height=22pt,
                draw=black!45, line width=.45pt, font=\large},
    in-flip/.style={draw=flipink,fill=flipink!9,line width=.9pt},
    in-clear/.style={}, in-keep/.style={},
    out-flip/.style={draw=flipink,fill=flipink,text=white},
    out-clear/.style={fill=black!5},
    out-keep/.style={draw=keepink,fill=keepink!10},
    index/.style={font=\small\ttfamily, text=black!75},
    select/.style={draw=flipink, line width=.9pt, -latex, rounded corners=5pt},
    action/.style={font=\small\sffamily},
    block/.style={font=\small\sffamily}
  ]
  \definecolor{flipink}{HTML}{984414}
  \definecolor{keepink}{HTML}{155B6C}

  \node[anchor=east,font=\small\sffamily] at (-.85,21) {Bit index};
  \node[anchor=east] at (-.85,0) {$a_{t-1}$};
  \node[anchor=east] at (-.85,-56) {$r_t$};

  \foreach \x/\beforebit/\afterbit/\op/\ink in {
      0/1/0/flip/flipink,
      2/1/0/clear/black!68, 3/0/1/flip/flipink,
      5/1/0/clear/black!68, 6/1/0/clear/black!68,
      7/0/1/flip/flipink, 8/1/1/keep/keepink}{
    \node[bit,in-\op] at (\x,0) {$\beforebit$};
    \draw[draw=\ink, line width=.55pt, -latex] (\x,-14) -- (\x,-42);
    \node[action,fill=white,inner ysep=.5pt,text=\ink] at (\x,-26) {\strut\op};
    \node[bit,out-\op] at (\x,-56) {$\afterbit$};
  }
  \foreach \x/\idx in {2/0,3/1,5/00,6/01,7/10,8/11}
    \node[index] at (\x,21) {\idx};

  \draw[select] (.51,0) -- (1,0) -- (1,42) -- (3,42) -- (3,28);
  \draw[select] (3.51,0) -- (4,0) -- (4,42) -- (7,42) -- (7,28);
  \node[action,text=flipink] at (2,51) {selects $\mathtt{1}$};
  \node[action,text=flipink] at (5.5,51) {selects $\mathtt{10}$};
  \foreach \x/\i in {0/1,2.5/2,6.5/3}
    \node[block] at (\x,-80) {Server \i};
\end{tikzpicture}

  \caption{Constructing $r_t$ from $a_{t-1}$, with bit weights increasing
  from left to right. Each curved arrow starts at a server's original
  position and points to the bit to flip in the next block. In particular,
  $a_{t-1}(2)=\mathtt{10}$ selects bit $\mathtt{10}$ of the third block.}
  \label{fig:request-construction}
\end{figure}
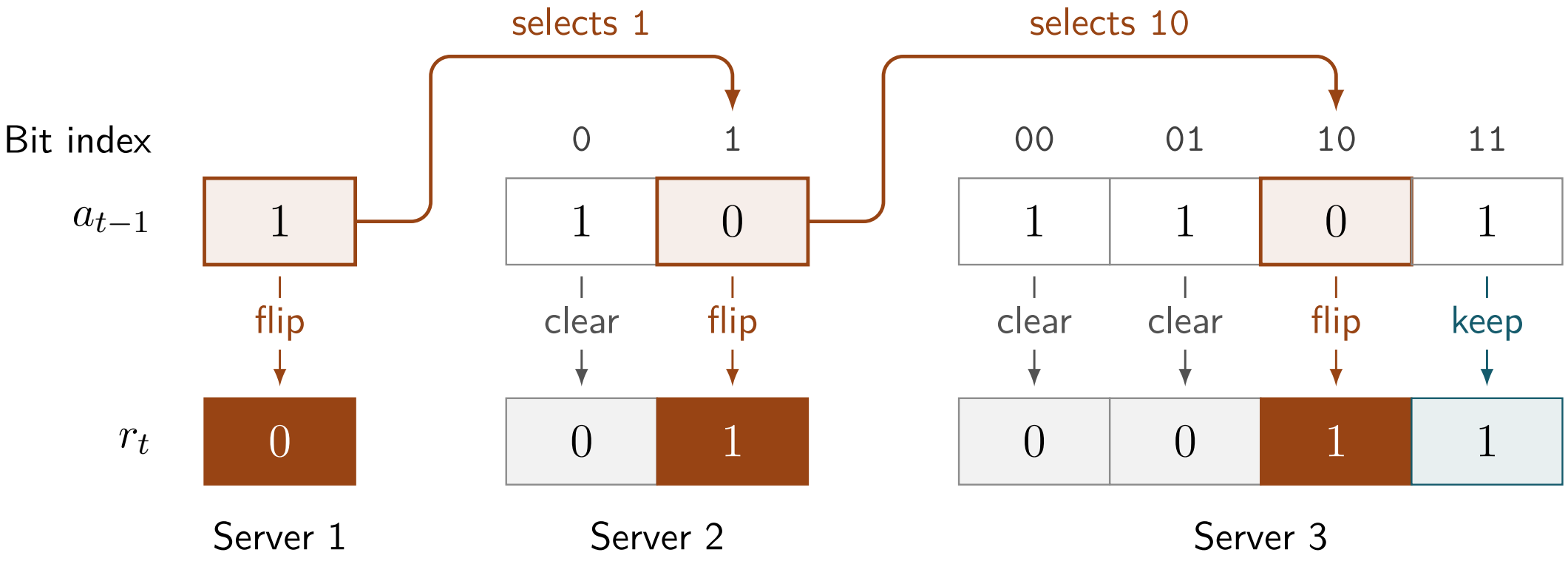

\paragraph{Request strategy.}
We force the algorithm to move at every time step. Given its configuration
$a_{t-1}\in \{0,1\}^N$ at time $t-1$, we issue the request $r_t$ defined by
\[
  r_t(1) \coloneqq 1 - a_{t-1}(1),
  \qquad
  r_t(i) \coloneqq \flipz(a_{t-1}(i), a_{t-1}(i-1)) \quad \text{for } 2 \le i \le k,
\]
where $\flipz(\alpha,s)$ flips bit $s$ of $\alpha$ and sets all lighter bits to zero.
Formally,
\[
  \flipz(\alpha, s)_j \coloneqq
  \begin{cases}
    \alpha_j & \text{if } j > s,\\
    1 - \alpha_j & \text{if } j = s,\\
    0 & \text{if } j < s.
  \end{cases}
\]
In particular, $r_t(i) \neq a_{t-1}(i)$ for each $i=1, \dotsc, k$,
forcing the algorithm to move. \Cref{fig:request-construction} illustrates
the construction for three servers.

\paragraph{Reference offline solutions.}
We maintain $2^N-1$ reference offline solutions as, for example, in \cite{KT04} and \cite{Manasse90}.
After time step $t$, their labels
are the configurations in $\{0,1\}^N \setminus \{a_t\}$, each used once.
When the algorithm moves from $a_{t-1}$ to $a_t$, only the solution
labeled $a_t$ changes its label, which becomes $a_{t-1}$.
The solutions use their new labels to serve the next request.
Each solution whose label stays the same changes only bits lighter
than the heaviest bit changed by the algorithm.

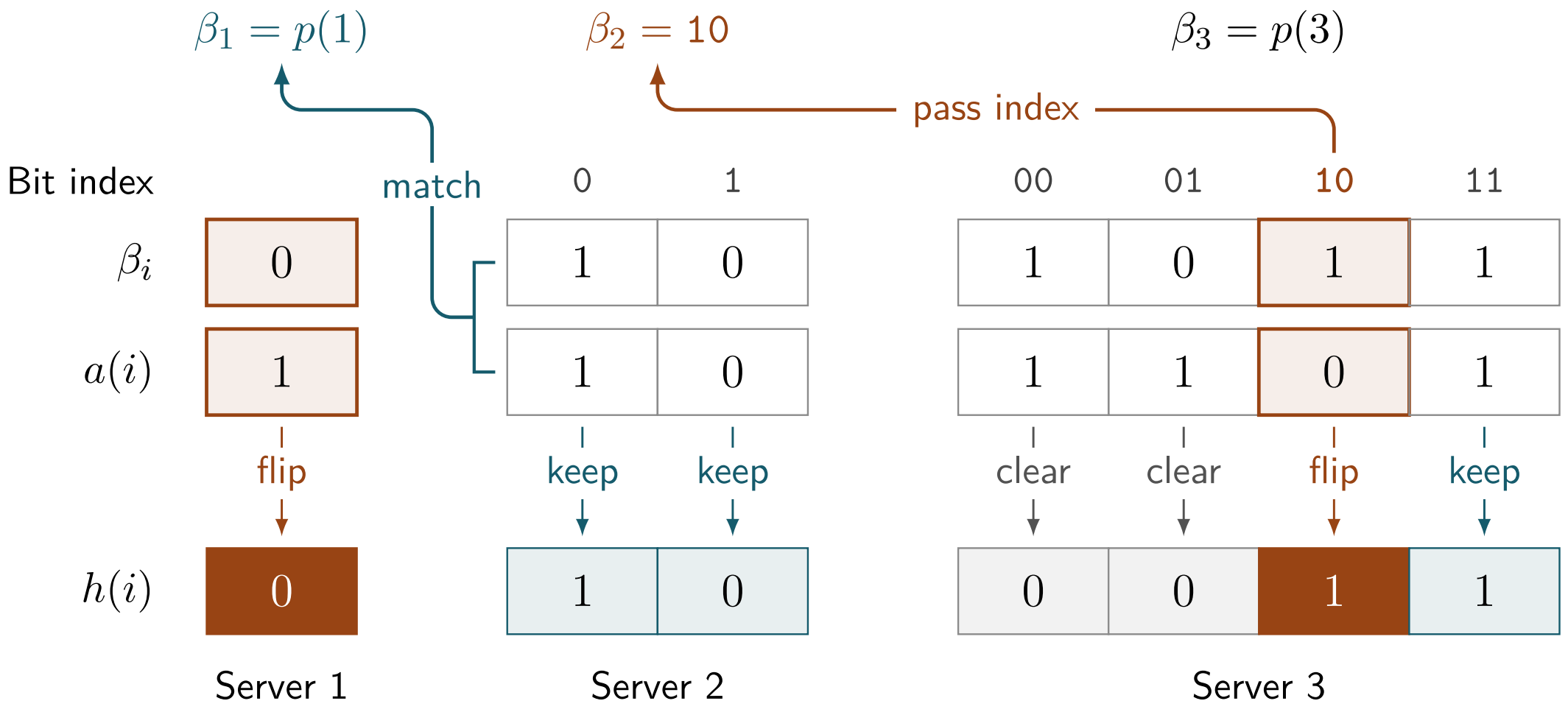
\begin{figure}[htbp]
  \centering
  \begin{tikzpicture}[
    x=1.35cm, y=1pt, inner sep=0pt, outer sep=0pt,
    bit/.style={minimum width=1.35cm, minimum height=22pt,
                draw=black!45, line width=.45pt, font=\large},
    in-flip/.style={draw=flipink,fill=flipink!9,line width=.9pt},
    in-clear/.style={}, in-keep/.style={},
    out-flip/.style={draw=flipink,fill=flipink,text=white},
    out-clear/.style={fill=black!5},
    out-keep/.style={draw=keepink,fill=keepink!10},
    index/.style={font=\small\ttfamily, text=black!75},
    pass/.style={line width=.9pt, -latex, rounded corners=5pt},
    action/.style={font=\small\sffamily}
  ]
  \definecolor{flipink}{HTML}{984414}
  \definecolor{keepink}{HTML}{155B6C}

  \node[anchor=east,action] at (-.85,49) {Bit index};
  \node[anchor=east] at (-.85,28) {$\beta_i$};
  \node[anchor=east] at (-.85,0) {$a(i)$};
  \node[anchor=east] at (-.85,-56) {$h(i)$};

  \foreach \x/\tempbit/\beforebit/\afterbit/\op/\ink in {
      0/0/1/0/flip/flipink,
      2/1/1/1/keep/keepink, 3/0/0/0/keep/keepink,
      5/1/1/0/clear/black!68, 6/0/1/0/clear/black!68,
      7/1/0/1/flip/flipink, 8/1/1/1/keep/keepink}{
    \node[bit,in-\op] at (\x,28) {$\tempbit$};
    \node[bit,in-\op] at (\x,0) {$\beforebit$};
    \draw[draw=\ink,line width=.55pt,-latex] (\x,-14) -- (\x,-42);
    \node[action,fill=white,inner ysep=.5pt,text=\ink] at (\x,-26) {\strut\op};
    \node[bit,out-\op] at (\x,-56) {$\afterbit$};
  }
  \foreach \x/\idx in {2/0,3/1,5/00,6/01,8/11}
    \node[index] at (\x,49) {\idx};
  \node[index,text=flipink,font=\small\ttfamily\bfseries] at (7,49) {10};

  \node at (6.5,87) {$\beta_3=p(3)$};
  \node[text=flipink] at (2.5,87) {$\beta_2=\mathtt{10}$};
  \node[text=keepink] at (0,87) {$\beta_1=p(1)$};
  \draw[pass,flipink] (7,56) -- (7,67) -- (2.5,67) -- (2.5,79);
  \node[action,text=flipink,fill=white,inner xsep=4pt] at (4.75,67) {pass index};
  \draw[keepink,line width=.8pt] (1.42,28) -- (1.28,28) -- (1.28,0) -- (1.42,0);
  \draw[pass,keepink] (1.28,14) -- (1,14) -- (1,67) -- (0,67) -- (0,79);
  \node[action,text=keepink,fill=white,inner ysep=2pt] at (1,48) {match};
  \foreach \x/\i in {0/1,2.5/2,6.5/3}
    \node[action] at (\x,-80) {Server \i};
\end{tikzpicture}

  \caption{Computing $\Pos(p,a)$ from right to left for
  $p=(\mathtt{0},\mathtt{11},\mathtt{1011})$ and the configuration $a$
  from \Cref{fig:request-construction}. In block~3, the heaviest bit
  where $\beta_3$ and $a(3)$ differ has index $\mathtt{10}$, so
  $\beta_2=\mathtt{10}$. Since $\beta_2=a(2)$, we copy block~2 and
  set $\beta_1=p(1)$. Flipping the only bit in block~1 gives
  $\Pos(p,a)=(\mathtt{0},\mathtt{10},\mathtt{0011})$.}
  \label{fig:position-construction}
\end{figure}

For configurations $p, a \in \{0,1\}^N$, we define $\Pos(p, a) = (h(1), \ldots,
h(k)) \in \{0,1\}^N$ starting with coordinates corresponding to $M_k$
and going down to $M_1$.
Let $p(i), a(i) \in M_i$ be the coordinates of $p,a$ determining the
position of server $i$ in $M_i$.
We proceed as follows. Start by setting a temporary variable
$\beta_k \coloneqq p(k)$.
For $i = k, k-1, \ldots, 1$:
\begin{enumerate}
  \item If $\beta_i = a(i)$, set $h(i) \coloneqq a(i)$, and if $i \geq 2$, set $\beta_{i-1} \coloneqq p(i-1)$.
  \item If $\beta_i \neq a(i)$, let $s$ be the heaviest bit at which
  $\beta_i$ and $a(i)$ differ and set $h(i) \coloneqq \flipz(a(i), s)$.
  If $i \geq 2$, the index $s$ belongs to $M_{i-1}$, and we set
  $\beta_{i-1} \coloneqq s$.
\end{enumerate}
For $p \neq a$ this defines $\Pos(p, a)$.
\Cref{fig:position-construction} illustrates both cases of the recursion.

Let $m$ be the largest index for which $p(m)\neq a(m)$.
For $i>m$, we have $h(i)=p(i)=a(i)$, and $\beta_m=p(m)$.
In block $m$, the recursion flips the heaviest bit at which $p(m)$
and $a(m)$ differ and sets all lighter bits in that block to zero.
Thus $\Pos(p,a)$ agrees with $p$ on the heaviest bit at which $p$
and $a$ differ and on all heavier bits.
We claim that, if $a_{t-1}=a$, there is always a server $i\leq m$
such that $h(i) = r_t(i)$.

\begin{lemma}
\label{lem:positions}
    Let $p, a_{t-1}, a_t \in \{0,1\}^N$ with $p\notin\{a_{t-1},a_t\}$.
    \begin{enumerate}
      \item[(i)] $a_{t-1}$ does not serve $r_t$.
      \item[(ii)] $\Pos(p, a_{t-1})$ serves $r_t$.
      \item[(iii)] If $s$ is the heaviest bit at which $a_{t-1}$ and $a_t$
      differ, then every bit at which $\Pos(p,a_{t-1})$ and $\Pos(p,a_t)$
      differ has weight at most $w_s/L$.
    \end{enumerate}
\end{lemma}
\begin{proof}
Write $a=a_{t-1}$ and $a'=a_t$.

For (i), the request flips one bit of $a(i)$ for every server $i$.
Hence $a(i)\neq r_t(i)$ for every $i$, so $a$ does not serve $r_t$.

For (ii), denote $\Pos(p,a)=(h(1),\ldots,h(k))$ and let $i$ be the smallest index with $\beta_i\neq a(i)$.
It exists otherwise $\beta_j=a(j)$ at every block, so the recursion
always sets $\beta_{j-1}=p(j-1)$. Since also $\beta_k=p(k)$, we get
$p(j)=\beta_j=a(j)$ for every $j$, contradicting $p\neq a$.
At block $i$, the recursion sets $h(i)=\flipz(a(i),s)$, where $s$ is
the heaviest bit at which $\beta_i$ and $a(i)$ differ.
If $i=1$, block~1 has a single bit, so $h(1)=1-a(1)=r_t(1)$.
If $i\geq 2$, the recursion sets $\beta_{i-1}=s$, and
$\beta_{i-1}=a(i-1)$ by the minimality of $i$.
Hence $h(i)=\flipz(a(i),a(i-1))=r_t(i)$.

For (iii), we prove a stronger fact about the recursion. For any fixed
$p$, each output bit depends only on the strictly heavier bits of $a$.
Consider bit $j$ of $h(i)$. The value of $\beta_i$ is determined by $p$
and the blocks $a(k),\ldots,a(i+1)$, all of whose bits are heavier
than those of block $i$.
If $\beta_i$ and $a(i)$ differ at a heavier bit of this block, the
recursion sets bit $j$ to zero. Otherwise, bit $j$ of $h(i)$ equals
bit $j$ of $\beta_i$. Indeed, if the two strings differ at $j$, this
is the bit that is flipped, and if they agree at $j$, it is left
unchanged.

Since $a$ and $a'$ agree on every bit heavier than $s$,
$\Pos(p,a)$ and $\Pos(p,a')$ agree on every bit of weight at least
$w_s$, including bit $s$ itself. As consecutive weights differ by a
factor of $L$, every bit at which the two positions differ has weight
at most $w_s/L$.
\end{proof}

\begin{proof}[Proof of Theorem~\ref{thm:LB-det}]
Fix $k\geq 2$. The number of configurations is
$n=2^N=\prod_{i=1}^k |M_i|\geq 2|M_k|$, since $|M_1|=2$.
Start all servers at zero and fix a deterministic online algorithm $\ALG$.
At each time $t$, issue the request $r_t$ defined above using
the algorithm's current configuration $a_{t-1}$. Since $\ALG$ is
deterministic, this defines a request sequence. By \Cref{lem:positions}(i),
$\ALG$ must move at every step. Thus, for the prefix $\sigma_T$ of
length $T$, we have $\ALG(\sigma_T)\geq T$.

All $n-1$ offline solutions start at $a_0=0$, one with each label
other than $a_0$. To serve $r_t$, the solution currently labeled $p$
moves to $\Pos(p,a_{t-1})$. As shown in the proof of
\Cref{lem:positions}(ii), this serves $r_t$ for every $p\neq a_{t-1}$.
After $\ALG$ moves to $a_t$, we replace the label $a_t$ by $a_{t-1}$,
so the labels are again precisely the configurations other than $a_t$.

Consider the cost of moving these solutions from time $t$ to time
$t+1$, for $1\leq t<T$. Write $a=a_{t-1}$ and $a'=a_t$, and let $s$
be the heaviest bit at which they differ. By \Cref{lem:positions}(iii),
the $n-2$ solutions whose labels stay the same can change only bits
lighter than $s$. The remaining solution moves from $\Pos(a',a)$ to
$\Pos(a,a')$. By the observation preceding \Cref{lem:positions},
these two positions agree with $a'$ and $a$, respectively, on bit $s$
and all heavier bits. Thus only this solution changes bit $s$, and
none changes a heavier bit. Their total movement is therefore at most
\[
  w_s+(n-1)\sum_{j<s}w_j
  \leq \left(1+\frac{n-1}{L-1}\right)d(a,a'),
\]
since $\sum_{j<s}w_j=(w_s-1)/(L-1)$ and $w_s\leq d(a,a')$.

Each solution's first move costs at most the diameter $D$ of the
configuration space. Summing over the remaining moves and averaging
over the $n-1$ solutions gives, for every $L>2$,
\begin{equation}
  \label{eq:cube-prefix}
  \OPT(\sigma_T)
  \leq D+\left(\frac{1}{n-1}+\frac{1}{L-1}\right)\ALG(\sigma_T).
\end{equation}
Now set $L=2|M_k|=2\TWR_k(2)$. Since $n\geq L$, the coefficient
of $\ALG(\sigma_T)$ in \eqref{eq:cube-prefix} is at most $2/(L-1)$.
If $\ALG$ is $c$-competitive with additive constant $\beta$, then
\[
  \left(1-\frac{2c}{L-1}\right)\ALG(\sigma_T)\leq cD+\beta.
\]
Since $\ALG(\sigma_T)\geq T$ for every $T$, we must have
$c\geq (L-1)/2=\TWR_k(2)-1/2\geq \TWR_k(2)-1$.
\end{proof}

\section{Tracking the optimum and the online reduction}
\label{sec:reduction}

The proof of \cref{thm:UB-det} starts with a tracking problem, in which the algorithm is given, at each time, the conditional distribution of the current configuration of a random serving offline path. In this section we state the tracking lemma and use it to obtain a deterministic competitive algorithm, while \cref{sec:ultra,sec:general} show how to construct the tracker and prove its movement bound.

The following lemma is the key of our argument.

\begin{lemma}[Posterior tracking]
\label{lem:key}
There is a finite $B(k)$ such that the following holds.
For each finite metric instance and an initial configuration $s$,
there is a deterministic algorithm $\Tracker$
which starts at $s$ and satisfies the following property.
For every $T$, consider any joint distribution of a request sequence
$(r_1,\ldots,r_T)$ and a solution
$s=Z_0,Z_1,\ldots,Z_T$ such that $Z_t$ serves $r_t$ for every $t$.
If $\Tracker$ receives $r_t$ and the joint posterior
$
  \mu_t=\Law(Z_t\mid r_1, \dotsc, r_t),
$ at time $t$, it serves $r_t$ and satisfies
\begin{equation}
  \E\cost_{\Tracker}(r_1,\ldots,r_T)
  \le B(k)\E\sum_{t=1}^T d(Z_{t-1},Z_t).
  \label{eq:key}
\end{equation}
\end{lemma}

We note that $\Tracker$ is a fixed transition procedure,
not a policy chosen after seeing a realization of the offline path.
\Cref{sec:general} proves the lemma with an explicit constant.
We now derive the main theorem from it.

\subsection{Finite minimax and the first use of $\Tracker$}

Fix a horizon $T$.
Let $\mathcal P_T$ be the finite set of feasible
deterministic policies on instances of length $T$,
and let $\Sigma_T$ be the finite set of length-$T$ request sequences.
Consider the matrix
\begin{equation}
  D_{P,\sigma}=\cost_P(\sigma)-B(k)\OPT_s(\sigma).
  \label{eq:game}
\end{equation}
For any distribution $q$ on $\Sigma_T$, choose the lexicographically first
optimum solution for each complete input.  Under $q$ these solutions define
random variables $Z_1, \dotsc, Z_T$.
For each $t$, the revealed requests $r_1, \dotsc, r_t$
determine the posterior $\mu_t$ over the position $Z_t$,
so \cref{lem:key} gives a deterministic algorithm
$P_q$ satisfying
\[
  \E_{\sigma\sim q}D_{P_q,\sigma}\le 0.
\]
Yao's
minimax now implies
\[
\min_\lambda \max_\sigma \E_{P\sim \lambda}D_{P,\sigma}
= \max_q \min_{P} \E_{\sigma\sim q} D_{P,\sigma},
\]
and yields a distribution $\lambda_T$ on $\mathcal P_T$ such that
\begin{equation}
  \E_{P\sim\lambda_T}\cost_P(\sigma)
  \le B(k)\OPT_s(\sigma)
  \qquad(\sigma\in\Sigma_T).
  \label{eq:mixture}
\end{equation}
The bound \eqref{eq:mixture} also holds for every prefix of length at most
$T$: pad a nonempty prefix by repetitions of its last request and use
causality and nonnegativity of movement.  The empty prefix has zero cost.

\subsection{Deterministic rounding and the second use of $\Tracker$}

Fix $\lambda_T$ once and for all.  On an observed prefix, enumerate the
policies in its support and compute the law of their current configuration.
Run $\Tracker$ on these laws and the actual requests.  This is a
deterministic algorithm; no policy is sampled during execution.

To analyze it, fix a request sequence and let $P\sim\lambda_T$ be the only
random variable.  The solution $Z_1, \dotsc, Z_T$ produced by $P$
starts at $Z_0=s$ and serves every request.
Since the request sequence is fixed, \(\operatorname{Law}(Z_t\mid
r_1,\ldots,r_t)=\operatorname{Law}(Z_t)\), which is exactly the law supplied
to \(\Tracker\).
Its posteriors are exactly the laws supplied to the tracker.
Consequently \cref{lem:key} and \eqref{eq:mixture} give a
deterministic algorithm $A_T$ which,
on every prefix of length at most $T$, satisfies
\begin{equation}
  \cost_{A_T}(\sigma)
  \le B(k)\E_{P\sim\lambda_T}\cost_P(\sigma)
  \le B(k)^2\OPT_s(\sigma).
  \label{eq:finite-deterministic}
\end{equation}

\subsection{Removing the horizon}

We apply the doubling trick to a guess $\Delta$ for the offline cost.
By ignoring requests already served by the current configuration,
a movement budget $K\Delta$ also bounds the number of requests
fed to the finite-horizon policy.

\begin{lemma}[Doubling trick]
\label{lem:restart}
Fix a finite generalized $k$-server instance and an initial
configuration $s$. If, for every $T$, there is a deterministic
policy that is strictly $K$-competitive from $s$ on all request
sequences of length at most $T$, then there is a deterministic
policy that is strictly $6K$-competitive from $s$ and requires
no advance knowledge of the horizon.
\end{lemma}

\begin{proof}
If the configuration space is a singleton, there is nothing to prove.
Let $\delta>0$ be the minimum distance between two distinct server configurations.
Stay at $s$ until the first request not served there.
Set $\Delta_0$ to the distance from $s$ to the closest configuration
serving it. This is positive and is a lower bound on the
optimum for the observed prefix.

In an attempt of budget $\Delta$, start at $s$ and initialize the
finite-horizon policy for
$H=\lfloor K\Delta/\delta\rfloor+1$.  Feed it only requests missed by its
current configuration.  Execute its next response if the attempt's total
movement would remain at most $K\Delta$.  Otherwise discard that response,
return to $s$, double $\Delta$, and begin a fresh attempt, reconsidering
the pending request.  The return costs at most the movement already
executed in the attempt.  Every executed fed request costs at least
$\delta$, so the policy is never queried beyond its horizon.

At an abort, the proposed policy trace, including the unexecuted response,
costs more than $K\Delta$.  Competitiveness implies that the optimum for
the fed word exceeds $\Delta$.  This word is a subsequence of the actual
prefix, so that prefix's optimum also exceeds $\Delta$.  In particular,
only finitely many attempts can abort on a fixed pending request.

An aborted attempt and its return cost at most $2K\Delta$.  If the current
budget is $\Delta_*$, earlier budgets sum to less than $\Delta_*$ and the
current attempt costs at most $K\Delta_*$.  Total cost is therefore less
than $3K\Delta_*$.  When an abort has occurred, the last aborted budget
$\Delta_*/2$ is smaller than the current optimum, giving the factor $6K$.
Before any abort the cost is at most $K\Delta_0\le K\OPT_s$; before the
first miss it is zero.
\end{proof}

Together, \eqref{eq:finite-deterministic} and \cref{lem:restart} prove
\cref{thm:UB-det} with $c(k)=6B(k)^2$, subject only to \cref{lem:key}
which requires the Witness Lemma.

\begin{remark}[Lazy implementation]
\label{rem:lazy}
It is well known that
any serving policy can be simulated with no greater prefix cost while
moving only one server on a missed request.  Let $y_t$ be its virtual
configuration and $x_t$ the lazy configuration.  On a miss, choose an
option served by $y_t$ and synchronize only that coordinate; otherwise
leave $x_t$ fixed.  The triangle inequality gives
\[
 d(x_{t-1},x_t)+d(x_t,y_t)
 \le d(y_{t-1},y_t)+d(x_{t-1},y_{t-1}).
\]
Telescoping from $x_0=y_0=s$ proves the assertion, preserving the labels
and the prescribed start.
\end{remark}

\section{Ultrametrics and the Witness Lemma}
\label{sec:um-witness}

\subsection{Notation and preliminaries}
Let $A_1,\ldots,A_k$ be nonempty sets and write $A=\prod_{i=1}^k A_i$. For $I\subseteq[k]$ and $a=(a_i)_{i\in I}\in\prod_{i\in I}A_i$, we call 
\(F(I,a)=\{x\in A:x_i=a_i\text{ for every }i\in I\}
\)
a \emph{coordinate flat}, whose coordinates in $I$ are fixed and whose remaining coordinates are free. When every $A_i$ contains at least two elements, we define $\dim F(I,a)=k-|I|$.
A flat with a single fixed coordinate is a \emph{coordinate hyperplane}, denoted by
\(H_i(a)=\{x\in A:x_i=a\}\),  \( i\in[k]\), \(a\in A_i.\)
A \emph{coordinate cross of width at most $m$} is a set admitting a representation
\[
  C=\bigcup_{j=1}^{\ell}H_{i_j}(a_j), \qquad 0\le\ell\le m,
\]
where the indices $i_j$ need not be distinct and $\ell=0$ gives the empty set.
We identify a tuple request $r$ with its set of options $\{(i,r(i)):i\in[k]\}$.
More generally, the serving set of a request $r$ with at most $k$ options
is the coordinate cross of width at most $k$ given by
\[
  \{x\in A:x_i=z\text{ for some }(i,z)\in r\}
  =\bigcup_{(i,z)\in r}H_i(z).
\]

\begin{lemma}
The intersection of two coordinate flats is either empty or a coordinate flat. If $q_i:A_i\to B_i$ is surjective for every $i$, then the product map $q=\prod_i q_i$ sends coordinate flats to coordinate flats, preserving their dimension whenever all $A_i$ and $B_i$ contain at least two elements.
\end{lemma}

\begin{proof}
Two flats have empty intersection if they fix a common coordinate to different values, while otherwise their intersection is the flat obtained by combining their fixed-coordinate conditions. Under $q$, a fixed factor $\{a_i\}$ maps to $\{q_i(a_i)\}$ and a free factor $A_i$ maps onto $B_i$, so the image is a flat with the same fixed and free coordinates. The assumption on the sizes of the factors ensures that these coordinates determine the dimension in both products.
\end{proof}

\subsubsection{Ultrametrics and their ball trees}
\label{sec:prelim-ultrametrics}

In an ultrametric space, the closed balls at each radius partition the space. As the radius increases, these partitions become coarser, which gives the tree used to compare server positions at different radii.

\begin{definition}[Ultrametrics and pseudoultrametrics]
Let $S$ be a nonempty set. A \emph{pseudoultrametric} on $S$ is a symmetric function $u:S\times S\to[0,\infty)$ such that $u(x,x)=0$ for every $x\in S$ and
\[
  u(x,z)\le\max\{u(x,y),u(y,z)\}, \; {\text{ for }}x,y,z\in S \qquad \text{\emph{(strong triangle inequality)}}
  \] 
If, in addition, $u(x,y)=0$ implies $x=y$, then $u$ is an \emph{ultrametric}.
\end{definition}
For a pseudoultrametric, the relation $x\sim y$ defined by $u(x,y)=0$ is an equivalence relation, and the strong triangle inequality gives $u(x,z)=u(y,z)$ whenever $x\sim y$. Hence the quotient $S/{\sim}$ carries the well-defined ultrametric $\bar u([x],[y])=u(x,y)$, where $[x]$ denotes the equivalence class of $x$.
For a finite family of pseudoultrametric spaces $(S_j,u_j)$, the maximum
\(u_{\max}(x,y)=\max_{j\in[m]}u_j(x_j,y_j)\)
defines a pseudoultrametric on $\prod_{j=1}^m S_j$, as follows by applying the strong triangle inequality in each coordinate. If every $u_j$ is an ultrametric, then $u_{\max}$ is also an ultrametric.

\paragraph{Balls and partitions.}
For $x\in S$ and $r\ge0$, the closed ball centred at $x$ with radius $r$ is $B_u(x,r)=\{y\in S:u(x,y)\le r\}$.
The following standard properties of ultrametric balls~\cite[Section~1.1]{PS10} also hold for pseudoultrametrics.

\begin{lemma}[Ultrametric balls]
Every closed ball $B_u(x,r)$ has diameter at most $r$, and
\[
  B_u(y,r)=B_u(x,r) \qquad\text{for every }y\in B_u(x,r).
\]
Moreover, if $0\le r\le R$ and $B_u(x,r)\cap B_u(y,R)\ne\varnothing$, then $B_u(x,r)\subseteq B_u(y,R)$.
\end{lemma}

\begin{proof}
If $y\in B_u(x,r)$ and $z\in B_u(y,r)$, then $u(x,z)\le\max\{u(x,y),u(y,z)\}\le r$, which proves $B_u(y,r)\subseteq B_u(x,r)$. Exchanging $x$ and $y$ gives equality, while applying the strong triangle inequality through $x$ shows that any two points of $B_u(x,r)$ are at distance at most $r$.\\
If $z\in B_u(x,r)\cap B_u(y,R)$, the equality just proved allows us to use $z$ as a centre of both balls, giving
\(B_u(x,r)=B_u(z,r)\subseteq B_u(z,R)=B_u(y,R).\)
\end{proof}
For each $r\ge0$, the relation $u(x,y)\le r$ is therefore an equivalence relation whose classes are the closed balls of radius $r$. We denote the resulting partition of $S$ by
\[
  \mathcal P_u(r)=\{B_u(x,r):x\in S\}.
\]
When $r\le R$, every part of $\mathcal P_u(r)$ lies in a unique part of $\mathcal P_u(R)$, so $\mathcal P_u(r)$ refines $\mathcal P_u(R)$ and determines the surjective map
\[
  q_{r,R}:\mathcal P_u(r)\longrightarrow\mathcal P_u(R), \qquad q_{r,R}\bigl(B_u(x,r)\bigr)=B_u(x,R).
\]
\paragraph{Finite ball trees.} 
Suppose that $S$ is finite.
The \emph{ball tree} of $(S,u)$ has the distinct closed balls as its vertices, with root $S$ and with the parent of each ball $V\ne S$ equal to the smallest ball strictly containing $V$. The parent is unique because any two balls containing $V$ are nested, and the leaves are the equivalence classes under $u(x,y)=0$, which are singletons when $u$ is an ultrametric. We assign to each vertex $V$ the height
\[
  h(V)=\diam V=\max_{x,y\in V}u(x,y),
\]
so that $V=B_u(x,h(V))$ for every $x\in V$.
This gives the standard tree representation of the finite ultrametric space $(S/{\sim},\bar u)$~\cite[Section~17.1]{Gusfield97}.

\begin{lemma}[Ball tree]\label{lem:ball-tree}
Let $V$ be a vertex of height $R>0$ in the ball tree of a finite pseudoultrametric space. Its children are the equivalence classes in $V$ of the relation $u(x,y)<R$, each of which has diameter strictly less than $R$, while points in different children are at distance exactly $R$.
For $x,y\in S$, let $V_{x,y}$ be the smallest ball containing both points, equivalently the least common ancestor of the leaves containing them. Then
\[
  u(x,y)=h(V_{x,y}).
\]
\end{lemma}

Every internal vertex of a ball tree has at least two children. More generally, any finite rooted tree with $n$ leaves and at least two children at each internal vertex has at most $2n-2$ edges: if $m$ is the number of internal vertices, then the number of edges is $n+m-1\ge2m$, so $m\le n-1$.

\subsubsection{Lipschitz maps and extension}
Let $(S,u)$ be a pseudoultrametric space and $(Y,d_Y)$ a metric space. We recall that a map $f:S\to Y$ is \emph{$L$-Lipschitz}, for $L\ge0$, if
\(d_Y(f(x),f(y))\le L \cdot u(x,y)\) for \(x,y\in S\),
and it is called \emph{nonexpansive} when $L=1$. Since the inequality forces $f(x)=f(y)$ whenever $u(x,y)=0$, every Lipschitz map into a metric space induces a map on the ultrametric quotient of its domain.

When the target is an ultrametric space $(Y,v)$, a map is nonexpansive if and only if
\[
  f(B_u(x,r))\subseteq B_v(f(x),r) \; \text{ for } x\in S,\ r\ge0.
\]
Indeed, nonexpansiveness gives the inclusion directly, while the reverse implication follows by taking $r=u(x,y)$. Thus nonexpansive maps respect the ball partitions, sending each radius-$r$ ball into a radius-$r$ ball.

\begin{lemma}[Nearest points]\label{lem:nearest}
Let $(S,u)$ be a pseudoultrametric space, let $A\subseteq S$ be nonempty and finite, and fix a total order on $A$. For each $x\in S$, let $\pi(x)$ be the first point in this order among the minimizers of $u(x,a)$ over $a\in A$. Then $\pi:S\to A$ is nonexpansive:
\[
  u\bigl(\pi(x),\pi(y)\bigr)\le u(x,y) \qquad(x,y\in S).
\]
In particular, every $L$-Lipschitz map $f:A\to(Y,d_Y)$ into a metric space has the $L$-Lipschitz extension $f\circ\pi:S\to Y$, whose image is contained in $f(A)$.
\end{lemma}

\begin{proof}
Fix $x,y\in S$ and put $r=u(x,y)$. Suppose first that $u(x,a)>r$ for every $a\in A$. For each such $a$, the inequalities $u(y,a)\le\max\{r,u(x,a)\}$ and $u(x,a)\le\max\{r,u(y,a)\}$ force $u(y,a)=u(x,a)$. The sets of minimizers therefore coincide, and the fixed order gives $\pi(x)=\pi(y)$.
Otherwise, $u(x,\pi(x))\le r$, and the minimizing property of $\pi(y)$ gives
\[
  u(y,\pi(y))\le u(y,\pi(x))\le\max\{u(y,x),u(x,\pi(x))\}\le r.
\]
Applying the strong triangle inequality along $\pi(x),x,y,\pi(y)$ now yields
\[
  u(\pi(x),\pi(y))\le\max\{u(\pi(x),x),u(x,y),u(y,\pi(y))\}\le r.
\]
This proves that $\pi$ is nonexpansive and hence that $f\circ\pi$ is $L$-Lipschitz. For every $a\in A$, we also have $u(a,\pi(a))=0$, which implies $f(\pi(a))=f(a)$ and shows that the composition extends $f$.
\end{proof}
If $A=\varnothing$ and the target space is nonempty, any constant map is a Lipschitz extension.
\subsubsection{Probability and couplings}
\label{sec:prelim-probability}
For a distribution $\mu$ on a finite set $E$, we write $\E_\mu g=\sum_{x\in E}\mu(x)g(x)$ and denote by $\delta_x$ the distribution concentrated at $x$.

\begin{definition}[Filtration and conditional distribution]
On a finite probability space $(\Omega,\mathcal F,\Prb)$, a \emph{filtration} $(\F_t)_{t=0}^T$ is an increasing sequence of sub-$\sigma$-algebras of $\mathcal F$, where $\F_t$ describes what is known at time $t$. Its atoms partition $\Omega$ into sets of outcomes that the observations up to time $t$ cannot distinguish. If $Z_t$ is a random configuration, we write $\mu_t=\Law(Z_t\mid\F_t)$ for its conditional distribution. On an atom of positive probability, $\mu_t(x)$ is the conditional probability that $Z_t=x$ given that atom.
\end{definition}

\begin{lemma}[Gluing couplings on a tree]\label{lem:tree-coupling}
Let each vertex $v$ of a finite rooted tree $T$ carry a distribution $\mu_v$ on a finite set $E_v$, and let each edge from a parent $v$ to a child $w$ carry a coupling $\lambda_{vw}\in\Pi(\mu_v,\mu_w)$. There is a joint distribution of $(Z_v)_{v\in V(T)}$ with $\Law(Z_v)=\mu_v$ at every vertex and $\Law(Z_v,Z_w)=\lambda_{vw}$ on every edge.
\end{lemma}

The lemma follows by applying the gluing lemma for couplings successively along the edges, beginning at the root~\cite[Chapter~1]{Villani09}.

\subsection{The Witness Lemma for Lipschitz selections}
\label{sec:witness}

Constructing the selector requires us to choose a configuration at every input. Each serving constraint asks the configuration at one specified input to serve a particular request, while the Lipschitz inequalities, which bound each server's movement, connect the choices made at different inputs. We must therefore satisfy the serving constraints together with these distance inequalities, rather than choose an output independently for each constraint. The Witness Lemma shows that if this is impossible, some subfamily of at most $F(k)$ serving constraints already has no solution, where $F(k)$ depends only on $k$.

\begin{theorem}[Witness Lemma]
\label{thm:witness}
Let $k\ge1$ and let $F(k)$ be defined by \eqref{eq:flat-constants}--\eqref{eq:witness-constant}. Let $(\cT,U)$ be a finite pseudoultrametric space and let $(Y_i,\rho_i)$, $i\in[k]$, be nonempty finite ultrametric spaces. Consider a finite family of serving constraints $(\tau_a,R_a)_{a\in J}$, where $\tau_a\in \cT$ and each $R_a\subseteq\prod_iY_i$ is a coordinate cross of width at most $k$. If there are no nonexpansive maps $f_i:\cT\to Y_i$, $i\in[k]$, satisfying
\[
  \bigl(f_1(\tau_a),\ldots,f_k(\tau_a)\bigr)\in R_a
  \qquad(a\in J),
\]
then there is a subset $J_0\subseteq J$ with $|J_0|\le F(k)$ for which no nonexpansive maps satisfy all the constraints indexed by $J_0$. Constraints may be attached to the same point or to distinct points at pseudodistance zero.
\end{theorem}
Such a subfamily is called a \emph{finite witness of infeasibility}. We also call the constraints requests, and $R_a$ the cross of request $a$.

This result allows us to construct maps for small subfamilies of constraints separately, without requiring these maps to agree. In \cref{sec:selector}, each point in $\cT$ will represent a vector of approximate probabilities. The distance between two such vectors is determined by the largest radius at which their estimates differ, and the Lipschitz bound controls how far the position chosen for each server can change between them. For each small subfamily, we draw one configuration for each constraint from a distribution consistent with its probability estimates, and choose how these random draws depend on one another. We bound the probability that a request is not served or that a condition needed for the Lipschitz bound fails, and choose the approximation errors so that the sum of these failure probabilities is less than one. Hence some outcome avoids all failures, and choosing one served option for each request gives partial coordinate assignments that extend to maps with the required Lipschitz bound. Since each small family has at most $F(k)$ constraints, the required accuracy depends only on $k$, however large the full family is.

\paragraph{Overview of the proof.}  
We divide the proof into three steps.
\begin{enumerate}
\item \emph{Describe feasible selections on the ball tree.} We first add points to the target spaces, without changing feasibility, so that, for every relevant radius $r$, the partition $\mathcal P_i(r)$ of the $i$th extended target space $\widetilde Y_i$  into closed balls of radius $r$ is infinite. After adding points, each request cross $R_a$ is interpreted in the enlarged product using the same coordinate equalities. For a closed ball $B \subseteq \cT$ of height $r=\operatorname{diam}B$, we define the \emph{feasible set}
\[
  Q_B\subseteq\prod_{i=1}^k\mathcal P_i(r)
\]
to consist of the tuples $(C_1,\ldots,C_k)$ for which there are nonexpansive maps $f_i:B\to C_i$ satisfying
\(\bigl(f_1(\tau_a),\ldots,f_k(\tau_a)\bigr)\in R_a\) for every \(a\in J\) with \(\tau_a\in B\). Thus $Q_B$ describes which tuples of target balls can contain a selection serving all requests in $B$.
If $B_1,\ldots,B_m$ are the children of $B$, with heights $r_1,\ldots,r_m$, let $q_{r_j,r}$ map each tuple of target balls of radius $r_j$ to their containing balls of radius $r$. Then
\[
  Q_B=\bigcap_{j=1}^{m}q_{r_j,r}(Q_{B_j}).
\]
A tuple $(C_1,\ldots,C_k)$ lies in this intersection exactly when every child admits a serving selection with values in $C_1,\ldots,C_k$. These selections combine into nonexpansive maps on $B$, because points in different children have domain distance $r$, while their images in each coordinate lie in a common target ball of diameter at most $r$.
At the leaves, the feasible sets are intersections of the crosses representing the attached requests. Since the maps $q_{r_j,r}$ are coordinatewise surjective, the formula constructs the remaining feasible sets using the operations of the second step, whose bounds apply to every ball containing at least one request.

 \item \emph{Bound the number of maximal flats.} In a product $A=\prod_{i=1}^kA_i$ of infinite sets, coordinate flats satisfy
\[
  L\subseteq L_1\cup\cdots\cup L_m
  \quad\Longrightarrow\quad
  L\subseteq L_j \text{ for some } j\in\{1,\ldots,m\}.
\]
Thus every finite union $V$ of coordinate flats is the union of its finitely many maximal coordinate flats, where maximality is with respect to inclusion. For $V\subsetneq A$, let $\nu_d(V)$ count its maximal $d$-dimensional flats and define its \emph{count vector}
\[
  p(V)=\bigl(\nu_{k-1}(V),\ldots,\nu_0(V)\bigr),
\]
which lists these counts from highest to lowest dimension.
Starting from coordinate crosses of width at most $k$, we form new sets by intersections and by maps $q=\prod_iq_i$, where each $q_i$ is surjective onto an infinite coordinate set. We prove that $\nu_d(V)\le b_d$ for every set $V$ formed in this way, where the constants $b_d$ are defined below and depend only on $k$. We also show that $W\subsetneq V$ implies $p(W)<_{\mathrm{lex}}p(V)$, meaning that the first differing entry is smaller for $W$, while $\nu_d(q(V))\le \nu_d(V)$ for every $d$. These two properties will control the changes in the count vectors in the third step.

\item \emph{Bound the size of a minimal infeasible family.} Starting from a finite infeasible family, we can remove requests as long as the remaining family is still infeasible, until we obtain a subfamily $J_0\subseteq J$ that becomes feasible whenever any further request is removed. A branch containing no request of $J_0$ has the whole product as its feasible set, so it can be removed without changing the feasible sets above it. We then represent each request in $J_0$ by a separate leaf, even when several requests are attached to the same point.
At a branching vertex $B$, no child can be omitted without changing the feasible set, because otherwise its requests could be removed while the whole family remained infeasible. In particular, the parent's feasible set is strictly contained in each set $q_{r_j,r}(Q_{B_j})$:
\[
  Q_B\subsetneq q_{r_j,r}(Q_{B_j})  \; \text{ for }
  j=1,\ldots,m.
\]
The count vector therefore strictly decreases at each branching vertex along a path towards the root, while the coordinatewise surjections between vertices cannot increase it.
To bound the number of children, we intersect the sets $q_{r_j,r}(Q_{B_j})$ one at a time. Each addition after the first must strictly decrease the count vector, since an unchanged intersection would make that child unnecessary. The bounded number of possible count vectors thus bounds both the number of children at a vertex and the number of branching vertices along a path, which bounds the number of leaves and therefore the number $|J_0|$ of remaining requests.
\end{enumerate}

We now define the constants used in these bounds. The constant $b_d$ bounds the number of maximal $d$-dimensional flats and is defined once $b_h$ is known for every $h>d$. Their sum $c_d$ bounds the total number of higher-dimensional maximal flats, while $n_d$ bounds the number of possible vectors of their counts:
\begin{align}
  c_d&=\sum_{h>d}b_h,
  \qquad n_d=\prod_{h>d}(b_h+1),
  \notag\\
  b_d&=(k+c_d^2)2^{n_d-1}-c_d^2,
  \qquad d=k-1,\ldots,0.
  \label{eq:flat-constants}
\end{align}
Empty sums are zero and empty products are one, so the recursion starts with $b_{k-1}=k$. For the sets constructed in the second step, the formula for $b_d$ follows from two bounds on intersections:
\begin{itemize}
\item If each of two sets has at most $M$ maximal $d$-dimensional flats, their intersection has at most $2M+c_d^2$ of them, where $c_d^2$ accounts for intersections of two higher-dimensional maximal flats, one from each set.

\item If the intersection has the same counts as one of the two sets in every dimension greater than $d$, its number of maximal $d$-dimensional flats cannot exceed the count of that set.
\end{itemize}
Since the higher-dimensional count vector of an intersection either equals that of one of the two sets or is lexicographically smaller than both, these bounds give an induction in decreasing lexicographic order. The numerical bound starts at $k$ and is updated at most $n_d-1$ times with $M\mapsto2M+c_d^2$, giving the formula for $b_d$, as shown in \cref{lem:bounded-flats}.

Finally, we set
\begin{equation}
  H=\prod_{d=0}^{k-1}(b_d+1),  \,
  \text{ and } \, F=F(k)=H^H.
  \label{eq:witness-constant}
\end{equation}
Since $0\le \nu_d(V)\le b_d$, there are at most $H$ possible count vectors. By the third step, a vertex  has at most $H$ children and a path towards the root has at most $H-1$ branching vertices. Hence, after suppressing vertices with only one child, the tree  has at most $H^{H-1}\le F(k)$ leaves, one for each request.

\subsubsection{Proof of the Witness Lemma}
We now expand the three steps described in the overview above.
\paragraph{Feasible selections on the ball tree.}

At each point $\tau\in \cT$, a selection must choose a configuration $f(\tau)=(f_1(\tau),\ldots,f_k(\tau))$ serving the requests attached to $\tau$, while nonexpansiveness links the choices at different points. If $B$ is a ball of height $r=\operatorname{diam}_U B$, then $\rho_i(f_i(\tau),f_i(\tau'))\le U(\tau,\tau')\le r$ for $\tau,\tau'\in B$, so each image $f_i(B)$ lies in a target ball $C_i$ of radius $r$. We will describe the possible selections on $B$ by the set $Q_B$ of tuples $(C_1,\ldots,C_k)$ that admit a nonexpansive selection serving its requests, and compute these sets from the leaves towards the root.

More concretely, we construct the domain ball tree recursively, starting with the root $\cT$ and, for each vertex $B$, we set $r=\operatorname{diam}_U B$, and declare $B$ a leaf if $r=0$. If $r>0$, its children are the equivalence classes of
\[\tau\sim_B \tau'
  \quad\Longleftrightarrow\quad
  U(\tau,\tau')<r \qquad \tau,\tau'\in B,
\]
which are the maximal proper sub-balls of $B$ by \cref{lem:ball-tree}. Since each child is strictly smaller than its parent, the construction terminates, and its leaves are the classes of points at pseudodistance zero. We attach each request to the leaf containing its point, then compute the sets $Q_B$ from the leaves towards the root.

We consider an infeasible request family and  assume that every cross $R_a$ is nonempty, since an empty cross already gives a witness of size one. For each $a$, we fix a set $O_a$ of at most $k$ options $(i,c)$, with $i\in[k]$ and $c\in Y_i$, such that
\[
  R_a=\left\{y\in\prod_iY_i:
  y_i=c\text{ for some }(i,c)\in O_a\right\}.
\]

\begin{enumerate}[label=(\alph*)]
\item \emph{Add points to the targets.} We choose
\[
  D>\max\left\{\operatorname{diam}_U \cT,\ \max_{i\in[k]}\operatorname{diam}_{\rho_i}Y_i\right\}.
\]
For each $i$, we choose an infinite set $E_i$ disjoint from $Y_i$ and set $\widetilde Y_i=Y_i\cup E_i$. We extend $\rho_i$ to a distance $\widetilde\rho_i$ by assigning distance $D$ to every pair of distinct points involving an added point, and distance zero from each added point to itself. We define the enlarged request cross by
\[
  \widetilde R_a=
  \left\{y\in\prod_i\widetilde Y_i:
  y_i=c\text{ for some }(i,c)\in O_a\right\}.
\]
Thus the requested coordinate values remain unchanged. We write $\mathcal P_i(r)$ for the partition of $\widetilde Y_i$ into closed balls of radius $r$.

\item \emph{Define the sets at the leaves.} For each leaf $B$, we set
\[
  Q_B=\bigcap_{a:\tau_a\in B}\widetilde R_a,
\]
identifying singleton target balls with their points. If no request is attached to $B$, the intersection denotes the whole product $\prod_i\mathcal P_i(0)$.

\item \emph{Compute the sets at the parents.} Let $B$ have height $r$ and children $B_1,\ldots,B_m$ of heights $r_1,\ldots,r_m$. Once their sets have been computed, we put
\begin{equation}
  Q_B=\bigcap_{j=1}^m q_{r_j,r}(Q_{B_j}),
  \label{eq:relation-dp}
\end{equation}
where $q_{r_j,r}$ replaces each target ball of radius $r_j$ by its containing ball of radius $r$, in every coordinate. We apply this rule upwards until we reach the root $\cT$.
\end{enumerate}
\begin{lemma}[Feasible sets on the ball tree]
\label{lem:ball-feasibility}
The construction has the following properties.
\begin{enumerate}[label=(\roman*)]
\item Each $(\widetilde Y_i,\widetilde\rho_i)$ is an ultrametric space, and $\mathcal P_i(r)$ is infinite for $0\le r<D$. Replacing the targets $Y_i$ and crosses $R_a$ by $\widetilde Y_i$ and $\widetilde R_a$ preserves feasibility for every subfamily of requests.

\item For every domain ball $B$ of height $r$, the set $Q_B$ consists exactly of the tuples
\[
  (C_1,\ldots,C_k)\in\prod_i\mathcal P_i(r)
\]
for which there are nonexpansive maps $f_i:B\to C_i$ satisfying
\[
  \bigl(f_1(\tau_a),\ldots,f_k(\tau_a)\bigr)\in\widetilde R_a
  \qquad(a\in J,\ \tau_a\in B).
\]
In particular, the original request family is feasible if and only if $Q_{\cT}\ne\varnothing$.

\item If $B$ contains no requests, then $Q_B=\prod_i\mathcal P_i(r)$. Otherwise, $Q_B$ is obtained from crosses of width at most $k$ by intersections and coordinatewise surjective images.

\end{enumerate}
\end{lemma}

\begin{proof}
For (i), $\widetilde\rho_i$ is an ultrametric because triangles of original points satisfy the strong triangle inequality, while every triangle with distinct vertices involving an added point has two sides of length $D$ and the third of length at most $D$. For $0\le r<D$, the closed ball centred at an added point contains only that point, so the infinitely many added points give infinitely many parts in $\mathcal P_i(r)$.
To show that adding these points does not change which subfamilies of requests admit a nonexpansive selection, we choose $y_i^*\in Y_i$ for each $i$ and define $\pi_i:\widetilde Y_i\to Y_i$ to leave every original point unchanged and send every added point to $y_i^*$. These maps are nonexpansive and leave all requested values unchanged, so we can compose any selection in the enlarged spaces with the maps $\pi_i$ to obtain a nonexpansive selection in the original spaces that serves the same subfamily. Since every selection in the original spaces also works in the enlarged spaces, the two selection problems are equivalent for every subfamily of requests.

We prove (ii) by induction on the ball tree. At a leaf $B$, all domain distances are zero, so every nonexpansive coordinate map is constant on $B$. The possible constant configurations are exactly those in $\bigcap_{a:\tau_a\in B}\widetilde R_a$, as required.

Suppose that the claim holds for the children of $B$. A nonexpansive selection on $B$ restricts to one on each child $B_j$, whose coordinate images have diameter at most $r_j$. Each image lies in a ball of radius $r_j$ contained in the corresponding parent ball $C_i$, so $(C_1,\ldots,C_k)$ belongs to every set on the right-hand side of \eqref{eq:relation-dp}.

For the reverse implication, if $(C_1,\ldots,C_k)$ lies in that intersection, each child has a feasible selection with coordinate images contained in the specified parent balls $C_i$. We combine these selections on the disjoint children. Nonexpansiveness holds within each child, and if $\tau,\tau'$ belong to different children, then
\[
  \widetilde\rho_i\bigl(f_i(\tau),f_i(\tau')\bigr)
  \le r
  =U(\tau,\tau').
\]
Thus the combined maps are nonexpansive and serve all requests in $B$. At the root, this characterizes feasibility in the enlarged targets, which is equivalent to original feasibility by (i).

For (iii), a ball containing no requests admits constant coordinate maps into any specified tuple of target balls, so its feasible set is the whole product. Such factors can be omitted from intersections at a parent. Every feasible set associated with a ball containing requests is therefore obtained from crosses of width at most $k$ by intersections and coordinatewise surjective images. 

\end{proof}

Since the family under consideration is infeasible, the root set satisfies $Q_{\cT}=\varnothing$.
\paragraph{Counting maximal flats.}

Let $A=\prod_{i=1}^kA_i$, where every $A_i$ is infinite. For a finite union $V$ of coordinate flats, let $\mathcal M(V)$ denote the family of coordinate flats contained in $V$ that are maximal under inclusion. In addition, we define 
\(\mathcal M_d(V)=\{L\in\mathcal M(V):\dim L=d\}\)  and \( \nu_d(V)=|\mathcal M_d(V)|\).
For $V\subsetneq A$, its \emph{count vector} is\(p(V)=\bigl(\nu_{k-1}(V),\ldots,\nu_0(V)\bigr)\).

\begin{lemma}[Maximal coordinate flats]
\label{lem:flats}
The following statements hold.
\begin{enumerate}[label=(\roman*)]
\item A coordinate flat covered by finitely many coordinate flats is contained in one of them. Formally, for coordinate flats $L,L_1,\ldots,L_m\subseteq A$, if
\(
  L\subseteq\bigcup_{j=1}^mL_j\) then
\(  L\subseteq L_j\) for some \(j\in\{1,\ldots,m\} \).

\item Every finite union $V$ of coordinate flats has a unique representation by its maximal coordinate flats. More precisely, $\mathcal M(V)$ is finite and
\[
  V=\bigcup_{L\in\mathcal M(V)}L.
\]
For $V=\varnothing$, we have $\mathcal M(V)=\varnothing$ and $p(V)=(0,\ldots,0)$.

\item A finite union of proper coordinate flats remains proper:
if \(L_j\subsetneq A \) for \(j=1,\ldots,m\), then \(  \bigcup_{j=1}^mL_j\subsetneq A.
\)

\item Strict inclusion decreases the count vector lexicographically: for proper finite unions $V,W\subsetneq A$, if \(  V\subsetneq W\), then \(p(V)<_{\mathrm{lex}}p(W)\).

\item Coordinatewise surjective images preserve properness and cannot increase the number of maximal flats in any dimension. Specifically, if $q=\prod_iq_i:A\to A'=\prod_iA_i'$, where each $q_i:A_i\to A_i'$ is surjective and every $A_i'$ is infinite, then every proper finite union $V\subsetneq A$ satisfies
\[
  q(V)\subsetneq A' \;\; {\text{ and }} \;\;
  \nu_d(q(V))\le\nu_d(V), \; \text{ for }
   d=0,\ldots,k-1.
\]

\item Let $d\in\{0,\ldots,k-1\}$ and $c\ge0$. The number of maximal $d$-dimensional flats in an intersection is bounded by the counts in the two sets. If $V,W\subsetneq A$ are finite unions of coordinate flats and
\(  \sum_{h>d}\nu_h(V)\le c\), \(\sum_{h>d}\nu_h(W)\le c\), then
\begin{equation}
  \nu_d(V\cap W)\le\nu_d(V)+\nu_d(W)+c^2.
  \label{eq:intersection-count}
\end{equation}
A sharper bound holds when the intersection preserves the higher-dimensional counts of $V$:
\[
  \nu_h(V\cap W)=\nu_h(V)\quad\text{for every }h>d
  \quad\Longrightarrow\quad
  \nu_d(V\cap W)\le\nu_d(V).
\]
\end{enumerate}
\end{lemma}
\begin{proof}
We start with (i). Assuming that $L\nsubseteq L_j$ for every $j$, if $L\cap L_j\ne\varnothing$, the flat $L_j$ fixes at least one coordinate that is free in $L$ (otherwise $L\subseteq L_j$). Since each $A_i$ is infinite, we can choose the free coordinates of a point $x\in L$ outside the finitely many values fixed by the $L_j$, obtaining
\[
x\in L\setminus\bigcup_{j=1}^mL_j,
\]
a contradiction.

To prove claim (ii), let $V=\bigcup_jL_j$. By (i), every coordinate flat contained in $V$ is contained in some $L_j$, so $\mathcal M(V)$ consists exactly of the inclusion-maximal members of $\{L_1,\ldots,L_m\}$, proving finiteness and uniqueness. The claim for $V=\varnothing$ follow directly from the definitions.

For (iii), applying (i) with $L=A$ shows that a finite union of proper coordinate flats cannot equal $A$.

For (iv), suppose that $V\subseteq W$ and that $\mathcal M_h(V)=\mathcal M_h(W)$ for every $h>d$. We claim that
\[
\mathcal M_d(V)\subseteq\mathcal M_d(W).
\]
Indeed, each $L\in\mathcal M_d(V)$ is contained in some $K\in\mathcal M(W)$. If $\dim K>d$, then $K\in\mathcal M(V)$ by assumption, contradicting the maximality of $L$ in $V$. Thus $\dim K=d$, and containment between flats of equal dimension gives $L=K$. Descending through the dimensions, equal counts  force equal families, so the first unequal count is smaller for $V$. If all counts agree, then $\mathcal M(V)=\mathcal M(W)$ and $V=W$, proving (iv).

For (v), we have
\[
q(V)=\bigcup_{L\in\mathcal M(V)}q(L),
\; \; \text{ with } \;\;
\dim q(L)=\dim L.
\]
Each $q(L)$ is a proper coordinate flat, so $q(V)\subsetneq A'$ by (iii), applied in $A'$. The maximal flats of $q(V)$ are among the flats in this representation, and dimension is preserved, giving
\[
\mathcal M_d(q(V))
\subseteq
\{q(L):L\in\mathcal M_d(V)\}.
\]
Taking cardinalities proves (v).

For (vi), let
\[
V\cap W
=
\bigcup_{\substack{L\in\mathcal M(V)\\K\in\mathcal M(W)}}(L\cap K).
\]
Every nonempty $L\cap K$ is a coordinate flat, so each maximal $d$-dimensional flat of $V\cap W$ equals one of these intersections. Since $L\cap K$ has dimension $d$, both $L$ and $K$ have dimension at least $d$, and if one of them has dimension exactly $d$, then $L\cap K$ equals that flat, which lies in $\mathcal M_d(V)$ or $\mathcal M_d(W)$. Otherwise both dimensions exceed $d$, and there are at most $c^2$ such pairs. This gives Equation~\eqref{eq:intersection-count}.

Finally, suppose that $\nu_h(V\cap W)=\nu_h(V)$ for every $h>d$. The descending comparison used in (iv), applied to $V\cap W\subseteq V$, first gives equality of the maximal-flat families in all dimensions greater than $d$, and then gives
\[
\mathcal M_d(V\cap W)\subseteq\mathcal M_d(V).
\]
Taking cardinalities proves the final claim.
\end{proof}

We next show that the number of maximal flats in each dimension remains bounded under the two operations used in the construction.

\begin{lemma}[Bounds on maximal flats]
\label{lem:bounded-flats}
Let $V$ be obtained from coordinate crosses of width at most $k$ by finitely many binary intersections in a common product and coordinatewise surjective images, where all source and target coordinate sets are infinite. Then
\[
  \nu_d(V)\le b_d
  \quad {\text{ for }} \quad d=0,\ldots,k-1,
\]
where the constants $b_d$ are defined in Equation~\eqref{eq:flat-constants}.
\end{lemma}

\begin{proof}
Every set we are considering is a proper finite union of coordinate flats, by \cref{lem:flats}. We proceed by descending induction on $d$, assuming that $\nu_h(V)\le b_h$ has been proved for every $h>d$ and every set obtained by the stated operations. In particular,
\(\sum_{h>d}\nu_h(V)\le c_d.\)
The higher-dimensional count vector
\[
  p_{>d}(V)=\bigl(\nu_{k-1}(V),\ldots,\nu_{d+1}(V)\bigr)
\]
belongs to a set of $n_d=\prod_{h>d}(b_h+1)$ possible vectors. We can list these vectors in increasing lexicographic order, and let $s_V\in\{0,\ldots,n_d-1\}$ be the index of $p_{>d}(V)$. When $d=k-1$, there is only the empty vector, whose index is zero.

For this fixed dimension $d$, we prove the stronger estimate
\begin{equation}
  \nu_d(V)\le g_d(s_V),
  \; \; {\text{ with }} \;\;
  g_d(s)=(k+c_d^2)2^{n_d-1-s}-c_d^2,
  \label{eq:count-induction}
\end{equation}
by induction on the number of operations in a construction of $V$. The function $g_d$ is decreasing and satisfies $g_d(s)\ge k$ throughout its domain.
An initial cross has at most $k$ maximal flats, so it satisfies~Equation\eqref{eq:count-induction}.
If $V=q(W)$ is a coordinatewise surjective image, then \cref{lem:flats}(v) gives $\nu_d(V)\le\nu_d(W)$ and $s_V\le s_W$. So, the induction hypothesis and the monotonicity of $g_d$ give
\[
  \nu_d(V)\le\nu_d(W)\le g_d(s_W)\le g_d(s_V).
\]
Suppose instead that $V=W\cap Z$. By \cref{lem:flats}(iv), inclusion gives
\(
  s_V\le s_W\) and \(s_V\le s_Z.
\)
If $s_V=s_W$, the higher-dimensional counts of $V$ and $W$ agree, so the sharper bound in \cref{lem:flats}(vi) yields
\[
  \nu_d(V)\le\nu_d(W)\le g_d(s_W)=g_d(s_V).
\]
The same argument applies if $s_V=s_Z$. Otherwise both indices are at least $s_V+1$, so $s_V<n_d-1$ and Equation~\eqref{eq:intersection-count} gives
\[
  \nu_d(V)
  \le \nu_d(W)+\nu_d(Z)+c_d^2
  \le 2g_d(s_V+1)+c_d^2
  =g_d(s_V).
\]
This proves \eqref{eq:count-induction} for every construction. Since $g_d(s_V)\le g_d(0)=b_d$, the induction on $d$ is complete.
\end{proof}
Since every radius used in the construction is smaller than $D$, each $\mathcal P_i(r)$ is infinite. By \cref{lem:ball-feasibility}(iii) and \cref{lem:flats,lem:bounded-flats}, the feasible set $Q_B$ of every ball $B$ containing requests is therefore a proper finite union of coordinate flats with $\nu_d(Q_B)\le b_d$ for $d=0,\ldots,k-1$, so these count vectors take at most $H$ different values.

\paragraph{Size of a minimal infeasible family.}
Since the request family is finite and infeasible, we can choose an infeasible subfamily indexed by $J_0\subseteq J$ such that every proper subfamily is feasible. We now compute all feasible sets using only the requests in $J_0$. A branch containing none of these requests contributes the whole product to Equation~\eqref{eq:relation-dp}, so we can remove it without changing the feasible sets at the remaining vertices. If several requests are attached to one leaf, we add an auxiliary child of height zero for each request $a$, assign $\widetilde R_a$  to that child, and use identity maps on the new edges. Each leaf then represents exactly one request in $J_0$, and every branch contains at least one such request.

We first bound the number of branching vertices along a path. Let $B$ have $m\ge2$ children and write
\[
  S_j=q_{r_j,r}(Q_{B_j}),
  \qquad
  Q_B=\bigcap_{j=1}^m S_j.
\]
For every $j$, we have $Q_B\subsetneq S_j$, because equality would allow us to remove the requests in all other children without changing $Q_B$ or any feasible set between $B$ and the root. The root set would then remain empty after removing at least one request, contradicting the choice of $J_0$. By \cref{lem:flats}(iv) and (v), we obtain
\[
  p(Q_B)<_{\mathrm{lex}}p(S_j)
  \le_{\mathrm{lex}}p(Q_{B_j}).
\]
Thus, as we follow a path towards the root, the count vector strictly decreases at every branching vertex and cannot increase at a vertex with only one child. Since there are at most $H$ possible vectors, each path contains at most $H-1$ branching vertices.

We next bound the number of children at a vertex by considering the successive intersections
\[
  I_j=\bigcap_{\ell=1}^j S_\ell
  \qquad j=1,\ldots,m.
\]
For every $j\ge2$, we have $I_j\subsetneq I_{j-1}$. Indeed, if these sets were equal, omitting $S_j$ would leave the full intersection $Q_B$ unchanged, so we could remove all requests below child $j$ without changing the empty feasible set at the root, again contradicting minimality. Hence
\[
  p(I_m)<_{\mathrm{lex}}\cdots<_{\mathrm{lex}}p(I_1).
\]
Each $I_j$ is obtained by the operations in \cref{lem:bounded-flats}, so these $m$ distinct vectors belong to the same set of at most $H$ possibilities, giving $m\le H$.

To count the leaves, we contract every edge whose parent has only one child, which preserves the number of leaves. Every internal vertex of the resulting tree has at most $H$ children, and each root-to-leaf path contains at most $H-1$ internal vertices, so
\[
  |J_0|
  =\#\{\text{leaves}\}
  \le H^{H-1}
  \le H^H
  =F(k).
\]
Thus $J_0$ is the required finite witness, completing the proof of the \nameref{thm:witness}.\qed

\section{Tracker in ultrametrics}
\label{sec:ultra}

We now construct the tracking rule of Lemma~\ref{lem:key} for ultrametric coordinate spaces, using the ball partitions and trees introduced in \cref{sec:prelim-ultrametrics}. Movement is still measured by the sum of the coordinate distances, and we show that the tracker's expected movement is at most a factor depending only on $k$ times that of the offline path. The main difficulty is that new information can change the conditional distributions supplied to the tracker, and therefore its choices, even when the offline path does not move.

To choose a configuration, the tracker uses approximate probabilities describing the offline servers' positions. For each radius $r$ in a finite set of radii, we consider every nonempty group of servers and every choice of one closed ball of radius $r$ in each of their spaces, and estimate the probability that all servers in the group lie in their chosen balls at the same time. These probabilities describe both individual positions and the dependence between them. In \cref{sec:selector}, we construct a fixed map, called a selector, that turns these estimates into a serving configuration, and in \cref{sec:information} we specify when the estimates are updated and bound the resulting movement.

For the extension to general metrics in \cref{sec:general}, we also allow the observations to contain more information than the request history and the conditional distributions to assign a small probability to configurations that do not serve the current request, while requiring the tracker itself to serve every request.
\subsection{Profiles of joint ball probabilities}
\label{sec:selector}

For the given finite ultrametric spaces $(X_i,d_i)$, we construct a fixed map $A$, called a \emph{selector}, that sends a vector $v$ of approximate probabilities to a configuration $A(v)\in\X=\prod_{i=1}^kX_i$. Each entry of $v$ estimates the probability that all servers in a specified group lie in specified balls.
We allow an absolute error of at most $\eta>0$ in each estimate and a probability of at most $\eps\ge0$ that a random configuration fails to serve a request. Both $\eta$ and $\eps$ will be chosen sufficiently small, depending only on $k$. If a distribution on $\X$ has joint ball probabilities within $\eta$ of the corresponding estimates in $v$ and serves a request with probability at least $1-\eps$, we require $A(v)$ to serve that request exactly. Since $A(v)$ depends only on $v$, this one configuration must serve every request satisfying that condition, even when different distributions give the required guarantee.

To control movement, we define an ultrametric on the finite set of input vectors introduced below and require $A$ to be Lipschitz in each coordinate with respect to this distance. This bounds the change in each server's position in terms of the distance between the input vectors. We apply the Witness Lemma (\cref{thm:witness}) with these vectors as the points of $\cT$ and the spaces $X_i$ as the targets, so it is enough to satisfy every subfamily of at most $F=F(k)$ serving constraints with the same Lipschitz bound. In \cref{sec:information}, we will explain how to update the estimates over time and bound the resulting movement.

\paragraph{Probability profiles.} If every $X_i$ is a singleton, each request specifies positions already occupied in the unique configuration, so a constant tracker is enough.  Otherwise, we  choose integers $j_-\le j_+$ such that  $2^{j_-} < d_i(x_i,y_i) \le 2^{j_+}$ for every $i \in [k]$ and  every pair of distinct points $x_i,y_i \in X_i$.
For $j\in J=[j_-,j_+]\cap\mathbb Z$, let $\mathcal P_i(j)$ be the partition of $X_i$ into closed $2^j$-balls.  
For example, at radius $2^{j_-}$, the balls are singletons because no other position lies within that distance of a given $x_i\in X_i$, while at radius $2^{j_+}$ the only ball is $X_i$.

Let $\cA$ consist of all triples $\alpha=(j,I,\mathbf B)$, where $j\in J$, $\varnothing\ne I\subseteq[k]$, and $\mathbf B=(B_i)_{i\in I}$ with $B_i\in\mathcal P_i(j)$. Each triple specifies the event that every server in $I$ lies in its chosen ball. Let $f_\alpha$ be the indicator of this event, $p_\mu(\alpha)$ its probability under a distribution $\mu$ on $\X$, and $c_\alpha$ the common radius of the balls. More formally,
\begin{equation}
  f_\alpha(x)=\prod_{i\in I}\ind_{\{x_i\in B_i\}},\qquad
  p_\mu(\alpha)=\E_\mu f_\alpha,\qquad
  c_\alpha=2^j.
  \label{eq:moments}
\end{equation}

\begin{definition}[Profiles and compatibility]
Let $m\ge1$ be an integer and set $\eta=1/m$.
\begin{itemize}
\item A \emph{profile} is a vector $v=(v_\alpha)_{\alpha\in\cA}$ in which each entry $v_\alpha$ represents an estimate of the probability of the joint ball event indexed by $\alpha$. We require these estimates to be multiples of $\eta$ between zero and one, so the set of profiles is $\V=\{0,\eta,\ldots,1\}^{\cA}$. For $v,w\in\V$, define
\begin{equation}
  U(v,w)=\max\{c_\alpha:v_\alpha\ne w_\alpha\},
  \label{eq:profile-metric}
\end{equation}
where the empty maximum is zero. Since $c_\alpha$ is the radius of the balls defining event $\alpha$, this distance is the largest radius at which the two profiles give different estimates.

\item A distribution $\mu$ on $\X$ is \emph{compatible} with $v$ when every estimate differs from the corresponding probability under $\mu$ by at most $\eta$, that is,
\[
  |v_\alpha-p_\mu(\alpha)|\le\eta
  \qquad(\alpha\in\cA).
\]

\item When the configuration is fixed at $x\in\X$, every ball event either holds or does not, so its probability is either one or zero. The \emph{exact profile} of $x$ is the vector $v^x\in\V$ defined by
\[
  v^x_\alpha=f_\alpha(x)=p_{\delta_x}(\alpha)\in\{0,1\}
  \qquad(\alpha\in\cA),
\]
where $\delta_x$ is the point mass at $x$.
\end{itemize}
\end{definition}

For $R\ge0$, we have $U(v,w)\le R$ precisely when the profiles agree on every entry associated with a radius greater than $R$. To see why $U$ is an ultrametric, consider a third profile $z$ and observe that if $v_\alpha\ne w_\alpha$, then either $v_\alpha\ne z_\alpha$ or $z_\alpha\ne w_\alpha$. Thus every radius contributing to $U(v,w)$ also contributes to at least one of $U(v,z)$ and $U(z,w)$, which gives
\[
  U(v,w)\le\max\{U(v,z),U(z,w)\}.
\]

Every distribution has a compatible profile, because rounding each of its joint ball probabilities to a nearest grid point changes it by at most $\eta$. Some profiles may have no compatible distribution, but the selector will still be defined on them and satisfy the same Lipschitz bound, although they impose no serving requirements.

\paragraph{Grouping balls.} We consider one of the radii $2^j$, with $j \in J$, used to define the probability profiles. For each server $i$, we start with the  corresponding partition $\cP_i(j)$ of $X_i$ into balls of radius $2^j$. We keep a ball separate if it contains a position specified for server $i$ by one of the requests and merge the remaining balls, if any, into one set. Since a family of at most $F$ requests specifies at most $kF$ positions in total, the resulting partition of each $X_i$ has at most $kF+1$ sets.

\begin{lemma}[Grouping balls]
\label{lem:categories}
Let $j \in J$  and, for each coordinate $i$, chose a family  $\mathcal B_i\subseteq\mathcal P_i(j)$ of $q_i$ balls. We define \[Q_i(x_i)=
\begin{cases} B, & x_i\in B\text{ for some }B\in\mathcal B_i,\\
\ast, & x_i\notin\bigcup_{B\in\mathcal B_i}B,
\end{cases}
\; \text{ and } \; Q(x)=(Q_1(x_1),\ldots,Q_k(x_k)),
\]
where the symbol $*$ represents all balls that were not selected.  For a probability distribution $\mu$ on $\X$, we denote by $\mu_Q$ the distribution of $Q(Z)$ when $Z$ is a random configuration with distribution $\mu$. If two distributions $\mu, \nu$ on $\X$ satisfy \(|p_\mu(j,I,\bB)-p_\nu(j,I,\bB)|\le2\eta\), for every nonempty $I\subseteq[k]$ and every choice $B_i\in\cB_i$, $i\in I$. Then
\[\normtv{\mu_Q-\nu_Q}\le\eta\left(\prod_{i=1}^k(1+2q_i)-1\right).
\]
\end{lemma}
\begin{proof}
By definition of $Q_i$, we have \( \ind_{\{Q_i(x_i)=B\}}=\ind_{\{x_i\in B\}}\), \(B \in \cB_i\), and 
\(\ind_{\{Q_i(x_i)=\ast\}}=1-\sum_{B\in\mathcal B_i}\ind_{\{x_i\in B\}}\).
For each tuple $z\in\prod_i(\mathcal B_i\cup\{\ast\})$, we denote
\(\ind_{\{Q(x)=z\}}=\prod_{i=1}^k\ind_{\{Q_i(x_i)=z_i\}}\) and expand the factors for which $z_i=\ast$.
For a nonempty set $I\subseteq[k]$ and a choice of balls $B_i\in\mathcal B_i$, the corresponding joint ball term occurs in $2^{|I|}$ of these expansions, because each coordinate $i\in I$ allows either $z_i=B_i$ or $z_i=\ast$, while every coordinate outside $I$ must have $z_i=\ast$. Each occurrence has coefficient $1$ or $-1$, and there are $\prod_{i\in I}q_i$ choices of balls for each $I$. The constant term cancels when we subtract expectations under $\mu$ and $\nu$, while the hypothesis bounds the difference for every joint ball term by $2\eta$. The triangle inequality therefore gives
\[
\begin{aligned}
  \normtv{\mu_Q-\nu_Q}
  &=\frac12\sum_{z\in\prod_i(\mathcal B_i\cup\{\ast\})}
    |\mu_Q(z)-\nu_Q(z)|\\
  &\le\eta\sum_{\varnothing\ne I\subseteq[k]}
    2^{|I|}\prod_{i\in I}q_i=\eta\left(\prod_{i=1}^k(1+2q_i)-1\right).
\end{aligned}
\]
\end{proof}
Expanding the factors with $z_i=\ast$ produces joint ball events involving different subsets of coordinates, which is why the profiles include probabilities for every nonempty subset.
For the families of at most $F$ requests considered below, we have $q_i\le kF$, so we define
\begin{equation}
  \Gamma=(1+2kF)^k.
  \label{eq:gamma}
\end{equation}
The lemma gives $\normtv{\mu_Q-\nu_Q}\le\eta\Gamma$, which allows us to choose two random tuples together, one with distribution $\mu_Q$ and the other with distribution $\nu_Q$, so that they differ with probability at most $\eta\Gamma$.
\begin{theorem}[Robust Lipschitz selector]
\label{thm:selector}
Let $\eps\ge0$. If
\begin{equation}
  F\eps+(2F-2)\eta\Gamma<1,
  \label{eq:selector-condition}
\end{equation}
there is a fixed map $A:\V\to\X$ such that:
\begin{enumerate}[label=(\roman*)]
\item $d_i(A_i(v),A_i(w))\le2U(v,w)$, for every $i\in[k]$ and every $v,w\in\V$;
\item For every $v\in\V$ and every coordinate cross $R$ of width at most $k$, if some probability distribution compatible with $v$ assigns probability at least $1-\eps$ to $R$, then $A(v)\in R$;
\item $A(v^x)=x$ for every $x\in\X$.
\end{enumerate}
\end{theorem}

\begin{proof}
We start by proving \emph{Claims (i) and (ii)}. To do so, we construct the selector in three steps.

\smallskip
\noindent \emph{1. Reduce to a small family of constraints.}
At each profile $v$, we force every  serving constraint justified by a compatible distribution as in (ii). This is a finite family because $\V$ and the collection of coordinate crosses of width at most $k$ are finite. By the \nameref{thm:witness}, applied to $(\V,2U)$, it is enough to satisfy every subfamily of at most $F$ constraints by coordinate maps on $\V$ that are $2$-Lipschitz with respect to $U$. The empty family admits constant maps, so we consider constraints $(v^a,R_a)$, $a=1,\ldots,n$, with $1\le n\le F$. For each $a$, we choose a distribution $\mu_a$ compatible with $v^a$ such that $\mu_a(R_a)\ge1-\eps$. We represent each $R_a$ by at most $k$ options and let
\[
  S_i=\{z\in X_i:(i,z)\text{ is an option of some }R_a\},
\]
so that
\(\sum_{i=1}^k|S_i|\le kn\le kF.
\)
We form the ball tree of the request labels with pseudodistance $U(v^a,v^b)$, keeping labels with the same profile as separate leaves attached at height zero. After suppressing vertices with only one child, the tree has $n$ leaves and at most $2n-2$ edges. Its heights are measured using $U$, although the Witness Lemma is applied to $2U$.
At each node $u$, we choose a descendant label $a(u)$ and assign \(v_u=v^{a(u)}\), \( \mu_u=\mu_{a(u)}.\)
If $u$ is the parent of $w$ and has height $R$, then $U(v_u,v_w)\le R$, because both chosen labels belong to the ball represented by $u$.

\smallskip
\noindent \emph{2. Choose configurations jointly along the tree.}
For an edge from a parent $u$ of height $R$ to a child $w$ we use the radius
\[r_{uw}=\begin{cases}
    2R, & R>0,\\
    2^{j_-}, & R=0.
\end{cases}
\]
We let $Q^{uw}$ be the map from \cref{lem:categories} at this radius, selecting precisely the balls that contain a point of $S_i$  at coordinate $i$. There are at most $|S_i| \le kF$ selected balls in each coordinate.\\
When $R>0$ and $2R\le2^{j_+}$, the profiles $v_u,v_w$ agree on all entries at radius $2R$, since $U(v_u,v_w)\le R<2R$. Compatibility therefore gives
\[
  |p_{\mu_u}(\alpha)-p_{\mu_w}(\alpha)|\le2\eta
\]
for every joint ball event at that radius. When $R=0$, the profiles are equal, so the same estimate holds for the finest partition, whose balls are singletons. If $2R>2^{j_+}$, every coordinate space is a single ball and $Q^{uw}$ is constant.\\
In all cases, \cref{lem:categories} and the coupling observation given after that lemma allow us to choose the two outputs of $Q^{uw}$ together with probability of disagreement at most $\eta\Gamma$. We then sample configurations from $\mu_u$ and $\mu_w$ conditional on those outputs, obtaining a coupling of the full distributions.  By \cref{lem:tree-coupling}, these edge couplings extend to a joint family of random configurations $(Z_u)_u$ such that
\[
  Z_u\sim\mu_u,  \;\; \text{ and } \;\;
  \Pr\bigl(Q^{uw}(Z_u)\ne Q^{uw}(Z_w)\bigr)\le\eta\Gamma
\]
for every edge $(u,w)$.\\
Each leaf fails to serve its requiest with probability at most $\eps$. Since there are $n$ leaves and at most $2n-2$ edges, the union bound and \eqref{eq:selector-condition}  give probability at least \(1-n\eps-(2n-2)\eta\Gamma\) that every leaf serves its request and the two outputs agree on every edge. We simply choose one realization satisfying all these conditions.

\smallskip
\noindent \emph{3. Construct the Lipschitz coordinate maps.}  At each leaf $a$, we choose a served option $(i_a,z_a)$, so that $Z_{a,i_a}=z_a$. We use these chosen values to define partial coordinate maps, becuase two positions represented by $\ast$ need not to be close.\\
We follow a chosen value $z_a$ from its leaf towards the root. On the first edge, agreement of the outputs places the parent sample in the selected ball containing $z_a$. This argument continues along the path because the radii $r_{uw}$ do not decrease towards the root and every ball containing $z_a$ is selected, as $z_a\in S_{i_a}$.\\
For two leaves $a,b$ with $i_a=i_b=i$, their lowest common ancestor has height $R=U(v^a,v^b)$. If $R>0$, its $i$th coordinate belongs to both balls of radius $2R$ containing $z_a$ and $z_b$, so $d_i(z_a,z_b)\le2R$. If $R=0$, the balls used along both paths are singletons, so $z_a=z_b$. Hence
\[
  d_i(z_a,z_b)\le2U(v^a,v^b)
  \qquad\text{whenever }i_a=i_b=i.
\]
In particular, equal profiles receive equal assigned values, so $v^a\mapsto z_a$ defines a partial $2$-Lipschitz map in each coordinate.\\
By \cref{lem:nearest}, applied with domain distance $2U$, we extend each partial map to all of $\V$ with the same Lipschitz bound, using a constant map when no value has been assigned in that coordinate. Every request in the chosen family remains served because its chosen option is preserved.
\medskip

Every subfamily of at most $F$ constraints therefore admits maps with the required properties, so the \nameref{thm:witness} gives a single selector satisfying (i) and (ii).\\

We now prove \emph{Claim (iii).} For $x\in\X$, the distribution $\delta_x$ is compatible with $v^x$ and assigns probability one to each single-option request requiring coordinate $i$ to equal $x_i$. Applying (ii) to these requests gives $A_i(v^x)=x_i$ for every $i\in[k]$, and hence $A(v^x)=x$.
\end{proof}

We use the parameters
\begin{equation}
  m=4F\Gamma,\qquad
  \eta=\frac1m,\qquad
  \eps=\frac1{4F}.
  \label{eq:profile-parameters}
\end{equation}
They depend only on $k$ and satisfy
\[
  F\eps+(2F-2)\eta\Gamma
  =\frac34-\frac1{2F}<\frac34,
\]
so the theorem applies.

For any sequence of profiles, property (i) gives
\[
  \sum_{t=1}^T d\bigl(A(v_{t-1}),A(v_t)\bigr)
  \le2k\sum_{t=1}^T U(v_{t-1},v_t).
\]
In \cref{sec:information}, we therefore update the profiles so that they remain compatible with the supplied distributions while controlling the sum on the right.
\subsection{Estimating the movement cost}
\label{sec:information}

We now specify how the tracker updates the approximate probabilities
supplied to the selector. Rounding each probability at every step could
make the tracker move even in response to an arbitrarily small change.
Instead, we keep each estimate as long as its error is at most $\eta$.
We analyze this rule using a quadratic potential. We bound its increase
in terms of the offline movement and use its expected decrease during
profile updates to pay for the tracker's movement.

We use the parameters $m,\eta,\eps$ from Equation~\eqref{eq:profile-parameters} and a fixed selector $A:\V\to\X$ from \cref{thm:selector}. Given the initial configuration $s$, we set $v_0=v^s$ and $x_0=s$. At time $t$, after receiving the request $r_t$ and the distribution $\mu_t$, we update each entry by
\begin{equation}
 v_{\alpha,t}=
 \begin{cases}
 v_{\alpha,t-1},
   & |p_{\mu_t}(\alpha)-v_{\alpha,t-1}|\le\eta,\\
 \text{a nearest point of }\{0,\eta,\ldots,1\}\text{ to }p_{\mu_t}(\alpha),
   & \text{otherwise}.
 \end{cases}
 \label{eq:hysteresis}
\end{equation}
When two values in $\{0,\eta,\ldots,1\}$ are both nearest to a probability, we choose the smaller one, and after updating the profile we move to $x_t=A(v_t)$. Every estimate has error at most $\eta$, so $v_t$ is compatible with $\mu_t$. An estimate that we replace has error at most $\eta/2$, which means that its probability must change by more than $\eta/2$ before another update is needed. If each coordinate space contains only one point, the tracker stays at the unique configuration and serves every request without moving.
\begin{theorem}[Ultrametric posterior tracker]
\label{thm:ultra-tracker}
Let $(X_i,d_i)$, $i\in[k]$, be nonempty finite ultrametric spaces, let $\X=\prod_{i=1}^kX_i$ with  $d(x,y)=\sum_{i=1}^k d_i(x_i,y_i)$, and let $s\in\X$. On a finite probability space, consider a filtration $(\F_t)_{t=0}^T$, $\F_t$-measurable requests $r_t$ with at most $k$ options, and random configurations $Z_0,\ldots,Z_T$ with $Z_0=s$ almost surely. Define
\[
 \mu_t(x)=\Prb(Z_t=x\mid\F_t)
 \qquad(x\in\X,\ 0\le t\le T),
\]
and suppose that
\( \Prb(Z_t\text{ serves }r_t\mid\F_t)\ge1-\eps, 1\le t\le T\),
almost surely, where $\eps$ is given by Equation~ \eqref{eq:profile-parameters}. The variables $Z_t$ need not be $\F_t$-measurable, and the filtration may contain more information than the request history. The deterministic rule above, supplied at time $t$ with $(r_t,\mu_t)$, starts at $s$, serves every request almost surely, and satisfies
\begin{equation}
 \E\sum_{t=1}^T d(x_{t-1},x_t)
 \le U_k\E\sum_{t=1}^T d(Z_{t-1},Z_t),
 \qquad
 U_k=\frac{16}{3}\,k2^k m^2.
 \label{eq:ultra-bound}
\end{equation}
\end{theorem}
\begin{proof}
If every $X_i$ is a singleton, the claim is immediate. Otherwise,
the update rule \eqref{eq:hysteresis} keeps $v_t$ compatible with $\mu_t$.
Since $r_t$ is $\F_t$-measurable, the service assumption means that
$\mu_t$ assigns probability at least $1-\eps$ to the configurations
serving $r_t$, almost surely. Thus $x_t=A(v_t)$ serves $r_t$ by
\cref{thm:selector}(ii), and $x_0=A(v^s)=s$ by \cref{thm:selector}(iii).

To bound movement, we compare each stored estimate with the indicator
of the corresponding event at the actual offline configuration. This
gives the potential
\[
  \Phi(z,v)=\sum_{\alpha\in\cA} c_\alpha\bigl(f_\alpha(z)-v_\alpha\bigr)^2.
\]
We analyze the change in $\Phi$ in two steps. First we move the offline
configuration from $Z_{t-1}$ to $Z_t$ with the profile fixed at $v_{t-1}$.
Then we update the profile from $v_{t-1}$ to $v_t$ with the offline
configuration fixed at $Z_t$.

\smallskip
\noindent\emph{Offline movement.}
For fixed $v$, the squared error $(f_\alpha(z)-v_\alpha)^2$ lies in
$[0,1]$ and changes only if $f_\alpha(z)$ changes. Hence
\begin{equation}
  |\Phi(z',v)-\Phi(z,v)|
  \le \sum_\alpha c_\alpha |f_\alpha(z')-f_\alpha(z)|
  \le 2^{k+1}d(z,z').
  \label{eq:feature-movement}
\end{equation}
To see the second inequality, fix a radius $2^j$ and a nonempty
$I\subseteq[k]$. As the tuple of balls $\mathbf B$ varies, the events
indexed by $(j,I,\mathbf B)$ partition $\X$, so at most two indicators
change. A change requires $d_i(z_i,z'_i)>2^j$ for some $i\in I$.
Since each $i$ belongs to $2^{k-1}$ such sets $I$, summing over all
sets and radii gives
\[
  \sum_\alpha c_\alpha |f_\alpha(z')-f_\alpha(z)|
  \le 2\cdot 2^{k-1}\sum_{i=1}^k
     \sum_{\substack{j\in J\\ 2^j<d_i(z_i,z'_i)}} 2^j
  \le 2^{k+1}d(z,z'),
\]
where the inner sum is at most $2d_i(z_i,z'_i)$.

\smallskip
\noindent\emph{Profile update.}
Write $p_{\alpha,t}=p_{\mu_t}(\alpha)=\E[f_\alpha(Z_t)\mid\F_t]$.
For any $\F_t$-measurable estimate $q\in[0,1]$, expanding the square
and using $f_\alpha^2=f_\alpha$ gives
\[
  \E\bigl[(f_\alpha(Z_t)-q)^2\mid\F_t\bigr]
  =p_{\alpha,t}(1-p_{\alpha,t})+(p_{\alpha,t}-q)^2.
\]
Since the update rule is deterministic, both $v_{\alpha,t-1}$ and
$v_{\alpha,t}$ are $\F_t$-measurable. The conditional variance
$p_{\alpha,t}(1-p_{\alpha,t})$ therefore cancels when we compare the
two estimates. Let $D_t=\{\alpha:v_{\alpha,t}\ne v_{\alpha,t-1}\}$
be the set of updated entries. For each $\alpha\in D_t$, the error in
estimating $p_{\alpha,t}$ exceeds $\eta$ before the update and is at most
$\eta/2$ afterwards. Thus
\[
  \E\bigl[\Phi(Z_t,v_{t-1})-\Phi(Z_t,v_t)\mid\F_t\bigr]
  \ge \frac{3\eta^2}{4}\sum_{\alpha\in D_t}c_\alpha
  \ge \frac{3\eta^2}{8k}\,d(x_{t-1},x_t).
\]
The last inequality follows from \cref{thm:selector}(i), since
\[
  d(x_{t-1},x_t)\le 2kU(v_{t-1},v_t)
  \le 2k\sum_{\alpha\in D_t}c_\alpha.
\]

Taking expectations and applying \eqref{eq:feature-movement} to the
offline move gives
\[
  \frac{3\eta^2}{8k}\,\E d(x_{t-1},x_t)
  \le 2^{k+1}\E d(Z_{t-1},Z_t)
     +\E\bigl[\Phi(Z_{t-1},v_{t-1})-\Phi(Z_t,v_t)\bigr].
\]
Summing over $t$ telescopes the potential terms. Since
$\Phi(Z_0,v_0)=\Phi(s,v^s)=0$ and $\Phi(Z_T,v_T)\ge0$, we obtain
\eqref{eq:ultra-bound} with
$U_k=2^{k+1}\cdot 8k/(3\eta^2)=\frac{16}{3}\,k2^k m^2$.
\end{proof}

\section{Tracker in general metrics}
\label{sec:general}

We now prove \cref{lem:key} for arbitrary finite coordinate metrics.
In this section, write $M_i=X_i$ for the metric space of server $i$,
so the configuration space is $\X=\prod_{i=1}^k M_i$ with movement
distance $d(x,y)=\sum_i d_i(x_i,y_i)$.

At time $t$, the tracker receives the joint posterior $\mu_t$ of the
current configuration of a serving offline path. For each server $i$, we use its marginal
posterior $\mu_{i,t}$ to maintain an ordered pool $A_{i,t}$ of $M$
representatives containing every point of marginal mass at least
$\theta$. We project the offline server's position in $M_i$ to a distribution on
this pool and encode the pool in a fixed ultrametric $\mathcal U_i$.
The resulting joint distribution on $\prod_i\mathcal U_i$ is supplied
to the ultrametric tracker, whose output is decoded separately in each
coordinate.

This approach requires the following ingredients:
\begin{itemize}
\item A pool for one server whose total expected movement is at most
$M$ times that of the corresponding offline coordinate path
(Section~\ref{sec:pool}).
\item A projection onto that pool whose expected movement is bounded
by a multiple of the combined movement of the offline server and the representatives
(Section~\ref{sec:projection}).
\item An encoding of the moving pool in a fixed ultrametric, with
controlled distortion and changes, together with a decoding map
(Section~\ref{sec:encoding}).
\end{itemize}
We construct these three ingredients for a single server first.
The final two parts of Section~\ref{sec:encoding} combine the coordinates,
specify the input to the ultrametric tracker, and interpret its output.
Section~\ref{sec:complete-tracker} then specifies the full tracker and
proves its total movement bound.

\subsection{Maintaining a pool of probable locations}
\label{sec:pool}

Fix one server $i$ with finite metric $(M_i,d_i)$. For the single-server
constructions in Sections~\ref{sec:pool}--\ref{sec:encoding}, write
$(X,d)=(M_i,d_i)$ and suppress the server index on the starting point
$s$, the offline coordinate path $Z_t$, its posterior $\mu_t$, and the pool $A_t$.
Thus $Z_t$ describes only the position of this server, and $\mu_t$ is
its marginal posterior given the common filtration $(\F_t)$.
We restore the server indices when specifying the tracker's input in
Section~\ref{sec:encoding}. For $0<\theta\le1$, set
\begin{equation}
 q=\left\lceil\frac6\theta\right\rceil,\qquad
 Q=2^q,\qquad M=Q^2=4^{\lceil6/\theta\rceil},\qquad
 \alpha_j=\frac1{\lceil\sqrt j\rceil}\quad(1\le j\le M).
 \label{eq:pool-parameters}
\end{equation}
Define
\begin{equation}
 S_M=\sum_{j=1}^M\alpha_j,\qquad
 \ell_M=\sum_{j=1}^M\alpha_j^2,\qquad
 \gamma=\frac{\theta\ell_M-4(1-\theta)}{S_M}.
 \label{eq:pool-gamma}
\end{equation}
These constants are positive.  Indeed, grouping indices with
$\lceil\sqrt j\rceil=r$ gives
\[
 S_M=2Q-\sum_{r=1}^Q\frac1r<2Q,\qquad
 \ell_M=2\sum_{r=1}^Q\frac1r-\sum_{r=1}^Q\frac1{r^2}
 >2\log Q-2\ge\frac8\theta-2.
\]
Here $\log2>2/3$.  Consequently
\begin{equation}
 \theta\ell_M-4(1-\theta)>4,
 \qquad \frac{S_M}{\gamma}<M.
 \label{eq:pool-factor}
\end{equation}

The following elementary inequality supplies the replacement rule.  Its
proof, independent of the online construction, is in
\cref{sec:interval-proof}.

\begin{lemma}[Rank-weighted interval inequality]
\label{lem:interval}
Let $0<z_1\le\cdots\le z_M$ and $0\le s_i\le z_i$.  Put
$n(u)=|\{i:s_i\ge u\}|$.  With the integrand interpreted as zero when
$n(u)=0$, the weights in \eqref{eq:pool-parameters} satisfy
\begin{equation}
 \sum_{i=1}^M\frac{\alpha_i}{z_i}
       \int_0^{s_i}\alpha_{n(u)}\,du\le4.
 \label{eq:interval}
\end{equation}
\end{lemma}

\begin{theorem}[Representative Pool Lemma]
\label{thm:pool}
Consider a random offline coordinate path $Z_0=s$, $Z_1, \dotsc, Z_T \in X$,
a filtration $\F_t$, and $\mu_t=\Law(Z_t\mid\F_t)$.
There is a deterministic online algorithm maintaining a multiset of
representatives $A_t = (a_1(t),\ldots,a_M(t))$ over $t=1, \dotsc, T$ with the
following properties.
It starts with $a_1(0) = \dotsb = a_M(0)=s$.
At each time step $t$, it receives $\mu_t$
and updates $A_{t-1}$ to $A_t$ in such a way that
$r\in A_t$ for each $r\in X$ with $\mu_t(r)\geq \theta$ and
\begin{equation}
 \E\sum_{t,j}d(a_j(t-1),a_j(t))
 \le M\E\sum_t d(Z_{t-1},Z_t).
 \label{eq:pool-movement}
\end{equation}
\end{theorem}

\begin{proof}
At time $t$, we start with $A=A_{t-1}$ and keep $\mu_t$ fixed. While there is a point $r\in X\setminus A$ with $\mu_t(r)\ge\theta$, we replace one representative by $r$ so that \eqref{eq:paying-replacement} holds. We resolve all choices using fixed orders on points and representative indices, and set $A_t$ equal to the pool when no such point remains. The argument below proves that each required replacement exists and that the process terminates.

For $x\in X$, let $d_{(j)}(x,A)$ denote the $j$th smallest distance between $x$ and the representatives in $A$, counting repetitions. We define
\[
 f_A(x)=\sum_{j=1}^M\alpha_j d_{(j)}(x,A)
 \qquad\text{and}\qquad
 \Phi=\sum_{x\in X}\mu_t(x)f_A(x).
\]
During the replacements at time $t$, the distribution $\mu_t$ is fixed, and $\Phi$ is the potential used in the update rule above.
Since $\sum_{j=1}^M\alpha_j=S_M$, the function $f_A$ is $S_M$-Lipschitz. We define the increment caused by updating the posterior while retaining the old pool by
\[
 D_t=\sum_{x\in X}\bigl(\mu_t(x)-\mu_{t-1}(x)\bigr)
                         f_{A_{t-1}}(x).
\]
Because $A_{t-1}$ is $\F_{t-1}$-measurable, the tower property gives
\[
 \E D_t
 =\E\bigl[f_{A_{t-1}}(Z_t)-f_{A_{t-1}}(Z_{t-1})\bigr]
 \le S_M\E d(Z_{t-1},Z_t).
\]

We update $A$ as follows. For $r\in X\setminus A$
such that $\mu_t(r)\geq \theta$,
we order representatives by
$z_i=d(a_i,r)>0$, and put $z_0=0$ and $\beta_i=\alpha_i/z_i$.
Let $\Delta_i f=f_{A-a_i+r}-f_A$.  At $r$, insertion of a zero distance
gives
\[
 \Delta_i f(r)=-\sum_{j=1}^i\alpha_j(z_j-z_{j-1})
 \le-\alpha_i z_i,
 \qquad \sum_i\beta_i\Delta_i f(r)\le-\ell_M.
\]
At another point $x$, put $v=d(x,r)$, $u_i=d(x,a_i)$, and
$s_i=\pos{v-u_i}$.  The triangle inequality gives $s_i\le z_i$.
If $u_i\ge v$, the update of $a_i$ to $r$ does not increase $f_A(x)$.
Otherwise, the $i$th distance from $u_i$ to $v$ increases;
its rank at an intermediate value $m$ is $|\{j:u_j\le m\}|$,
except at finitely many tie values, which do not affect the integral.
Changing variables from $m$ to $v-m$ gives
\[
 \Delta_i f(x)=\int_0^{s_i}\alpha_{n(u)}\,du,
 \qquad n(u)=|\{j:s_j\ge u\}|.
\]
Discarding nonpositive replacements and using \cref{lem:interval},
\[
 \sum_i\beta_i\Delta_i f(x)\le4.
\]
Taking expectation over $x\sim \mu_t$ while using
$\sum_i \beta_i \Delta_i f(r)\leq -\ell_M$,
yields
\[
 \sum_i\beta_i\E_{\mu_t}\Delta_i f
 \le-\theta\ell_M+4(1-\theta)=-\gamma S_M.
\]
But $\sum_i\beta_i z_i=S_M$ and therefore we can choose $i$ which satisfies
\begin{equation}
 \E_{\mu_t}\Delta_i f\le-\gamma d(a_i,r).
 \label{eq:paying-replacement}
\end{equation}
Therefore, summing over all time steps, we get
\[
\E \sum_{t=1}^T \sum_{i=1}^M d(a_i(t-1),a_i(t)) \leq \frac1\gamma
\sum_{t=1}^T \E D_t
\leq \frac{S_M}\gamma \sum_{t=1}^T\E[d(Z_{t-1},Z_t)]
\leq M \sum_{t=1}^T \E[d(Z_{t-1},Z_t)].
\qedhere
\]
\end{proof}

\subsection{Projecting one server's path onto the pool}
\label{sec:projection}

We continue in the fixed server's metric $(X,d)=(M_i,d_i)$, with
the server index suppressed. Let $\mu_t=\Law(Z_t\mid\F_t)$ be the
posterior of its offline coordinate path $Z_t$, and let $A_t$ be its
pool from Section~\ref{sec:pool}. We construct a projected coordinate
path $Y_t\in A_t$, starting at $s$, whose posterior $\nu_t$ can be
computed from $\mu_t$ and $A_t$ and whose expected movement is controlled.
The effect on serving a request is considered when combining all
coordinates to specify the tracker's input in Section~\ref{sec:encoding}.

Since projecting $Z_t$ on the closest point in $A_t$ can be very unstable
with respect to slight changes of $A_t$, we create a projection kernel
which maps $Z_t$ to a distribution over several points in $A_t$.
In the following lemma,
$\delta_x$ denotes a probability distribution over $X$
such that $\delta_x(x)=1$ and $\delta_x(y) = 0$ for any $y\neq x$
and $W_1$ denotes Wasserstein distance (Definition~\ref{def:wasserstein}).

\begin{lemma}[Projection kernel]
\label{lem:kernel}
For a tuple $A=(a_1,\ldots,a_M)$ in $(X,d)$, there is a law
$K_A(x)$ supported on its represented points such that $K_A(a_j)=\delta_{a_j}$
and, for every second tuple $B=(b_1,\ldots,b_M)$,
\begin{equation}
 \W(K_A(x),K_B(y))
 \le18M\left(d(x,y)+\max_j d(a_j,b_j)\right).
 \label{eq:kernel-bound}
\end{equation}
\end{lemma}

\begin{proof}
Put $a=\min_j d(x,a_j)$.  If $a=0$, set $K_A(x)=\delta_x$.
Otherwise set
\begin{equation}
 u_j=\pos{2a-d(x,a_j)},\qquad
 U=\sum_j u_j,\qquad K_A(x)=\sum_j\frac{u_j}{U}\delta_{a_j}.
 \label{eq:kernel}
\end{equation}
A nearest terminal contributes $a$, so $U\ge a>0$, and the support
lies within distance $2a$ of $x$.

For $(B,y)$ define $b,v_j,V$ analogously, and write
$h=\max_j d(a_j,b_j)$ and $e=d(x,y)+h$.  Then
$|a-b|\le e$ and $|d(x,a_j)-d(y,b_j)|\le e$.
The case $e=0$ is immediate.

If $\min(a,b)\le2e$, both are at most
$3e$ and every pair of support points has distance at most $11e$,
therefore $\W(K_A(x),K_B(y)) \leq 11e$.

Otherwise $a,b>2e$, and $|u_j-v_j|\le3e$. The variation distance
between the laws on representative indices is bounded by
\[
 \frac12\sum_j\left|\frac{u_j}{U}-\frac{v_j}{V}\right|
 \le\frac{\sum_j|u_j-v_j|}{U}\le\frac{3Me}{a}.
\]
Match common mass at each index, at cost at most $h$.  Couple the
remaining mass arbitrarily. Any two residual support points have
distance at most $2a+d(x,y)+2b\le4a+3e<(11/2)a$.
Total cost is at most $h+(33/2)Me\le18Me$.
\end{proof}

\begin{lemma}[Projecting an offline coordinate path]
\label{lem:project-path}
Let $A_t$ be the ordered pool of $M$ points constructed in
Section~\ref{sec:pool}, and let $Z_t$ be
the offline coordinate path in $X$, with
$Z_0=a_1(0)=\dotsb=a_M(0)=s$. There is a projected path
$Y_t$ starting at $s$ with posterior law
\[
 \nu_t=\E[K_{A_t}(Z_t)\mid\F_t]
\]
and expected movement at most
\begin{equation}
 18M\left(\E\sum_t d(Z_{t-1},Z_t)
       +\E\sum_t\max_j d(a_j(t-1),a_j(t))\right).
 \label{eq:project-path}
\end{equation}
\end{lemma}

\begin{proof}
Condition on a complete realization of the original path $Z_0,\dotsc,Z_T$
and all observations. The pools
$A_0,\dotsc,A_T$ are then determined. Set $p_t=K_{A_t}(Z_t)$,
and let $\pi_t$ be an optimal coupling of $p_{t-1}$ and $p_t$
in Definition~\ref{def:wasserstein} of the Wasserstein distance.
Since $p_0=\delta_s$, set $Y_0=s$. For each $t=1, \dotsc, T$,
having already sampled $Y_{t-1}$, we choose $Y_t$ so that
\[
	\Pr(Y_t = v \mid Y_{t-1} = u) = \frac{\pi_t(u,v)}{p_{t-1}(u)}
\]
for every $u,v\in M_i$ with $p_{t-1}(u)>0$.
Transitions from states $u$ with $p_{t-1}(u)=0$ may be defined arbitrarily,
since these states are never reached.
By Lemma~\ref{lem:kernel}, its expected movement is
\begin{align*}
\E[d(Y_{t-1},Y_t)] &= \W(p_{t-1},p_t)
= \W(K_{A_{t-1}}(Z_{t-1}), K_{A_t}(Z_t))\\
&\leq 18M\left(d(Z_{t-1},Z_t) + \max_j d(a_j(t-1),a_j(t))\right).
\end{align*}
Summing over $t=1, \dotsc, T$,
averaging over the random choice of the original path $Z_1,\dotsc, Z_T$
and observations gives the claimed expected movement bound.
Since $\Law[Y_t \mid \F_t] = \E[K_{A_t}(Z_t) \mid \F_t] = \nu_t$,
we get the statement of the lemma.
\end{proof}

\subsection{Encoding a moving pool in a fixed ultrametric}
\label{sec:encoding}

We still work with one server in $(X,d)=(M_i,d_i)$ and suppress its
index. Consider $M\ge2$ representatives $a_1(t),\ldots,a_M(t)$ in $X$,
all coincident at time zero. We first define the fixed target space and
then encode the current representatives in it. We subsequently restore
the server indices to describe the input to the ultrametric tracker and
the interpretation of its output.

\paragraph{The fixed target space.}
If $X$ has at least two points, let
\[
 \delta=\min_{x\ne y}d(x,y),\qquad D=\diam X,\qquad
 \Lambda=\{0\}\cup\{2^n:n\in\mathbb Z,\ \delta\le2^n\le8D\}.
\]
For a singleton $X$, put $\Lambda=\{0\}$. This is a finite alphabet
containing all distance levels that the encoding below will use.
Give $\Lambda$ the ultrametric
\[
 d_\Lambda(b,b')=
 \begin{cases}
  0,&b=b',\\
  \max\{b,b'\},&b\ne b'.
 \end{cases}
\]
For each nonempty proper subset $S\subsetneq[M]$, introduce one copy of
this alphabet. The target space and its distance are
\[
 \mathcal U=\prod_{\varnothing\ne S\subsetneq[M]}\Lambda,
 \qquad
 \rho(p,p')=\max_{\varnothing\ne S\subsetneq[M]}d_\Lambda(p_S,p'_S).
\]
Thus $\mathcal U$ is a fixed finite ultrametric with $2^M-2$ internal
coordinates; it is a singleton when $X$ is a singleton. The coordinate
indexed by $S$ will record membership in a ball whose set of representative
indices is $S$. Including every such subset lets the ball hierarchy change
while the target space remains fixed. Denote the point with every
coordinate equal to zero by $0_{\mathcal U}$.

\paragraph{Embedding the representatives.}
Write
\[
 d_t(j,\ell)=d(a_j(t),a_\ell(t)),\qquad
 V=\sum_{t,j}d(a_j(t-1),a_j(t)).
\]
The encoding estimates below are deterministic and hold for every
realized trajectory of the representatives.

For each unordered pair, maintain a value $q_t(j,\ell)$ that is zero
or a power of two, initially zero.  Given the new distance $x$ and old
value $q$, keep $q$ when $q>0$ and $q/8\le x\le q$, or when $q=x=0$.
Otherwise reset it to zero if $x=0$, and to
$2\cdot2^{\lceil\log_2 x\rceil}$ if $x>0$.  At every time,
\begin{equation}
 d_t(j,\ell)\le q_t(j,\ell)\le8d_t(j,\ell).
 \label{eq:quantization}
\end{equation}
Consequently every $q_t(j,\ell)$ belongs to $\Lambda$: a positive
distance lies between $\delta$ and $D$, and zero distances have zero
quantized value.
The total variation of a pair's quantized value is at most eight times
the variation of its distance.  To see this, compare consecutive reset
times.  Immediately after a positive reset to $q$, its distance $x_0$
belongs to $(q/4,q/2]$.  An upward reset at $x>q$ changes $q$ by at
most $4x-q\le8(x-x_0)$.  A downward reset at $x<q/8$ changes it by
at most $q\le8(x_0-x)$.  A reset from zero changes it by at most $4x$;
a reset to zero satisfies the downward estimate.  Charge these changes
to the disjoint intervals between resets.

Take the single-linkage pseudoultrametric
\begin{equation}
 u_t(j,\ell)=\min_{j=j_0,\ldots,j_h=\ell}
                  \max_{v<h}q_t(j_v,j_{v+1}).
 \label{eq:single-linkage}
\end{equation}
Concatenating paths proves the ultrametric inequality.  A simple path
has at most $M-1$ edges; by the original triangle inequality and
\eqref{eq:quantization},
\begin{equation}
 \frac{d_t(j,\ell)}{M-1}\le u_t(j,\ell)\le8d_t(j,\ell).
 \label{eq:linkage-distortion}
\end{equation}
Thus $u_t(j,\ell)=0$ exactly when $a_j(t)=a_\ell(t)$; the equivalence
classes under this relation are called zero classes.

Let $R_t$ be the largest old or new value among quantized pair entries
that change at time $t$, and zero if none changes.  Distinct nonnegative
dyadic values satisfy $\max(q,q')\le2|q-q'|$.  Consequently
\begin{equation}
 \sum_t R_t\le16\sum_{j<\ell}\sum_t
 \left|d_t(j,\ell)-d_{t-1}(j,\ell)\right|
 \le16(M-1)V.
 \label{eq:hierarchy-variation}
\end{equation}
At any threshold greater than $R_t$, the graph of edges below that
threshold is identical before and after the update.  Hence the ball
hierarchy of $u_t$ agrees with that of $u_{t-1}$ above level $R_t$.

At time $t$, consider the tree of distinct closed balls of $u_t$, ordered
by inclusion. Its root is $[M]$, and its leaves are the zero classes,
that is, the sets of indices of coincident representatives. The parent
of a nonroot ball $S$, denoted by $\operatorname{par}_t(S)$, is the
smallest ball strictly containing it.
We embed each representative $a_j(t)$ as the point $E_t(j)\in\mathcal U$
whose coordinate indexed by each nonempty proper subset $S\subsetneq[M]$ is
\[
 \bigl(E_t(j)\bigr)_S=
 \begin{cases}
  \diam_{u_t}\!\bigl(\operatorname{par}_t(S)\bigr),
    &\text{if $S$ is a ball of $u_t$ and $j\in S$,}\\
  0,&\text{otherwise.}
 \end{cases}
\]
Here the diameter is measured using $u_t$. In particular, subsets that
are not balls have coordinate zero for every representative.
Parent diameters are values of $u_t$ and hence belong to $\Lambda$,
so this defines a point of $\mathcal U$. If all representatives coincide,
every code is $0_{\mathcal U}$.
This gives
\begin{align}
 \rho(E_t(j),E_t(\ell))&=u_t(j,\ell),
       \label{eq:code-isometry}\\
 \rho(E_{t-1}(j),E_t(j))&\le R_t.
       \label{eq:code-variation}
\end{align}
For the first identity, the child of the least common ancestor containing
$j$ contributes a differing symbol of cost $u_t(j,\ell)$, and no
differing symbol has larger cost.  For the second, every ball whose
parent diameter exceeds $R_t$, together with that diameter, is
unchanged.  All symbols of cost greater than $R_t$ therefore agree.

\paragraph{Input to the ultrametric tracker.}
We now restore the server indices and return to the serving offline path
$Z_t=(Z_{1,t},\ldots,Z_{k,t})\in\X=\prod_i M_i$, starting at
$s=(s_1,\ldots,s_k)$. Let $\mu_t=\Law(Z_t\mid\F_t)$ be its joint
posterior and $\mu_{i,t}=\Law(Z_{i,t}\mid\F_t)$ its $i$th marginal.
For each $i$, apply \cref{thm:pool} to this marginal to obtain
$A_{i,t}=(a_{i,1}(t),\ldots,a_{i,M}(t))$ in $M_i$.
The projection from Section~\ref{sec:projection} and the embedding above
give its kernel $K_{A_{i,t}}$, fixed ultrametric $(\mathcal U_i,\rho_i)$,
and current codes $E_{i,t}$. Although each $\mathcal U_i$ is a product
internally, it is one ultrametric coordinate for the tracker. The tracker
therefore has exactly $k$ coordinates, with movement distance
$\sum_i\rho_i(p_i,p'_i)$ on $\prod_i\mathcal U_i$.

Apply \cref{lem:project-path} to each original coordinate, with independent
kernel path randomness conditional on the original complete realization.
This gives coordinate paths $Y_{i,t}$ and a configuration path
$Y_t=(Y_{1,t},\ldots,Y_{k,t})$ on the product of the pools, starting at $s$.
Its \emph{joint} posterior is
\begin{equation}
 \nu_t=\sum_{z\in\X}\mu_t(z)
       \bigotimes_{i=1}^k K_{A_{i,t}}(z_i).
 \label{eq:joint-projected-law}
\end{equation}
The pools are computed from the marginals, but this projection uses the
full joint law, so correlations between coordinates are retained.
Since the pools contain every marginal atom of mass at least $\theta$
and $Z_t$ serves $r_t$ almost surely,
\begin{equation}
 \Prb(Y_t\text{ serves }r_t\mid\F_t)\ge1-k\theta.
 \label{eq:service-loss}
\end{equation}
Indeed, a served option can be destroyed only when its point is absent
from its coordinate pool, and each such option has marginal probability
less than $\theta$. There are at most $k$ options. An option whose
point is represented is fixed exactly by the kernel.

Encode each coordinate by its current code, obtaining
\[
 \widehat Y_t=
 \bigl(E_{1,t}(Y_{1,t}),\ldots,E_{k,t}(Y_{k,t})\bigr)
 \in\prod_{i=1}^k\mathcal U_i.
\]
Here $E_{i,t}(y)$ is the common code of all indices $j$ with
$a_{i,j}(t)=y$. Its joint posterior
$\widehat\nu_t=\Law(\widehat Y_t\mid\F_t)$ is computed by sending each
mass $\nu_t(y)$ to the tuple of current codes of $y$.
We also encode the request by retaining its represented options:
\begin{equation}
 \widehat r_t=
 \{(i,E_{i,t}(z)):(i,z)\in r_t,\ z\in A_{i,t}\}.
 \label{eq:encoded-request}
\end{equation}
The ultrametric tracker receives the pair
$(\widehat r_t,\widehat\nu_t)$ at time $t$ and starts at
$(0_{\mathcal U_1},\ldots,0_{\mathcal U_k})$.
Both inputs are computed from the current joint posterior, pools, and
codes; the algorithm does not sample the offline path $Y_t$.

Distinct physical pool points have distinct codes by
\eqref{eq:linkage-distortion} and \eqref{eq:code-isometry}.
Thus $\widehat Y_t$ serves $\widehat r_t$ exactly when $Y_t$ serves $r_t$,
and \eqref{eq:service-loss} also bounds the conditional service probability
of the encoded path. If $k\theta<1$, the encoded request is nonempty:
otherwise all original options would have marginal mass less than
$\theta$, contradicting the fact that $Z_t$ serves $r_t$ almost surely.
Section~\ref{sec:complete-tracker} chooses $k\theta=\eps$, so these inputs
satisfy the service assumption of \cref{thm:ultra-tracker}.

\paragraph{Interpreting the tracker's output.}
The ultrametric tracker returns a configuration
$p_t=(p_{1,t},\ldots,p_{k,t})\in\prod_i\mathcal U_i$ serving
$\widehat r_t$. Its coordinates need not be current representative codes.
For $p\in\mathcal U_i$, let $\pi_{i,t}(p)$ be a nearest current code
$E_{i,t}(j)$, breaking ties by a fixed order on representative indices, and let
$\operatorname{dec}_{i,t}(p)$ be the corresponding physical representative
$a_{i,j}(t)$. The output in the original metric spaces is
\[
 x_t=\bigl(\operatorname{dec}_{1,t}(p_{1,t}),\ldots,
           \operatorname{dec}_{k,t}(p_{k,t})\bigr).
\]
If $p_{i,t}=E_{i,t}(z)$ for a represented option $(i,z)$, the nearest
code is this same code and all representatives with that code are at $z$.
Hence $x_t$ serves the original request. At time zero all representatives
are at their prescribed starts, so decoding returns $s$.

It remains to control the movement caused by decoding. For coordinate
$i$, denote the quantity $R_t$ above by $R_{i,t}$ and put
$h_{i,t}=\max_j d_i(a_{i,j}(t-1),a_{i,j}(t))$.
Nearest-code projection satisfies
\begin{align}
 \rho_i(\pi_{i,t}(p),\pi_{i,t}(p'))&\le\rho_i(p,p'),
       \label{eq:projection-lipschitz}\\
 \rho_i(\pi_{i,t-1}(p),\pi_{i,t}(p))&\le R_{i,t}.
       \label{eq:projection-stability}
\end{align}
For \eqref{eq:projection-lipschitz}, put $r=\rho_i(p,p')$. If the nearest
distance of either point exceeds $r$, their distances to every code
agree, so the same index is selected. Otherwise both selected codes
are within $r$ of their respective points, and the ultrametric inequality
applies. For \eqref{eq:projection-stability}, if the old nearest distance
exceeds $R_{i,t}$, \eqref{eq:code-variation} preserves every distance to a
paired code, and again the same index is chosen. Otherwise the old
nearest code and its new counterpart are within $R_{i,t}$ of $p$, so both
projections lie within $R_{i,t}$ of $p$.

These estimates imply
\begin{equation}
 \begin{split}
 d_i(\operatorname{dec}_{i,t-1}(p),\operatorname{dec}_{i,t}(p'))
 \le h_{i,t}+(M-1)\bigl(\rho_i(p,p')+R_{i,t}\bigr).
 \end{split}
 \label{eq:decoding}
\end{equation}
Indeed, move the previously selected representative to its current location,
at cost at most $h_{i,t}$. Its current code is within $R_{i,t}$ of
$\pi_{i,t}(p)$ by \eqref{eq:code-variation} and
\eqref{eq:projection-stability}. Use
\eqref{eq:projection-lipschitz} to compare with $\pi_{i,t}(p')$, and
\eqref{eq:linkage-distortion}--\eqref{eq:code-isometry} to return to
physical distance. Summing this bound over coordinates and times pays
for translating the tracker's output back to the original spaces.
Section~\ref{sec:complete-tracker} combines it with the movement estimates
for the pools and the encoded offline path.

\subsection{Completing the general-metric tracker}
\label{sec:complete-tracker}

We use the constants $F,\Gamma,m,\eps,U_k$ from the ultrametric
construction and set
\begin{equation}
 \theta=\frac1{4kF},\qquad M=4^{24kF},\qquad
 B(k)=400M^3U_k.
 \label{eq:final-constants}
\end{equation}
Here $M$ is exactly \eqref{eq:pool-parameters} for this $\theta$.

The algorithm $\Tracker$ is now fully specified.  Precompute a fixed
ultrametric target $\mathcal U_i$ for each coordinate's $M$
representatives, and a selector on $\prod_i\mathcal U_i$.
Initialize
every representative at $s_i$,
$\mu_0$ to assign probability $1$ to $s$,
and $v_0$ to the exact profile of $\widehat\nu_0$, the point mass at
the all-zero code.
On receiving $(r_t,\mu_t)$, perform the following finite update:
\begin{enumerate}
\item Update each coordinate pool by \cref{thm:pool}, using the
corresponding marginal of $\mu_t$.
\item Update the pair quantizers and codes. Compute the joint projected
law \eqref{eq:joint-projected-law} and its encoded law $\widehat\nu_t$.
\item Form the encoded request $\widehat r_t$ from
\eqref{eq:encoded-request}.
\item Supply $(\widehat r_t,\widehat\nu_t)$ to the ultrametric tracker,
using the profile update \eqref{eq:hysteresis} and the fixed selector,
and decode its output in every coordinate.
\end{enumerate}
Coincident representatives have identical codes, so the encoding of a
represented point is unambiguous.  Every step uses current laws and stored
state.  In particular, none of the path couplings in the analysis is an
input to the rule.

\begin{proof}[Proof of \cref{lem:key}]
Let $L=\E\sum_t d(Z_{t-1},Z_t)$ denote the expected movement of the offline path, and let $V$
denote the expected total movement of all final representative positions
over all coordinates.  By \cref{thm:pool},
\begin{equation}
 V\le ML.
 \label{eq:total-pool}
\end{equation}
Applying \cref{lem:project-path} to each coordinate and adding the bounds
shows that the joint projected path $Y_t$ has expected movement $L_Y$
bounded by
\begin{equation}
 L_Y\le18M(L+V).
 \label{eq:total-projected}
\end{equation}
By \eqref{eq:service-loss}, its conditional service probability is at
least $1-k\theta=1-\eps$.  At least one option of the current request
is present in a pool: otherwise the union bound would give $Z_t$ a
service probability smaller than $k\theta<1$.

Let $\widehat Y_t$ be the encoded path defined in
Section~\ref{sec:encoding}. Fix a coordinate $i$, and write
$h_{i,t}=\max_j d_i(a_{i,j}(t-1),a_{i,j}(t))$.
Denote the quantity $R_t$ from Section~\ref{sec:encoding} for this
coordinate by $R_{i,t}$.
Choose an index $j$ with $a_{i,j}(t-1)=Y_{i,t-1}$. Its current representative
$a_{i,j}(t)$ is within $h_{i,t}$ of $Y_{i,t-1}$. Equations
\eqref{eq:linkage-distortion}--\eqref{eq:code-variation} then give
\[
 \rho_i(E_{i,t-1}(Y_{i,t-1}),E_{i,t}(Y_{i,t}))
 \le R_{i,t}+8h_{i,t}+8d_i(Y_{i,t-1},Y_{i,t}).
\]
Summing over coordinates and times, using
\eqref{eq:hierarchy-variation}, yields
\begin{align}
 L_{\mathrm{aux}}
 &:=\E\sum_t\sum_i\rho_i(\widehat Y_{i,t-1},\widehat Y_{i,t})\notag\\
 &\le8L_Y+8V+16(M-1)V
 \le160M(L+V)\le320M^2L.
 \label{eq:total-auxiliary}
\end{align}
The conditional law of this path is exactly the encoded joint law
computed by the algorithm.  Its start is the all-zero code.  It serves
the encoded requests with probability at least $1-\eps$, because omitted
options are never served by the projected path and encoding is injective
on distinct physical pool points.

Apply \cref{thm:ultra-tracker}.  Its output has expected auxiliary
movement at most $U_kL_{\mathrm{aux}}$ and serves every encoded request.
Summing \eqref{eq:decoding} gives the physical bound
\begin{align*}
 \E\cost_{\Tracker}
 &\le (M-1)U_kL_{\mathrm{aux}}+
          \bigl(16(M-1)^2+1\bigr)V\\
 &\le 320M^3U_kL+17M^3L
 \le400M^3U_kL=B(k)L.
\end{align*}
Decoding preserves service and returns one physical point in each
original coordinate.  At time zero it returns $s$ exactly.  The rule is
deterministic and causal, the pool update terminates, and every estimate
holds on each finite prefix.  This proves all assertions of
\cref{lem:key}.
\end{proof}

\section{The resulting algorithm and the bound estimate}
\label{sec:scope}

\begin{theorem}[Deterministic upper bound on finite metric spaces]
\label{thm:main}
Let $k\ge1$. For every family of nonempty finite metric spaces $(X_i,d_i)_{i=1}^k$ and every initial configuration $s\in\prod_{i=1}^k X_i$, there is a deterministic online algorithm $A$ that starts at $s$ with one server in each space and satisfies
\[
  \cost_A(\sigma)\le C(k)\OPT_s(\sigma)
\]
for every finite sequence $\sigma$ of requests as in \cref{def:model}. The algorithm requires no advance knowledge of the sequence length, and we may take $C(k)=6B(k)^2$, where $B(k)$ is the tracking constant in \cref{lem:key}.
\end{theorem}

\begin{proof}
Fix a horizon $T$. Applying \cref{lem:key}, proved in \cref{sec:complete-tracker},
to optimal offline paths and then using minimax gives the distribution
$\lambda_T$ over deterministic policies in \eqref{eq:mixture}.
On every sequence $\sigma$ of length at most $T$, a policy drawn from
$\lambda_T$ has expected cost at most $B(k)\OPT_s(\sigma)$.
After each request, we can compute the distribution of its current
configuration from the observed prefix alone. Applying \cref{lem:key}
to this random path gives a deterministic policy $A_T$ satisfying
$\cost_{A_T}(\sigma)\le B(k)^2\OPT_s(\sigma)$ by \eqref{eq:finite-deterministic}.

Since such a policy exists for every $T$, \cref{lem:restart} with $K=B(k)^2$
gives a single deterministic online algorithm that requires no advance
knowledge of the horizon. Its competitive ratio is at most $6B(k)^2$,
with $\beta=0$ in \cref{def:ratio}.
\end{proof}

Substituting the values of $B(k)$ from \eqref{eq:final-constants} and
$U_k$ from \eqref{eq:ultra-bound} gives
\begin{equation}
 \boxed{\quad C(k)=6\left(400M^3\cdot\frac{16}{3}\,k2^k m^2\right)^2,
 \qquad m=4F(1+2kF)^k,\quad M=4^{24kF}.\quad}
 \label{eq:competitive-constant}
\end{equation}
This gives $C(k)=2^{\Theta(kF)}$. The bound $F=F(k)$ from the Witness Lemma,
defined in \eqref{eq:flat-constants}--\eqref{eq:witness-constant}, satisfies
$F\leq \TWR_{k+1}(O(k))$, so $C(k)\leq \TWR_{k+2}(O(k))$.

\paragraph{Implementation of the algorithm.}
Assuming that the distances in the $k$ metric spaces are rational,
At a profile, deciding whether to impose a cross is a linear feasibility
problem in the probabilities of configurations: impose the moment-error
constraints, nonnegativity, total mass one, and the required service
probability.  The profile grid and request alphabet are finite.  Having
determined all constraints, enumerate maps on the grid and test the
service and Lipschitz inequalities; \cref{thm:selector} guarantees a
successful map.  The fixed auxiliary targets have finite alphabets.
Pool replacements, quantization, and projection kernels use rational
arithmetic and finite comparisons.  The finite-horizon policy mixture
is obtained by a finite linear program over the original policy tables.
Finally, the budget restart computes only finitely many such tables on
any finite request prefix.  This is an exact construction without a useful
bound on running time or memory.

\paragraph{Where the losses occur.}
The Witness Lemma bounds how many local constraints must be coupled to
construct the selector.  That bound determines the probability tolerance,
which determines the number of representatives.  The representative count
then controls the distortion and variation of the moving encoding.
Finally, the minimax-and-rounding reduction squares the tracking factor.
Improving any one of these components can improve the ratio, but the
present theorem only requires that each component depend on $k$.
Obtaining a substantially simpler or computationally efficient algorithm
on arbitrary metrics remains a separate problem.

\subsection{Extension to arbitrary metric spaces by compactness}
\label{sec:compactness}
Even when the servers move in infinite metric spaces, any finite set of request sequences leads to a finite instance. For each server $i$, we need only its starting position $s_i$ and the positions requested of that server in those sequences, because an optimal offline solution can leave a server in place until it moves directly to a point where it serves a request. In this way, the finite-instance result  gives us one online policy that meets the cost bound on every sequence in the set and makes the same decisions whenever two sequences share a prefix. The difficulty is that if we add more sequences, the policy we obtain may make different decisions on prefixes we have already considered. We use compactness to show that there is a way to choose those decisions once and for all.

By \cref{rem:lazy}, it suffices to specify which server to move at each
request history. If the last request $r$ is already served, the policy
does nothing. Otherwise, choosing server $i$ determines its destination
$r(i)$. Thus each history gives us a choice among $k$ servers, even when
the metric spaces are infinite. The space of all such choices is a product
of copies of $[k]$, which is compact by Tychonoff's theorem~\cite{Munkres}.

Now consider the policies that meet the cost bound on a particular finite sequence $\sigma$. Whether a policy belongs to this set is determined entirely by its decisions at the prefixes of $\sigma$, since those decisions determine every move it makes on the sequence. The set is therefore closed in the product topology. By compactness, these closed sets have a common policy provided that every finite subfamily has one~\cite{Munkres}. This is exactly what the finite-instance result gives us, since for any finitely many sequences it supplies a policy that meets the bound on all of them, and its choices at other histories can be filled in arbitrarily. A policy common to all the closed sets thus meets the same cost bound on every finite request sequence.
\begin{corollary}[Arbitrary metric spaces]\label{cor:arbitrary-metrics}
Let $(X_i,d_i)$, $i\in[k]$, be nonempty metric spaces, and let $s\in\prod_i X_i$ be the initial configuration. There is a deterministic online policy $A$, starting at $s$, such that
\[
  \cost_A(\sigma)\le B(k)^2\OPT_s(\sigma)
\]
for every finite sequence $\sigma$ of requests as in \cref{def:model}, where $B(k)$ is the tracking constant in \cref{lem:key}. The policy stays in place whenever the current configuration serves the request $r$ and otherwise moves a single server $i$ to $r(i)$.
\end{corollary}

\begin{proof}
Let $\mathcal H$ be the set of nonempty finite request histories.
Each function $a\colon\mathcal H\to[k]$ defines a policy that moves
server $i=a(h)$ to $r(i)$ if the last request $r$ of $h$ is missed
and leaves all servers in place otherwise.
For each finite sequence $\sigma$, let $K_\sigma\subseteq[k]^{\mathcal H}$
be the set of functions whose policies incur cost at most
$B(k)^2\OPT_s(\sigma)$ on $\sigma$. We seek a function in every $K_\sigma$.

We first show that any finite set of sequences has a policy in common. We may omit the empty sequence, on which every policy has cost zero. Let $T$ be the length of the longest remaining sequence, and for each server $i$ restrict $X_i$ to its starting position $s_i$ and all positions requested of it in these sequences, keeping the original distances. This restriction preserves the offline optimum. Indeed, by \cref{rem:lazy}, we can replace any serving path, at no greater cost, by one that moves a server only when the request is missed and then moves it directly to a requested position. Such a path stays in the restricted spaces, and every path in those spaces is also available in the original ones.

On this finite instance, Equation~\eqref{eq:finite-deterministic} gives a single deterministic policy that satisfies the required bound on every sequence of length at most $T$. Applying \cref{rem:lazy} to this policy gives one of the form described above without increasing its cost on any prefix. Since the policy is online, it makes the same choice whenever two sequences share a prefix. For each prefix $h$ on which the policy moves a server, set $a(h)$ to the index of that server. Choose $a(h)$ arbitrarily at all other histories. This gives a policy on the original spaces that meets the bound on every sequence in our finite set.

Give $[k]$ the discrete topology. Since $[k]$ is finite, the product
$[k]^{\mathcal H}$ is compact by Tychonoff's theorem~\cite[Theorem~37.3]{Munkres}.
Each $K_\sigma$ is closed because the values of $a$ on the finitely many
nonempty prefixes of $\sigma$ determine the entire path and hence its cost.
Every finite family of the sets $K_\sigma$ has nonempty intersection,
so compactness gives a single function $a$ in their common
intersection~\cite[Theorem~26.9]{Munkres}. Its policy satisfies the required
bound on every finite request sequence.
\end{proof}

For each fixed horizon $T$, we have a policy with competitive ratio at most $B(k)^2$ on sequences of length at most $T$. Compactness shows that a single policy satisfies the same bound for sequences of every length, even on infinite metric spaces. On finite spaces with rational distances, the budget construction gives us an explicit algorithm that starts with a lower bound on the offline cost and doubles its estimate whenever it must return to the starting configuration and restart. If the final estimate is $\Delta$, all earlier attempts and returns together cost at most $2B(k)^2\Delta$, and the final attempt costs at most $B(k)^2\Delta$. Since we double the estimate only when the offline cost exceeds it, the final estimate is at most twice the offline optimum, which gives the competitive ratio $6B(k)^2$ for this algorithm.

\clearpage
\bibliographystyle{alpha}
\bibliography{references}

\pagebreak
\appendix
\section{Proof of the rank-weighted interval inequality}
\label{sec:interval-proof}

We prove a slightly more general envelope inequality and then specialize
it to \cref{lem:interval}.

\begin{lemma}[Ordered-cap envelope]
\label{lem:envelope}
Let $c_1\ge\cdots\ge c_M\ge0$ and
$\alpha_1\ge\cdots\ge\alpha_M\ge0$.  If
$0<z_1\le\cdots\le z_M$, $0\le s_i\le z_i$, and
$n(u)=|\{i:s_i\ge u\}|$, then
\begin{equation}
 \sum_{i=1}^M\frac{c_i}{z_i}\int_0^{s_i}\alpha_{n(u)}\,du
 \le\max_{1\le r\le M}\sum_{j=1}^r c_j\alpha_{r-j+1},
 \label{eq:envelope}
\end{equation}
where the integrand is zero when $n(u)=0$.
\end{lemma}

\begin{proof}
Fix the positive caps $z_i$.  The left side is a continuous piecewise
linear function of the endpoints $(s_i)$ on their compact box.  Among
its maximizers, choose one minimizing $\sum_i s_i$.

Every distinct positive endpoint $t$ includes a capped index: some $i$
with $s_i=t$ has $s_i=z_i$.  Otherwise all endpoints equal to $t$ can
move slightly together in either direction without reaching a cap,
zero, or another endpoint.  On this interval the objective is affine.
A nonzero slope contradicts maximality; a zero slope allows a leftward
move decreasing $\sum_i s_i$.  Thus every nonzero endpoint equals some
cap.  Choose $a_i\le i$ with $s_i=z_{a_i}$, using the first index for
a tied cap, and put $a_i=0$ when $s_i=0$; set $z_0=0$.

For this assignment, let $n_\ell=|\{i:a_i\ge\ell\}|$.  The objective is
\begin{equation}
 J(z)=\sum_{\ell=1}^M
       (z_\ell-z_{\ell-1})\alpha_{n_\ell}
       \sum_{i:a_i\ge\ell}\frac{c_i}{z_i}.
 \label{eq:envelope-sum}
\end{equation}
Introduce adjacent ratios $x_\ell=z_\ell/z_{\ell+1}$ for $1\le\ell<M$
and set $x_0=0$.  Since $\ell\le a_i\le i$ in every summand,
\[
 \frac{z_\ell-z_{\ell-1}}{z_i}
 =(1-x_{\ell-1})\prod_{q=\ell}^{i-1}x_q.
\]
Consequently \eqref{eq:envelope-sum} is a multiaffine polynomial in
$x_1,\ldots,x_{M-1}$.  It extends continuously to $[0,1]^{M-1}$ and
attains its maximum at a vertex, by maximizing one variable at a time.
This polynomial extension also handles vertices with zero ratios;
no division by a zero cap is involved.

A vertex divides the indices into consecutive blocks: internal ratios
are one and ratios between blocks are zero.  The displayed coefficient
is nonzero exactly when $\ell$ is the first index of the block containing
$i$, and then it is one.  Call $i$ retained if $a_i$ is in the same
block as $i$.  A block beginning at $\ell$ contributes
\[
 \alpha_{n_\ell}\sum_{\substack{i\text{ retained}\\i\text{ in the block}}}c_i.
\]
Every retained index in this or a later block has $a_i\ge\ell$.
List the retained indices as $i_1<\cdots<i_r$.  For $i_j$ in a block
beginning at $\ell$, it follows that $n_\ell\ge r-j+1$.  Monotonicity
of both weight sequences therefore bounds the sum of block contributions
by
\[
 \sum_{j=1}^r c_{i_j}\alpha_{r-j+1}
 \le\sum_{j=1}^r c_j\alpha_{r-j+1}.
\]
If no index is retained, the value is zero.  This proves the bound at
every vertex, hence for \eqref{eq:envelope-sum}, hence at a maximizing
endpoint vector, and therefore for all endpoints.
\end{proof}

\begin{proof}[Proof of \cref{lem:interval}]
Apply \cref{lem:envelope} with $c_j=\alpha_j=1/\lceil\sqrt j\rceil$.
For each $r$, the convolution is at most
\[
 \sum_{j=1}^r\frac1{\sqrt{j(r-j+1)}}\le4.
\]
To see the last inequality, split the sum at $(r+1)/2$.  In the first
half $r-j+1\ge(r+1)/2$, and
$\sum_{j=1}^h j^{-1/2}\le2\sqrt h$, so that half contributes at most
two.  Reflect the indices for the second half; double-counting a middle
term only increases the bound.
\end{proof}
\section{Deterministic lower bound on lines}
\label{sec:lower-bound}

We embed each hypercube $M_i$ of Section~\ref{sec:LB} into a separate
copy of the real line. Let $I_i\subseteq[N]$ be the set of bit positions
in block $i$. We keep the weights $w_j=L^{j-1}$ and use them as place
values in base $L$. For $b=(b_j)_{j\in I_i}\in M_i$, set
\[
  \lambda_i(b)=\sum_{j\in I_i}w_j b_j,
  \qquad \widehat M_i=\lambda_i(M_i)\subseteq\R.
\]
Applying $\lambda=(\lambda_1,\ldots,\lambda_k)$ to configurations and
requests preserves service and the zero start, since each $\lambda_i$
is injective and fixes zero. We identify bit strings with their images.
On $\mathcal C=\prod_i\widehat M_i$, write $\dc$ for the weighted Hamming
distance and $d$ for the sum of the line distances. Let $n=|\mathcal C|=2^N$.

\begin{theorem}
\label{thm:lower-bound}
For every $L>2$ and all $x,y\in\mathcal C$,
\[
  \left(1-\frac{2}{L}\right)\dc(x,y)\le d(x,y)\le\dc(x,y).
\]
Let $k\ge2$ and $L=n^2$. For every deterministic online algorithm $\ALG$
starting at zero, there is an infinite sequence $\sigma$ of requests in
$\mathcal C$ whose prefixes satisfy
\[
  \lim_{T\to\infty}\ALG(\sigma_T)=\infty
  \qquad\text{and}\qquad
  \liminf_{T\to\infty}\frac{\ALG(\sigma_T)}{\OPT(\sigma_T)}
  \ge n-2\ge\TWR_k(2)-1.
\]
This holds even if the servers may move anywhere on their lines.
\end{theorem}

\begin{proof}
Let $u(x,y)$ be the weight of the heaviest bit at which $x$ and $y$
differ, with $u(x,x)=0$. For $x\ne y$, this bit contributes
$\pm u(x,y)$ to the difference on its line. All lighter bits together
have weight less than $u(x,y)/(L-1)$, so they can cancel at most this
much. The triangle inequality gives $d(x,y)\le\dc(x,y)$. Thus
\begin{equation}
  \label{eq:line-distances}
  \frac{L-2}{L-1}\,u(x,y)\le d(x,y)\le\dc(x,y)
  \le\frac{L}{L-1}\,u(x,y),
\end{equation}
which proves the distance bounds.

Set $L=n^2$. By \Cref{rem:lazy}, we can simulate $\ALG$ at no greater
cost on any prefix by moving only to requested positions. This simulation
stays in $\mathcal C$. Decoding its moves gives a deterministic cube
algorithm $\ALG_{\square}$. Let $\tau$ be the sequence constructed
against $\ALG_{\square}$ in Section~\ref{sec:LB} and let $\sigma$ be
its image under $\lambda$. For every prefix we have
\[
  T\le\ALG_{\square}(\tau_T)\le\frac{L}{L-2}\ALG(\sigma_T),
  \qquad
  \OPT(\sigma_T)\le\OPT_{\square}(\tau_T).
\]
Indeed, $\ALG_{\square}$ moves at every step, and decoding increases
distances by at most a factor of $L/(L-2)$. Embedding an optimal offline
cube path cannot increase its cost. Thus \eqref{eq:cube-prefix} gives
\[
  \OPT(\sigma_T)\le D+
  \left(\frac1{n-1}+\frac1{L-1}\right)\frac{L}{L-2}\ALG(\sigma_T)
  \le D+\frac{\ALG(\sigma_T)}{n-2},
\]
where $D$ is the cube diameter and the last inequality uses $L=n^2$ and
$n^2(n^2-4)\le(n^2-1)(n^2-2)$. Since $\ALG(\sigma_T)\to\infty$ and
$n\ge 2|M_k|=2\TWR_k(2)$, the claimed bound follows even with an
additive constant.
\end{proof}

\section{Randomized lower bound}
\label{sec:randomized-lower-bound}

In the following we extend the lower bound to randomized algorithms.

\begin{theorem}[Randomized tower lower bound for lines]
\label{thm:randomized-lower-bound}
    For every $k\ge2$, generalized $k$-server on the finite sets
    $\widehat M_1,\ldots,\widehat M_k\subseteq\R$ of Appendix~\ref{sec:lower-bound}
    with $L=n^2$, starting at $0$, has randomized competitive ratio
    $\Omega(\TWR_{k-1}(2))$
    even against an oblivious adversary.
\end{theorem}

We use the configuration space $\mathcal C$ and the distances $d$ and $u$
of Appendix~\ref{sec:lower-bound}. Recall that $n=|\mathcal C|=2^N$
and $u(x,y)$ is the weight of the heaviest bit at which $x$ and $y$
differ, with $u(x,x)=0$.
Agreement on all bits above a given weight is transitive, so $u$ is an ultrametric.
The bit weights are $1,L,\ldots,L^{\log_2 n-1}$, and hence the diameter is
\[
    \diam(\mathcal C,u)=\max_{x,y\in\mathcal C}u(x,y)=L^{\log_2 n-1}.
\]

\subsection{Transfer from metrical service systems}

For $a\in\mathcal C$, let $\rho(a)$ be the request issued in
Section~\ref{sec:LB} when the algorithm is at $a$. Writing $a_j$ for
the bit string in block $j$, we have
\[
    \rho(a)_1=1-a_1,\qquad
    \rho(a)_j=\flipz(a_j,a_{j-1})
    \quad (2\le j\le k).
\]
Here $a_{j-1}\in M_{j-1}$ indexes a bit of block $j$.

Let $\sigma=(a(1),\ldots,a(T))$ with $a(t)\in\mathcal C$, and set $a(0)=0$.
In the metrical service system (MSS), the request $a(t)$ allows every
configuration except $a(t)$. The corresponding tuple request $\rho(a(t))$
is served by matching at least one coordinate. Both minima below range over
paths $p(0),\ldots,p(T)\in\mathcal C$ starting at $p(0)=0$. The indicated
constraint must hold at every $t\in[T]$.
\begin{align*}
    \OPT_{\mathrm{MSS}}(\sigma)
    &=\min_{p(t)\ne a(t)}
       \sum_{t=1}^T u\bigl(p(t-1),p(t)\bigr),\\
    \OPT\bigl((\rho(a(t)))_{t=1}^T\bigr)
    &=\min_{\exists\, j\in[k]\colon\,p(t)_j=\rho(a(t))_j}
       \sum_{t=1}^T d\bigl(p(t-1),p(t)\bigr).
\end{align*}
Write $\ALG_{A,\mathrm{MSS}}(\sigma)$ for the $u$-cost of the path chosen
by an online MSS algorithm $A$.

\begin{lemma}[Transfer from MSS]
\label{lem:randomized-transfer}
    Every online algorithm for the tuple requests $(\rho(a(t)))_{t=1}^T$
    induces an online MSS algorithm on $\sigma$ with the same configurations.
    For every $\sigma$,
    \begin{equation}
        \OPT\bigl((\rho(a(t)))_{t=1}^T\bigr)
        \le\frac{L}{L-1}\left(\OPT_{\mathrm{MSS}}(\sigma)
            +\frac1L\sum_{t=1}^T u(a(t-1),a(t))\right).
        \label{eq:randomized-transfer}
    \end{equation}
\end{lemma}

\begin{proof}
    On input $a(t)$, simulate the tuple algorithm on $\rho(a(t))$.
    By \Cref{lem:positions}(i), its serving configuration differs from $a(t)$.

    For $T=0$, both sides of \eqref{eq:randomized-transfer} are zero.
    Suppose $T\ge1$ and take an optimal MSS path. In increasing order of $t$, replace $p(t)$
    by $p(t-1)$ whenever $p(t-1)\ne a(t)$. Each replacement is feasible
    and cannot increase the cost, by the triangle inequality. Thus
    $p(t)\ne p(t-1)$ implies $p(t-1)=a(t)$. Since $p(t)\ne a(t)$,
    $\Pos(p(t),a(t))$ serves $\rho(a(t))$ as shown in the proof of
    \Cref{lem:positions}(ii).
    The observation preceding \Cref{lem:positions} and part~(iii) of
    that lemma give, respectively,
    \begin{align*}
        u\bigl(p,\Pos(p,x)\bigr)&\le u(p,x)/L &&(p\ne x),\\
        u\bigl(\Pos(p,x),\Pos(p,y)\bigr)&\le u(x,y)/L &&(p\notin\{x,y\}).
    \end{align*}
    For $t\ge2$ we claim that
    \[
        u\bigl(\Pos(p(t-1),a(t-1)),\Pos(p(t),a(t))\bigr)
        \le\max\{u(p(t-1),p(t)),\,u(a(t-1),a(t))/L\}.
    \]
    If $p(t-1)=p(t)$, this point avoids both exclusions, so the second
    inequality applies. Otherwise $p(t-1)=a(t)$. The first inequality
    bounds the distance from the old serving configuration to $p(t-1)$ by
    $u(a(t),a(t-1))/L$, and the distance from $p(t)$ to the new serving
    configuration by $u(p(t),p(t-1))/L$. The claim follows by the
    ultrametric inequality through $p(t-1)$ and $p(t)$.

    At $t=1$ the tuple path starts at $0$. If $p(1)=0$, its first move
    costs at most $u(0,a(1))/L$ in $u$. If $p(1)\ne0$, then $a(1)=0$,
    and the ultrametric inequality through $p(1)$ bounds the move by
    $u(0,p(1))$. Bounding each maximum by the sum of its two terms,
    summing over $t$, and applying \eqref{eq:line-distances} proves
    \eqref{eq:randomized-transfer}.
\end{proof}

\subsection{A distribution of MSS requests}

We recall the following lemma from \cite{BCR23}.

\begin{lemma}[Bubeck, Coester, and Rabani \cite{{BCR23}}]
\label{lem:randomized-bcr}
    Let $\mathcal C$ be the set of $n\ge2$ leaves of a finite rooted tree
    in which every internal node has two children and all leaves have the
    same depth. Let $L\ge2$ be a power of two. Set $u(x,x)=0$ and, for $x\ne y$,
    \[
        u(x,y)=L^{j-1}
        \quad\text{if the lowest common ancestor of $x,y$ has $2^j$ leaves below it.}
    \]
    A request with label $a(t)\in\mathcal C$ has allowed set
    $\mathcal C\setminus\{a(t)\}$. For each nonsingleton subtree there is
    a finitely supported distribution on finite sequences of labels in that subtree. For any prescribed initial leaf
    $p(0)\in\mathcal C$ the following hold.
    \begin{enumerate}[label=\textup{(\roman*)}]
        \item On a draw $\sigma$ from the root distribution, every
        deterministic online MSS algorithm $A$ satisfies
        \[
            \E\ALG_{A,\mathrm{MSS}}(\sigma)\ge\diam(\mathcal C,u).
        \]
        \item If $\sigma_1,\ldots,\sigma_m$ are independent draws from the
        root distribution, then for all sufficiently large $m$,
        \[
            \E\OPT_{\mathrm{MSS}}(\sigma_1\cdots\sigma_m)
            =O\!\left(\frac{m\,\diam(\mathcal C,u)}{\log n}\right),
        \]
        with an absolute implied constant.
        \item Every sequence in the support at an internal node has the form
        $\sigma_1\sigma_2\sigma_3\sigma_4$. For each $j\in[4]$ there is a
        child of that node such that all labels in $\sigma_j$ belong to that child.
        If the child is a single leaf $x$, then $\sigma_j$ is either empty or $(x)$.
        Otherwise $\sigma_j$ is the concatenation of $L/2$ sequences in the
        support of that child's distribution.
    \end{enumerate}
\end{lemma}

\begin{proof}
    In the binary case of \cite[Section~5.1]{BCR23}, both children are
    retained at every internal node, so the leaf set of the constructed
    subspace is $\mathcal C$. Parts~\textup{(i)} and~\textup{(ii)} are
    \cite[Lemma~18, (8) and~(9)]{BCR23}. For part~\textup{(iii)},
    the construction makes $2\cdot2=4$ child choices. At a node with $2^j$
    leaves, $j\ge2$, the number of samples in each chosen child is
    $L^{j-1}/(2L^{j-2})=L/2$. At $j=1$ each choice gives the empty
    sequence or the one-term sequence consisting of the chosen leaf.
\end{proof}

\begin{lemma}
\label{lem:randomized-mss}
    For every sufficiently large integer $m$ there is a finitely supported
    distribution on $\sigma=(a(1),\ldots,a(T))$ such that every
    deterministic online MSS algorithm $A$ satisfies
    \begin{align}
        \E_\sigma\ALG_{A,\mathrm{MSS}}(\sigma)
        &\ge m\,\diam(\mathcal C,u), \label{eq:randomized-mss-online}\\
        \E_\sigma\OPT_{\mathrm{MSS}}(\sigma)
        &=O\!\left(\frac{m\,\diam(\mathcal C,u)}{\log n}\right).
        \label{eq:randomized-mss-offline}
    \end{align}
    Every $\sigma$ in the support satisfies
    \begin{equation}
        \sum_{t=1}^T u(a(t-1),a(t))
        \le 4m(n-1)\,\diam(\mathcal C,u).
        \label{eq:randomized-mss-variation}
    \end{equation}
\end{lemma}

\begin{proof}
    Read the configuration bits in decreasing order of weight, branching
    on the next bit at each node. For $x\ne y$, their common prefix ends
    just before their highest differing bit. Thus
    \[
        u(x,y)=L^{j-1}
        \quad\Longleftrightarrow\quad
        \text{their lowest common ancestor has $j$ free bits and hence $2^j$ leaves.}
    \]
    The depth is $\log_2 n=N$ and $L=2^{2N}$.
    Take $m$ independent sequences $\sigma_1,\ldots,\sigma_m$ from the root
    distribution of \Cref{lem:randomized-bcr}. Write $|\sigma_j|$ for the
    number of requests in $\sigma_j$ and put
    \[
        \sigma=\sigma_1\cdots\sigma_m=(a(1),\ldots,a(T)),\qquad
        T_0=0,\qquad T_j=\sum_{t=1}^j|\sigma_t|,\qquad T=T_m.
    \]
    This distribution has finite support because each $\sigma_j$ does.

    Let $p(t)$ be the leaf chosen by $A$ at time $t$, with $p(0)=0$.
    Fix the first $j-1$ sequences. The continuation of $A$ is a deterministic
    policy starting at $p(T_{j-1})$, and independence gives
    $\Law(\sigma_j\mid\sigma_1,\ldots,\sigma_{j-1})=\Law(\sigma_j)$.
    Applying \Cref{lem:randomized-bcr}\textup{(i)} at that leaf gives
    \[
        \E\!\left[\sum_{t=T_{j-1}+1}^{T_j}u(p(t-1),p(t))
             \,\middle|\,\sigma_1,\ldots,\sigma_{j-1}\right]
        \ge\diam(\mathcal C,u) \qquad(1\le j\le m).
    \]
    Taking expectations and adding these inequalities proves
    \eqref{eq:randomized-mss-online}. For \eqref{eq:randomized-mss-offline}
    use \Cref{lem:randomized-bcr}\textup{(ii)} with $p(0)=0$. Explicitly,
    \begin{align*}
        \E\ALG_{A,\mathrm{MSS}}(\sigma)
        &=\sum_{j=1}^m\E\!\left[\sum_{t=T_{j-1}+1}^{T_j}
                          u(p(t-1),p(t))\right]
          \ge m\,\diam(\mathcal C,u),\\
        \E\OPT_{\mathrm{MSS}}(\sigma)
        &=\E\OPT_{\mathrm{MSS}}(\sigma_1\cdots\sigma_m)
          =O\!\left(\frac{m\,\diam(\mathcal C,u)}{\log n}\right).
    \end{align*}

    For a sequence of request labels $\sigma=(a(1),\ldots,a(T))$ and a
    leaf $x$, write its total variation from $x$ as
    \[
        \Var_x(\sigma)=\sum_{t=1}^T u(a(t-1),a(t)),\qquad a(0)=x.
    \]
    The empty sequence has variation zero. For any concatenation with the
    cumulative lengths $T_j$ defined above, partitioning this sum gives
    \begin{equation}
        \Var_x(\sigma_1\cdots\sigma_m)
        =\sum_{j=1}^m\sum_{t=T_{j-1}+1}^{T_j}u(a(t-1),a(t))
        =\sum_{j=1}^m\Var_{a(T_{j-1})}(\sigma_j).
        \label{eq:randomized-partition}
    \end{equation}
    We prove that for every subtree with $2^j$ leaves, every leaf $x$
    in that subtree, and every $\sigma$ in the support of its distribution,
    \begin{equation}
        \Var_x(\sigma)\le4(2^j-1)L^{j-1}\qquad (j\ge1).
        \label{eq:randomized-subtree}
    \end{equation}
    For $j=1$, \Cref{lem:randomized-bcr}\textup{(iii)} gives $T\le4$.
    Since $u(a(t-1),a(t))\le1$, we have $\Var_x(\sigma)\le T\le4$.

    For $j\ge2$, write $\sigma=\sigma_1\sigma_2\sigma_3\sigma_4$ as in
    \Cref{lem:randomized-bcr}\textup{(iii)}. Fix any nonempty $\sigma_t$
    and let $y$ be its first label. All $L/2$ constituent sequences of
    $\sigma_t$ belong to the support of one child's distribution.
    That child has $2^{j-1}$ leaves.
    In \eqref{eq:randomized-partition} applied to that concatenation from $y$,
    each starting leaf is either $y$ or an earlier label in that child.
    Hence \eqref{eq:randomized-subtree} at $j-1$ bounds each summand and gives
    \[
        \Var_y(\sigma_t)\le \frac L2\,4(2^{j-1}-1)L^{j-2}.
    \]
    For every $x$ in the parent subtree, the first term of $\Var_x(\sigma_t)$
    is $u(x,y)$ and the first term of $\Var_y(\sigma_t)$ is $u(y,y)=0$. Thus
    \[
        \Var_x(\sigma_t)=u(x,y)+\Var_y(\sigma_t)
        \le L^{j-1}+\frac L2\,4(2^{j-1}-1)L^{j-2}.
    \]
    The upper bound also holds for an empty $\sigma_t$. Applying
    \eqref{eq:randomized-partition} to the four sequences gives
    \[
        \Var_x(\sigma)
        \le 4\left(L^{j-1}+\frac L2\,4(2^{j-1}-1)L^{j-2}\right)
        =4(2^j-1)L^{j-1}.
    \]
    At the root, $2^j=n$ and $L^{j-1}=\diam(\mathcal C,u)$. Applying
    \eqref{eq:randomized-partition} to the $m$ root sequences and using
    \eqref{eq:randomized-subtree} for each starting leaf gives
    \[
        \sum_{t=1}^T u(a(t-1),a(t))
        =\Var_0(\sigma_1\cdots\sigma_m)
        \le 4m(n-1)\,\diam(\mathcal C,u),
    \]
    as required in \eqref{eq:randomized-mss-variation}.
\end{proof}

For these distributions and every deterministic online MSS algorithm $A$,
\eqref{eq:randomized-mss-online} and \eqref{eq:randomized-mss-offline} imply
\[
    \liminf_{m\to\infty}
    \frac{\E\ALG_{A,\mathrm{MSS}}(\sigma)}{\E\OPT_{\mathrm{MSS}}(\sigma)}
    =\Omega(\log n).
\]

\subsection{Proof of the lower bound}

\begin{proof}[Proof of \Cref{thm:randomized-lower-bound}]
    Let $A$ be $c$-competitive against an oblivious adversary in the sense
    of \Cref{def:ratio}. Draw $\sigma$ from \Cref{lem:randomized-mss}
    independently of the random choices of $A$. Fixing those choices gives
    a deterministic algorithm. By \Cref{lem:randomized-transfer}, its
    configurations serve the MSS requests, so \eqref{eq:line-distances}
    and \eqref{eq:randomized-mss-online} give, after averaging,
    \[
        \E\ALG_A\bigl((\rho(a(t)))_{t=1}^T\bigr)
        \ge \frac{L-2}{L-1}\,m\,\diam(\mathcal C,u).
    \]
    By \eqref{eq:randomized-transfer}, \eqref{eq:randomized-mss-offline},
    and \eqref{eq:randomized-mss-variation},
    \[
        \E\OPT\bigl((\rho(a(t)))_{t=1}^T\bigr)
        \le \frac{L}{L-1}\,m\,\diam(\mathcal C,u)
        \left(O\!\left(\frac1{\log n}\right)+\frac{4(n-1)}{L}\right).
    \]
    Average the competitive inequality \eqref{eq:random-competitive} over
    $\sigma$, divide by $m\,\diam(\mathcal C,u)$, and let $m\to\infty$
    with $A$ and the instance fixed. The additive constant vanishes, giving
    \[
        \frac{L-2}{L}
        \le c\left(O\!\left(\frac1{\log n}\right)+\frac{4(n-1)}L\right).
    \]
    Since $L=n^2$ and $n\ge2$, this implies $c=\Omega(\log n)$.
    Finally, $\log_2 n=N\ge\dim(M_k)=|M_{k-1}|=\TWR_{k-1}(2)$.
\end{proof}

\section{Lower Bound for Weighted $k$-Server}
\label{sec:weighted-lower-bound}

The weighted $k$-server problem is the special case of generalized $k$-server in which all servers move in a common metric space $(M,d_M)$, with $d_i=w_i d_M$ for positive weights $w_1,\ldots,w_k$, and requests are restricted to diagonal tuples $(r,\ldots,r)$, where $r\in M$. A weighted request specifies a single location that must be occupied by at least one server. Lower bounds for
the generalized problem clearly do not automatically transfer to the weighted setting. Indeed, the generalized lower-bound construction exploits the freedom to choose different requested locations $r_t(i)$ for different servers, whereas the weighted problem requires all requested coordinates to coincide. In particular, the generalized construction's request map need not produce diagonal requests, so its adversarial sequence is not necessarily feasible in the weighted model. Establishing a lower bound for weighted $k$-server requires a construction that forces costly online movements using
only diagonal requests. The main result of the section is the following.

\begin{theorem}[Deterministic tower lower bound for lines -- weighted case]\label{thm:lb_weighted_line}
For every integer $k\ge3$ and every $\varepsilon>0$, there exist a finite set $M\subset\R$ containing $0$ and weights $1=w_1<w_2<\cdots<w_k$ such that the following holds for weighted $k$-server on the real line $\R$, with movement cost
\[
 d(a,a')=\sum_{i=1}^k w_i|a_i-a_i'|,
\]
and initial configuration $(0,\ldots,0)$. For every deterministic online algorithm $A$, there is an infinite request sequence $\sigma$ with all requests in $M$ and $r_1\ne0$ such that
\[
 \lim_{T\to\infty}\ALG_A(\sigma_T)=\infty, \qquad
 \liminf_{T\to\infty} \frac{\ALG_A(\sigma_T)}{\OPT_{\R}(\sigma_T)}\ge \frac{2\uparrow\uparrow(k-1)}{1+3\varepsilon}.
\]
In particular, no deterministic algorithm is $c$-competitive for any
$c<2\uparrow\uparrow(k-1)/(1+3\varepsilon)$, even with an additive constant.
Both the online algorithm and the offline optimum may move their servers
anywhere on $\R$.
\end{theorem}

\paragraph{Proof roadmap.} We first prove an analogous lower bound on a weighted hypercube (\Cref{lem:wlb-cube-prefix}).
We proceed as follows: in \Cref{sec:wlb-setting} we define the hypercube and its bit scales. In \Cref{sec:weighted-nested-overview} we describe the properties needed to exclude the online servers one by one while preserving candidate requests for the offline comparisons and controlling their movement.
We describe the hierarchical construction in \Cref{sec:wlb-nested}, choosing the next subcube and assigning positions to the comparison servers at each level.
In \Cref{sec:wlb-global} we use this hierarchy to generate a request missed by every online server at each step and to maintain $n=2\uparrow\uparrow(k-1)$ comparison trajectories, each a feasible offline solution for the same sequence.
The cost analysis in \Cref{sec:wlb-cost-analysis} bounds their combined movement by $(1+\delta)$ times the online cost plus a fixed initial cost, for any $0<\delta\le1$. Since the offline optimum costs at most their average, this gives the hypercube lower bound.
Finally, \Cref{sec:wlb-line-embedding} transfers the bound to the real line by embedding the hypercube with distortion arbitrarily close to one.

\subsection{Setting and Preliminary Observations}
\label{sec:wlb-setting}

Fix $k\ge3$. Partition the bit positions into $k$ blocks of lengths
\[
 n_1=0,\qquad n_{i+1}=2^{n_i}\quad 1\le i<k.
\]
Each block will be used in a different level of the construction. The first block is empty because the bottom level of the construction will consist of only two points inherited from the preceding level.
For each $1\le i\le k+1$, let $o_i=\sum_{j<i}n_j$ be the \emph{offset} of block $i$. With this notation, block $i$ consists of the bit positions $o_i+1,\ldots,o_{i+1}$, where the upper endpoint is $o_{i+1}=o_i+n_i$. 
Finally, let the total binary dimension be $D=o_{k+1}=\sum_{i=1}^k n_i$, and let $n=2^{n_k}$. We observe that by definition $n=2\uparrow\uparrow(k-1)$.

Let $U=\{0,1\}^D$, with bit $1$ the lowest and bit $D$ the highest. For an integer \emph{scale ratio} $L\ge3$, to be chosen later, define the weighted Hamming metric
\[
 \dc(p,q)=\sum_{t=1}^D L^{t-1}|p_t-q_t|.
\]
The configuration metric is $d(a,a')=\sum_{i=1}^k w_i\dc(a_i,a_i')$, where the server weights $w_i$ will be chosen separately from the bit scales $L^{t-1}$.

Given two points $p,q\in U$, their \emph{disagreement level} $\ell(p,q)$ is the index of the most significant differing bit, that is
\[
 \ell(p,q)=
 \begin{cases}
 \max\{t:p_t\ne q_t\},&p\ne q,\\
 0,&p=q.
 \end{cases}
\]
Changing a bit dominates the cost of changing all finer bits, as quantified below. All tie-breaking uses the order of strings read as binary integers.
\begin{lemma}[Separated scales]\label{lem:wlb-scales}
Let $\Delta:=(L^D-1)/(L-1)$. The cube has diameter $\Delta$ and the minimum distance between distinct vertices of $U$ is $1$. If $\ell(p,q)=s\ge1$, then $\dc(p,q)\ge L^{s-1}$. For any $s\in[D]$, if $p,q$ agree on all bits $t\ge s$, then
\[
 \dc(p,q)\le\sum_{t=1}^{s-1}L^{t-1}<\frac{L^{s-1}}{L-1}.
\]
\end{lemma}
\begin{proof}
Since $|p_t-q_t|\in\{0,1\}$ for every $t\in[D]$, we have
\[
    d_\square(p,q)\le \sum_{t=1}^{D}L^{t-1}=\frac{L^D-1}{L-1}=\Delta.
\]
Equality is attained when $p=0^D$ and $q=1^D$, proving that
$\operatorname{diam}(U,d_\square)=\Delta$.
Moreover, if $p\neq q$, then $p_t\neq q_t$ for some $t\in[D]$,
and hence $d_\square(p,q)\ge L^{t-1}\ge 1$. This bound is attained by two points differing only in their first
coordinate, so the minimum positive distance is $1$.
Now suppose that $\ell(p,q)=s\ge 1$. By definition, $p_s\neq q_s$, so $|p_s-q_s|=1$. Since every summand in $d_\square(p,q)$ is nonnegative, $d_\square(p,q)\ge L^{s-1}|p_s-q_s|=L^{s-1}$.
Finally, suppose that $p_t=q_t$ for every $t\ge s$.
All corresponding terms in the distance vanish, and therefore
\[
\begin{aligned}
    d_\square(p,q)\le \sum_{t=1}^{s-1}L^{t-1}<\frac{L^{s-1}}{L-1}.
\end{aligned}
\]
The argument also covers $s=1$, in which case the sum is empty
and $d_\square(p,q)=0$.
\end{proof}

An algorithm is \emph{lazy} if it does nothing on an already served request and, on a missed request, moves exactly one server to it. The following reduction lets us analyze lazy algorithms while allowing unrestricted movement in the theorem.
\begin{lemma}[Essentially {\cite[Lemma~1]{Manasse90}}]
\label{lem:lazification}
Let $(U,d_U)$ be a metric space, let $M\subseteq U$, and let $w_1,\ldots,w_k>0$. Suppose all servers start in $M$ and every request belongs to $M$. For every deterministic online algorithm $A$ for weighted $k$-server on $U$, there exists a deterministic lazy algorithm $B$ whose servers remain in $M$ and such that $\operatorname{ALG}_B(\sigma) \le \operatorname{ALG}_A(\sigma)$ for every finite request sequence $\sigma$ in $M$.
\end{lemma}
\begin{proof}
Simulate $A$ virtually, with configuration $a(t)$ after serving request $r_t$, and let $b(t)$ be the configuration of $B$, with $b(0)=a(0)$. If $b(t-1)$ already serves $r_t$, make no move. Otherwise choose the smallest server index $j$ for which $a_j(t)=r_t$, and move only server $j$ of $B$ to $r_t$. Such an index exists because $A$ serves the request. This rule is deterministic and lazy, preserves server labels, and keeps every server of $B$ in $M$.

Write $d_w(a,b):=\sum_{i=1}^k w_i d_U(a_i,b_i)$ and define $\Psi(t):=d_w(b(t),a(t))$. Then
\[
  d_w(b(t-1),b(t))+\Psi(t)=d_w(b(t-1),a(t))\le\Psi(t-1)+d_w(a(t-1),a(t)).
\]
The equality holds because the moved coordinate, if any, is set equal to its virtual counterpart; the inequality is the triangle inequality. Summing over a prefix and using $\Psi(0)=0$ and $\Psi(T)\ge0$ gives $\ALG_B(\sigma_T)\le\ALG_A(\sigma_T)$.
\end{proof}

\subsection{Nested Construction Overview}
\label{sec:weighted-nested-overview}

The construction proceeds from the heaviest server of the current allocation of the online algorithm to the lightest. At each level the set of possible locations considered is reduced in such a way to progressively exclude the positions of the online servers. Simultaneously, the construction assigns positions to each offline comparison's $k$ servers. All comparisons have the same weights and use the same nested sets, but their assigned positions may differ.

For $1\le i\le k-1$, a \emph{level-$i$ game} is a pair $Q_i=(B_i,E_i)$. Here $B_i\subseteq U$ is a full subcube in which blocks $1,\ldots,i$ are free and every bit above $o_{i+1}$ is fixed. Its \emph{zero} $z_i$ is the unique point of $B_i$ whose free bits are all zero. The set $E_i$ consists of \emph{external points} and is such that $E_i\subseteq U\setminus B_i$ and $1\le |E_{i}|\le 2^{n_{i}}$.
We call $B_i\cup E_i$ the \emph{active set} of the game. 

A comparison enters level $i$ with an \emph{incoming anchor} $\alpha_i\in E_i\cup\{z_i\}$, meaning that one of its already assigned (i.e., heavier) servers of index greater than $i$ occupies $\alpha_i$. The set $E_i\cup\{z_i\}$ specifies the allowed anchors (we do not require every allowed anchor to be used by a comparison). For $i\ge2$, the map
\[
 q_{Q_i}:(E_i\cup\{z_i\})\times U\longrightarrow B_i
\]
specifies the position assigned to comparison server $i$: if its incoming anchor is $\alpha_i$ and the actual position of online server $i$ is $y$, then the assigned position is $q_{Q_i}(\alpha_i,y)$. This assignment does not move the heavier comparison server at $\alpha_i$. 

For each fixed game $Q_i$ with $i\ge2$ and each online position $y\in U$, the construction selects a child game $Q_{i-1}=(B_{i-1},E_{i-1})$. The child depends only on $Q_i$ and $y$, and is shared by all comparisons. The child selection and the assignment map must satisfy the following three key properties which we will exploit in the analysis.
\begin{enumerate}
 \item \textbf{Feasibility.}
 The child active set is nested and excludes the current online position:
 \[
  B_{i-1}\cup E_{i-1}\subseteq (B_i\cup E_i)\setminus\{y\}.
 \]
 Moreover, every allowed incoming anchor $\alpha_i$ can be passed to the child: retain it whenever it belongs to $B_{i-1}\cup E_{i-1}$, and otherwise use $q_{Q_i}(\alpha_i,y)$. We require the resulting anchor $\alpha_{i-1}$ to belong to $E_{i-1}\cup\{z_{i-1}\}$. If the old anchor is passed to the next level, its heavier comparison server remains there. Otherwise, comparison server $i$ occupies the new anchor $q_{Q_i}(\alpha_i,y)$. In either case, the child anchor is occupied by a comparison server of index at least $i$.

 \item \textbf{Locality.}
 For a fixed game $Q_i$ and a fixed allowed anchor $\alpha_i$, changes in the online position affect comparison server $i$ only at strictly finer bit scales:
 \[
  \ell\bigl(q_{Q_i}(\alpha_i,y),q_{Q_i}(\alpha_i,y')\bigr)
  <\ell(y,y')\qquad\text{for all distinct }y,y'\in U.
 \]

 \item \textbf{Recursive capacity.}
 The child subcube $B_{i-1}$ has precisely blocks $1,\ldots,i-1$ free, and its external set satisfies
 \[
  E_{i-1}\subseteq U\setminus B_{i-1},\textnormal{ and } 1\le |E_{i-1}|\le 2^{n_{i-1}}=n_i.
 \]
 Hence the child is a valid game of the same form, so the construction can continue recursively.
\end{enumerate}

At level $1$, the empty first block gives $B_1=\{z_1\}$, and the capacity bound forces $E_1=\{e_1\}$ for some $e_1\ne z_1$. A heavier comparison server occupies the incoming anchor in $\{z_1,e_1\}$, and assigning comparison server $1$ to the other point covers the entire terminal active set. The adversary requests a point of this pair different from the online position $a_1$. Nested exclusion ensures that the request also avoids every heavier online server, once the top initialization has excluded $a_k$. That initialization is treated separately, since server $k$ has no heavier server supplying an incoming anchor (see \Cref{sec:toplevelinit}).

\subsection{Nested Construction}
\label{sec:wlb-nested}

Fix a level $2\le i\le k-1$, a game $Q_i=(B_i,E_i)$, and an online position $y\in U$ for server $i$. We construct the child $Q_{i-1}=(B_{i-1},E_{i-1})$ and the comparison position $q_{Q_i}(\alpha_i,y)$ for every allowed anchor $\alpha_i$.

\subsubsection{Building the nested subcubes}

The current subcube $B_i$ is the face selected at the preceding level, or by the top initialization when $i=k-1$. Informally, each subcube is identified by a fixed prefix, which specifies an assignment for blocks $i+1,\ldots,k$. Bits $1,\ldots,o_{i+1}$ are free. The prefix is determined by looking at the high bits of a specific point $z_i$, which we call the zero of $B_i$. 
The \emph{grid} of $B_i$ is
\[
 G_i:=\{g\in B_i:g_t=0\text{ for every }t\le o_i\}.
\]
The grid additionally fixes all bits below block $i$ to zero, leaving precisely bits $o_i+1,\ldots,o_{i+1}$ free. Therefore, $|G_i|=2^{n_i}$. For $y\in B_i$, let $\bar y_i\in G_i$ be obtained by setting bits $1,\ldots,o_i$ of $y$ to zero.

For $t\in[D]$ and $y\in U$, define $F_t(y)$ by flipping bit $t$ of $y$ and resetting every lower bit:
\[
 (F_t(y))_j=
 \begin{cases}
  y_j,&j>t,\\
  1-y_t,&j=t,\\
  0,&j<t.
 \end{cases}
\]
If $y\in B_i$, choose the child subcube on the opposite side of the highest bit of block $i$:
\[
 z_{i-1}=F_{o_{i+1}}(y),\qquad
 B_{i-1}=\{v\in U:v_t=(z_{i-1})_t\text{ for every }t>o_i\}.
\]
If $y\notin B_i$, choose instead the face with block $i$ zero:
\[
 z_{i-1}=z_i,\qquad
 B_{i-1}=\{v\in B_i:v_t=0\text{ for }o_i<t\le o_{i+1}\}.
\]
In either case, $B_{i-1}$ has exactly blocks $1,\ldots,i-1$ free, its zero is $z_{i-1}$, and $B_{i-1}\subseteq B_i\setminus\{y\}$. Indeed, the first rule preserves the fixed bits above $o_{i+1}$ and flips bit $o_{i+1}$ of $y$, while the second stays inside $B_i$, which already excludes $y$. Also,
\begin{equation}\label{eq:wlb-grid-child}
 G_i\cap B_{i-1}=\{z_{i-1}\},
\end{equation}
since a grid point has all bits at most $o_i$ zero and $B_{i-1}$ fixes all higher bits. The external set $E_{i-1}$ will be chosen after specifying the comparison positions.

\subsubsection{Positioning the comparison servers}

For a fixed reference point $g\in U$ and any $y\in U$, define its \emph{truncation relative to $y$} by
\[
 q_g(y):=
 \begin{cases}
  g,&y=g,\\
  F_{\ell(y,g)}(y),&y\ne g.
 \end{cases}
\]
For $y\ne g$, this preserves the bits of $g$ at and above $\ell(y,g)$ and resets all lower bits: $g$ and $y$ agree above their highest disagreement and have opposite bits at that index. For $y=g$, no bits are reset.

\begin{lemma}\label{lem:wlb-truncation}
For every fixed $g\in U$ and all distinct $y,y'\in U$,
\[
 \ell\bigl(q_g(y),q_g(y')\bigr)<\ell(y,y').
\]
\end{lemma}
\begin{proof}
Let $s=\ell(y,y')\ge1$ and fix $t\in\{s,\ldots,D\}$. The inputs $y$ and $y'$ agree on every bit above $t$. If they disagree with $g$ on any such bit, then both truncation indices exceed $t$, so both outputs have bit $t$ equal to zero. Otherwise both truncation indices are at most $t$, so both outputs have bit $t$ equal to $g_t$. This also covers the case of an input equal to $g$. Therefore the outputs agree on every bit of index at least $s$, and their disagreement level is less than $s$.
\end{proof}

Let $\kappa_i:E_i\cup\{z_i\}\to G_i$ assign a fixed reference point in the current grid to each allowed anchor. In particular, given an incoming anchor $\alpha_i$, position comparison server $i$ at
\[
 q_{Q_i}(\alpha_i,y)=
 \begin{cases}
  q_{\kappa_i(\alpha_i)}(y),&y\in B_i,\\
  z_i,&y\notin B_i.
 \end{cases}
\]
Both cases output a point of $G_i$: in the first, truncation preserves the fixed prefix above $o_{i+1}$ and the zero bits below block $i$. 

The map satisfies locality for every fixed $Q_i$ and $\alpha_i$. If $y,y'\in B_i$, apply Lemma~\ref{lem:wlb-truncation} with reference $\kappa_i(\alpha_i)$. If both are outside $B_i$, the outputs coincide. If exactly one lies in $B_i$, the inputs differ in a fixed bit above $o_{i+1}$, so $\ell(y,y')>o_{i+1}$, whereas both outputs lie in $B_i$ and have disagreement level at most $o_{i+1}$.

\subsubsection{Ensuring coverage and transferring anchors}
\label{sec:wlb-child-anchors}

Order $E_i$ and $G_i$ by their binary values, and let $z_i^+\in G_i$ be obtained from $z_i$ by setting bit $o_i+1$ to one. Define the mapping $\kappa_i:E_i\cup\{z_i\}\to G_i$ by
\[
 \kappa_i(\alpha_i)=
 \begin{cases}
  z_i^+,&\alpha_i=z_i,\\
  \text{the $j$-th point of $G_i$},&
  \text{if $\alpha_i$ is the $j$-th point of $E_i$}.
 \end{cases}
\]
The second case is well defined for $1\le j\le |E_i|$ because $|E_i|\le |G_i|$, and distinct external anchors receive distinct targets. For $g\in\kappa_i(E_i)$, let $\kappa_i^{-1}(g)$ denote the unique external anchor mapped to $g$. This inverse is undefined on $G_i\setminus\kappa_i(E_i)$, where no external anchor has been assigned. The target $\kappa_i(z_i)=z_i^+$ may coincide with an external anchor's target. Even in such case, $\kappa_i^{-1}$ refers only to the external anchor, not to $z_i$.

To choose $E_{i-1}$, first observe that for $y\in B_i$,
\begin{equation}\label{eq:wlb-grid-images}
 \{q_g(y):g\in G_i\setminus\{y\}\}
 =\{F_t(y):o_i<t\le o_{i+1}\}\cup
 \begin{cases}
  \{\bar y_i\}&y\notin G_i,\\
  \varnothing&y\in G_i.
 \end{cases}
\end{equation}
Indeed, a target differing from $y$ in block $i$ has highest disagreement at some $o_i<t\le o_{i+1}$ and yields $F_t(y)$. Every such point occurs by taking $g=F_t(y)$. The only grid target agreeing with $y$ throughout block $i$ is $\bar y_i$: it is excluded when $y\in G_i$, and otherwise its truncation is $\bar y_i$ itself. The points $F_t(y)$ are distinct because, for $s>t$, $F_s(y)$ flips bit $s$ while $F_t(y)$ preserves it. The extra point $\bar y_i$, when present, preserves every bit of block $i$ and is distinct from all of them. Of these points, only $F_{o_{i+1}}(y)=z_{i-1}$ belongs to $B_{i-1}$, while the others preserve bit $o_{i+1}$ of $y$.

Define the child external set for every $y\in U$ by
\[
 E_{i-1}=
 \begin{cases}
  \{F_t(y):o_i<t<o_{i+1}\}\cup\{\kappa_i^{-1}(y)\},
     &y\in\kappa_i(E_i),\\
  \{F_t(y):o_i<t<o_{i+1}\}\cup\{\min E_i\},
     &y\in G_i\setminus\kappa_i(E_i),\\
  \{F_t(y):o_i<t<o_{i+1}\}\cup\{\bar y_i\},
     &y\in B_i\setminus G_i,\\
  \{z_i^+\},&y\notin B_i.
 \end{cases}
\]
When $y$ is an external anchor's target, truncation places that comparison's server $i$ at $y$, so the first case retains its heavier anchor at $\kappa_i^{-1}(y)$. The second case uses $\min E_i$ at grid points where the inverse is undefined, ensuring that the child external set remains nonempty.

We first verify the nesting and exclusion required by feasibility, and the recursive capacity bound. Suppose $y\in B_i$. The $n_i-1$ points $F_t(y)$ with $o_i<t<o_{i+1}$ are distinct, lie in $B_i$, and differ from $y$. They preserve bit $o_{i+1}$ of $y$, whereas $B_{i-1}$ fixes the opposite value, so they lie outside $B_{i-1}$. The additional point is either in $E_i$, hence outside $B_i$, or is $\bar y_i\ne y$. In the latter case it preserves every bit of block $i$, so it is outside $B_{i-1}$ and distinct from all these $F_t(y)$. Consequently,
\[
 E_{i-1}\subseteq (B_i\cup E_i)\setminus(B_{i-1}\cup\{y\}),
 \qquad |E_{i-1}|=n_i=2^{n_{i-1}}.
\]
For $i=2$, the set $\{F_t(y):o_i<t<o_{i+1}\}$ is empty, but the additional point still gives $|E_{i-1}|=1$.

If $y\notin B_i$, the point $z_i^+$ belongs to $B_i\setminus B_{i-1}$, since its bit $o_i+1$ is one while block $i$ is zero throughout $B_{i-1}$. Thus the child active set lies inside $B_i$ and excludes $y$, and $|E_{i-1}|=1\le2^{n_{i-1}}$. In both cases, combining these facts with $B_{i-1}\subseteq B_i\setminus\{y\}$ gives
\[
 B_{i-1}\cup E_{i-1}\subseteq (B_i\cup E_i)\setminus\{y\},
\]
which is the nesting and exclusion condition in feasibility. Moreover, $E_{i-1}$ is disjoint from $B_{i-1}$ and has size between $1$ and $2^{n_{i-1}}$. Since $B_{i-1}$ has exactly blocks $1,\ldots,i-1$ free, the child satisfies recursive capacity.

Finally, pass the anchor according to
\begin{equation}\label{eq:wlb-anchor-transfer}
 \alpha_{i-1}=\begin{cases}
  \alpha_i,&\alpha_i\in B_{i-1}\cup E_{i-1},\\
  q_{Q_i}(\alpha_i,y),&\alpha_i\notin B_{i-1}\cup E_{i-1}.
 \end{cases}
\end{equation}
We verify that $\alpha_{i-1}\in E_{i-1}\cup\{z_{i-1}\}$. If $y\notin B_i$, every newly positioned server is at $z_i=z_{i-1}$. No external anchor can be retained, since the child active set lies inside $B_i$, and the zero anchor is already $z_{i-1}$. Suppose now that $y\in B_i$ and write $g=\kappa_i(\alpha_i)$. If $g\ne y$, identity~\eqref{eq:wlb-grid-images} gives $q_{Q_i}(\alpha_i,y)\in E_{i-1}\cup\{z_{i-1}\}$. If $g=y$ and $\alpha_i\in E_i$, then $\alpha_i=\kappa_i^{-1}(y)\in E_{i-1}$ and the old anchor is retained. If $g=y$ and $\alpha_i=z_i$, then $y=z_i^+$ and
\[
 z_i=F_{o_i+1}(z_i^+).
\]
For $n_i=1$, this is $F_{o_{i+1}}(y)=z_{i-1}$. For $n_i>1$, the index $o_i+1$ lies strictly between $o_i$ and $o_{i+1}$, so $z_i=F_{o_i+1}(y)$ belongs to $\{F_t(y):o_i<t<o_{i+1}\}\subseteq E_{i-1}$. Thus the old anchor is allowed at the child level in both cases and is retained.

It remains to check that retaining an anchor never selects a point of $B_{i-1}\setminus\{z_{i-1}\}$. An anchor in $E_i$ lies outside $B_i$, so retention places it in $E_{i-1}$. The only other incoming anchor is $z_i\in G_i$, and~\eqref{eq:wlb-grid-child} forces $z_i=z_{i-1}$ whenever $z_i\in B_{i-1}$. Hence the selected anchor is always allowed and is occupied either by the same heavier server or by server $i$. Therefore, together with locality, this construction verifies all three properties from the overview.

\subsection{Global Construction}
\label{sec:wlb-global}

We now define the request and all comparison configurations from an online configuration $a=(a_1,\ldots,a_k)\in U^k$.

\subsubsection{Top-level initialization}\label{sec:toplevelinit}

At level $k$ there is no heavier comparison server supplying an anchor. Set $B_k=U$ and use its fixed grid
\[
 G_k:=\{x\in U:x_t=0\text{ for every }t\le o_k\}
\]
as the set of comparison labels. Thus only block $k$ varies, and $|G_k|=2^{n_k}=n$. Let $\bar a_k\in G_k$ be obtained from $a_k$ by zeroing bits $1,\ldots,o_k$. Initialize the first game $Q_{k-1}=(B_{k-1},E_{k-1})$ by
\[
 \begin{aligned}
  z_{k-1}&=F_D(a_k),\\
  B_{k-1}&=\{v\in U:v_t=(z_{k-1})_t\text{ for every }t>o_k\},\\
  E_{k-1}&=\{F_t(a_k):o_k<t<D\}\cup
  \begin{cases}
   \{\bar a_k\},&a_k\notin G_k,\\
   \varnothing,&a_k\in G_k.
  \end{cases}
 \end{aligned}
\]
The grid calculation in~\eqref{eq:wlb-grid-images} applies also to $B_k=U$: the highest-bit representative is $z_{k-1}$, and all remaining representatives are precisely the points of $E_{k-1}$. Consequently, $E_{k-1}$ is disjoint from $B_{k-1}$, the active set excludes $a_k$, and
\begin{equation}\label{eq:wlb-top-anchors}
 q_x(a_k)\in E_{k-1}\cup\{z_{k-1}\}
 \qquad\textnormal{for } x\in G_k\setminus\{a_k\}.
\end{equation}
There are $n_k-1$ external points if $a_k\in G_k$, and $n_k$ otherwise. Since $k\ge3$ gives $2\le n_k=2^{n_{k-1}}$, this is a valid level-$(k-1)$ game. The label $x=a_k$, when it belongs to $G_k$, will be handled separately.

\subsubsection{The request map}

Starting from $Q_{k-1}$, descend through $i=k-1,\ldots,2$, applying the local construction to $Q_i$ with online position $y=a_i$ to obtain $Q_{i-1}$. At the terminal level write $B_1=\{z_1\}$ and $E_1=\{e_1\}$, and define
\[
 \rho(a)=
 \begin{cases}
  e_1,&a_1=z_1,\\
  z_1,&a_1\ne z_1.
 \end{cases}
\]
This chooses a point different from $a_1$, including when $a_1$ lies outside the terminal pair. For every $i\ge2$, the selected child active set excludes $a_i$, and all subsequent active sets are contained in it. Hence, for all $i\in [k]$, $\rho(a)\ne a_i$. All choices are fixed functions of the online configuration, so $\rho:U^k\to U$ is a single request map shared by all comparisons. Moreover, $Q_i$ depends only on $a_{i+1},\ldots,a_k$: this holds for $Q_{k-1}$ by initialization, and each descent uses only the parent game and the next online position.

\subsubsection{Constructing the comparisons}

For each label $x\in G_k$, define an associated configuration $\Pos(x,a)=(h_1,\ldots,h_k)\in U^k$. If $x=a_k$, set $ \Pos(x,a)=a$. This is the \emph{copying} case. There is at most one such label, and its associated configuration does not serve $\rho(a)$.

\paragraph{Noncopying reference configurations.}
For $x\ne a_k$, assign positions from server $k$ down to server $1$. First set
$h_k=q_x(a_k)$ and $\alpha_{k-1}=h_k$.
For each $i=k-1,\ldots,2$, set $h_i=q_{Q_i}(\alpha_i,a_i)$ and obtain $\alpha_{i-1}$ from the anchor-transfer rule~\eqref{eq:wlb-anchor-transfer} with $y=a_i$. Finally, set
\begin{equation}\label{eq:wlb-terminal-position}
 h_1=
 \begin{cases}
  e_1,&\alpha_1=z_1,\\
  z_1,&\alpha_1=e_1.
 \end{cases}
\end{equation}
We show that this recursion is well defined and that $\Pos(x,a)$ covers both terminal points. By~\Cref{eq:wlb-top-anchors}, the initial anchor is allowed and is occupied by server $k$. At each subsequent level $i$, the rule~\eqref{eq:wlb-anchor-transfer} ensures that $\alpha_{i-1}\in E_{i-1}\cup\{z_{i-1}\}$ is occupied either by the same heavier server or by server $i$. Already assigned servers do not change position during the descent. Consequently, $\alpha_1\in\{z_1,e_1\}$ is occupied by a server of index greater than $1$, and~\eqref{eq:wlb-terminal-position} places server $1$ at the other point. Thus $\Pos(x,a)$ is well defined and serves $\rho(a)$ whenever $x\ne a_k$.

\paragraph{The online trajectory.}
To obtain serving trajectories also for the copying label, fix a deterministic lazy algorithm $A$ on $U$, as permitted by \Cref{lem:lazification}. Let $A(t)\in U^k$ denote its configuration after serving the $t$-th request, with initial configuration $A(0)=\mathbf{0}:=(0^D,\ldots,0^D)$. At each time $t\ge1$, issue $r_t=\rho\bigl(A(t-1)\bigr)$.
This defines one infinite sequence, since $A$ is deterministic. Every request is missed, so exactly one server moves; denote its index by $j(t)$.

\paragraph{Configuration of offline comparisons.} For every fixed label $x\in G_k$, let $S_x(t)\in U^k$ denote the configuration of the offline comparison labeled $x$ after serving request $r_t$. The sequence $(S_x(t))_{t\ge0}$ specifies a candidate offline solution, whose movement at time $t$ is from $S_x(t-1)$ to $S_x(t)$. Set $S_x(0)=\mathbf{0}$, so every comparison starts at the prescribed initial configuration.
At time $t$, the reference configuration $\Pos(x,A(t-1))$ is computed from the online state before its response. For the copying label $x=A_k(t-1)$, it equals $A(t-1)$ and therefore misses $r_t$. The serving configuration $S_x(t)$ must instead contain $r_t$, so it modifies the copying configuration to ensure this and may use the online response $A(t)$ to do that. Comparison costs are incurred between successive $S_x(t)$, while $\Pos$ supplies reference configurations for bounding those costs.

Formally, at time $t\ge1$ and letting $a=A(t-1)$, $a'=A(t)$, $r=r_t$, and $j=j(t)$, we define
\begin{equation}\label{eq:wlb-serving-comparisons}
 S_x(t)=
 \begin{cases}
  \Pos(x,a),&x\ne a_k,\\
  a',&x=a_k\text{ and }j<k,\\
  (r,a_2,\ldots,a_k),&x=a_k\text{ and }j=k.
 \end{cases}
\end{equation}
The first case serves the request by the preceding argument. In the second, $a'$ contains $r$ because the online algorithm has just served it. In the third, comparison server $1$ occupies $r$. Thus every $S_x$ is a feasible offline trajectory from the common start. For each fixed resulting sequence, these trajectories only witness an upper bound on the offline optimum, so they may be selected using the online responses. The request $r_t=\rho(A(t-1))$, however, is determined before that response and does not depend on the comparisons.

\subsection{Cost Analysis}

Lemma~\ref{lem:wlb-position-locality} shows that, for labels outside the copying case both before and after the move, an online move of server $j$ leaves heavier comparison servers fixed and changes comparison server $j$ only at finer bit scales. We choose $L$ and the weights to bound the cost of this change and of arbitrary movements of lighter servers. Lemma~\ref{lem:wlb-response-cost} includes the copying cases in a bound on the total charge per request. Then, we bound the actual serving trajectories $S_x$, yielding the prefix bound in Lemma~\ref{lem:wlb-cube-prefix}.

\label{sec:wlb-cost-analysis}

\subsubsection{Locality of the comparison configurations}

Let $a$ and $a'$ be the online configurations before and after a move of server $j$. A label $x$ is outside the copying case in both configurations when $x\notin\{a_k,a'_k\}$. For such a label, heavier comparison servers keep their positions, while comparison server $j$ changes only at bit indices below the highest bit changed by the online move. When $j=k$, this last conclusion holds for every label, including those that enter or leave the copying case.

\begin{lemma}\label{lem:wlb-position-locality}
Suppose $a'$ is obtained from $a$ by moving only server $j$ to $r=\rho(a)$, and let $s=\ell(a_j,r)\ge1$. For each $x\in G_k$, write $\Pos(x,a)=(h_1,\ldots,h_k)$ and $\Pos(x,a')=(h'_1,\ldots,h'_k)$. If $x\notin\{a_k,a'_k\}$, then $h_i=h'_i$ for all $i>j$, and $\ell(h_j,h'_j)<s$.
If $j=k$, the inequality $\ell(h_k,h'_k)<s$ holds for every label $x\in G_k$, including those entering or leaving the copying case.
\end{lemma}
\begin{proof}
First, suppose $j<k$ and $x\ne a_k=a'_k$. Write $Q'_i$ and $\alpha'_i$ for the games and anchors constructed at $a'$. Since $a_i=a'_i$ for $i>j$ and $Q_i$ depends only on online positions of index greater than $i$, we have $Q_i=Q'_i$ for $j\le i\le k-1$. Also, it holds $\alpha_{k-1}=\alpha'_{k-1}$ and 
\[
 h_k=q_x(a_k)=q_x(a'_k)=h'_k.
\]
Suppose $k-1\ge i>j$ and $\alpha_i=\alpha'_i$. The equality of $Q_i$, $a_i$, and $\alpha_i$ in the two constructions gives $h_i=h'_i$. Since $Q_{i-1}=Q'_{i-1}$ as well, the anchor-transfer rule~\eqref{eq:wlb-anchor-transfer} makes the same choice and gives $\alpha_{i-1}=\alpha'_{i-1}$. By induction, we have $h_i=h'_i$ for all $i>j$ and $\alpha_j=\alpha'_j$. If $j\ge2$, locality of the fixed map $q_{Q_j}(\alpha_j,\cdot)$ now gives
\[
 \ell(h_j,h'_j)
 =\ell\bigl(q_{Q_j}(\alpha_j,a_j),q_{Q_j}(\alpha_j,r)\bigr)<s.
\]
If $j=1$, the terminal game $Q_1$ and its incoming anchor are unchanged. The terminal assignment therefore gives $h_1=h'_1$, so $\ell(h_1,h'_1)=0<s$.

For $j=k$, the identity $(\Pos(x,a))_k=q_x(a_k)$ holds for every label: in the copying case, $q_x(a_k)=q_x(x)=x=a_k$. The same identity holds at $a'$. \Cref{lem:wlb-truncation}, with fixed reference $x$, gives $\ell(h_k,h'_k)<\ell(a_k,r)=s$. There are no heavier positions to check.
\end{proof}

\subsubsection{Choosing the scale ratio and weights}

Fix $0<\delta\le1$. Choose an integer $L\ge3$ such that $L-1\ge2n/\delta$, and, with $\Delta=(L^D-1)/(L-1)$, set
\begin{equation}\label{eq:wlb-weights}
 w_1=1,\qquad
 w_i=\left\lceil\frac{2n\Delta}{\delta}\sum_{\ell<i}w_\ell\right\rceil
 \quad\forall i\in\{2,\ldots,k\}.
\end{equation}
The weights are strictly increasing because $2n\Delta/\delta>1$. We show below that, if an online move of server $j$ costs $\eta$, changing comparison server $j$ only at finer bit scales costs at most $\delta\eta/(2n)$. Moving all lighter comparison servers between arbitrary cube points costs at most another $\delta\eta/(2n)$.

In the following, all costs use the weighted configuration metric $d$ on $U^k$. Consider a response moving server $j$ from $a_j$ to $r=\rho(a)$, at cost $\eta=w_j\dc(a_j,r)$, and set $s=\ell(a_j,r)$. By Lemma~\ref{lem:wlb-scales}, $\eta\ge w_jL^{s-1}\ge w_j$. Consequently,
\begin{equation}\label{eq:wlb-finer-budget}
 w_j\sum_{t=1}^{s-1}L^{t-1}
 \le\frac{\eta}{L-1}\le\frac{\delta\eta}{2n}.
\end{equation}
The left-hand side bounds the cost of moving comparison server $j$ between any two positions that agree on every bit of index at least $s$. It is zero when $s=1$. The choice of weights also gives
\begin{equation}\label{eq:wlb-lighter-budget}
 \Delta\sum_{i<j}w_i
 \le\frac{\delta w_j}{2n}\le\frac{\delta\eta}{2n}.
\end{equation}
Since the diameter of $U$ is $\Delta$, the left-hand side bounds the total cost of moving all comparison servers with index below $j$ between arbitrary positions in $U$. For $j\ge2$, the first inequality follows from~\eqref{eq:wlb-weights}; for $j=1$, the sum is empty.

\subsubsection{Charging one online response}

For the sequence and trajectories constructed above, define the online cost at time $t$ by
\[
 \eta(t):=d\bigl(A(t-1),A(t)\bigr).
\]
For each label $x\in G_k$, define the auxiliary charge
\[
 e_x(t):=d\bigl(\Pos(x,A(t-1)),S_x(t)\bigr)
          +d\bigl(S_x(t),\Pos(x,A(t))\bigr).
\]
This is the cost of a route from the old reference configuration through the serving configuration to the new reference configuration. We first bound these charges and then relate them to the actual movements of $S_x$.

\begin{lemma}\label{lem:wlb-response-cost}
For every $t\ge1$,
\[
 \sum_{x\in G_k}e_x(t)\le(1+\delta)\eta(t).
\]
\end{lemma}
\begin{proof}
Write $a=A(t-1)$, $a'=A(t)$, $r=r_t$, $j=j(t)$, $\eta=\eta(t)$, and $s=\ell(a_j,r)$. If $x\notin\{a_k,a'_k\}$, then $S_x(t)=\Pos(x,a)$. Write $\Pos(x,a)=(h_1,\ldots,h_k)$ and $\Pos(x,a')=(h'_1,\ldots,h'_k)$. By Lemma~\ref{lem:wlb-position-locality}, $h_i=h'_i$ for $i>j$, while $h_j,h'_j$ agree on all bits of index at least $s$. Splitting the distance into heavier servers, server $j$, and lighter servers gives
\begin{equation}\label{eq:wlb-ordinary-charge}
 \begin{aligned}
 e_x(t)
 &=\sum_{i>j}w_i\dc(h_i,h'_i)+w_j\dc(h_j,h'_j)
   +\sum_{i<j}w_i\dc(h_i,h'_i)\\
 &\le 0+w_j\sum_{t=1}^{s-1}L^{t-1}+\Delta\sum_{i<j}w_i\\
 &\le\frac{\delta\eta}{2n}+\frac{\delta\eta}{2n}
 =\frac{\delta\eta}{n},
 \end{aligned}
\end{equation}
where the last line uses~\eqref{eq:wlb-finer-budget} and~\eqref{eq:wlb-lighter-budget}.

If $j<k$, then $a_k=a'_k$, so the copying label is unchanged. If it exists, its reference configurations are $a$ and $a'$, and its serving configuration is $a'$. Its charge is exactly $\eta$. Every other label satisfies~\eqref{eq:wlb-ordinary-charge}, giving the claimed total bound.

Suppose now that $j=k$. Since $r\ne a_k$, no label remains in the copying case. The only possible exceptions to~\eqref{eq:wlb-ordinary-charge} are the entering label $x=r$, if $r\in G_k$, and the leaving label $x=a_k$, if $a_k\in G_k$. These labels are distinct.

For the entering label, $S_x(t)=\Pos(x,a)$ and $\Pos(x,a')=a'$. By the $j=k$ case of Lemma~\ref{lem:wlb-position-locality}, their server-$k$ positions agree on all bits of index at least $s$. Equation~\eqref{eq:wlb-finer-budget} bounds the cost of changing this position by $\delta\eta/(2n)$, and~\eqref{eq:wlb-lighter-budget} bounds the total cost of changing all other positions by the same amount. Hence $e_x(t)\le\delta\eta/n$.

For the leaving label, $\Pos(x,a)=a$ and $S_x(t)=(r,a_2,\ldots,a_k)$. The first distance in the definition of $e_x(t)$ is
\[
 d\bigl(\Pos(x,a),S_x(t)\bigr)
 =w_1\dc(a_1,r)
 \le\Delta\sum_{i<k}w_i
 \le\frac{\delta\eta}{2n},
\]
by~\eqref{eq:wlb-lighter-budget} with $j=k$. For the second distance, the server-$k$ position in $S_x(t)$ is still $a_k=(\Pos(x,a))_k$. Lemma~\ref{lem:wlb-position-locality} therefore implies that it agrees with $(\Pos(x,a'))_k$ on all bits of index at least $s$. The other $k-1$ positions may change arbitrarily, so
\[
 d\bigl(S_x(t),\Pos(x,a')\bigr)
 \le w_k\sum_{t=1}^{s-1}L^{t-1}+\Delta\sum_{i<k}w_i
 \le\frac{\delta\eta}{n}
\]
by~\eqref{eq:wlb-finer-budget} and~\eqref{eq:wlb-lighter-budget}. Adding the two distances gives $e_x(t)\le3\delta\eta/(2n)$.

Therefore, every label has charge at most $\delta\eta/n$, except possibly one with an additional $\delta\eta/(2n)$. Summing gives
\[
 \sum_{x\in G_k}e_x(t)
 \le\delta\left(1+\frac{1}{2n}\right)\eta
 \le(1+\delta)\eta,
\]
where the last inequality uses $\delta\le1$ and $n\ge4$. The same upper bound applies when either exceptional label is absent from $G_k$.
\end{proof}

\subsubsection{Total cost of the comparisons}

For $T\ge1$, let $\sigma_T=(r_1,\ldots,r_T)$ and define the actual cost of comparison $x$ on this prefix by
\[
 \cost_T(S_x):=\sum_{t=1}^T d\bigl(S_x(t-1),S_x(t)\bigr).
\]
For $t\ge2$, inserting the shared reference configuration $\Pos(x,A(t-1))$ gives
\[
  d\bigl(S_x(t-1),S_x(t)\bigr)
  \le d\bigl(S_x(t-1),\Pos(x,A(t-1))\bigr)+d\bigl(\Pos(x,A(t-1)),S_x(t)\bigr).
\]
For the first move, insert $\Pos(x,A(0))$ between $S_x(0)=\mathbf{0}$ and $S_x(1)$. Summing these triangle inequalities yields
\[
 \begin{aligned}
  \cost_T(S_x)
  &\le d\bigl(\mathbf{0},\Pos(x,A(0))\bigr)
       +\sum_{t=1}^T e_x(t)
       -d\bigl(S_x(T),\Pos(x,A(T))\bigr)\\
  &\le\Delta\sum_{i=1}^k w_i+\sum_{t=1}^T e_x(t).
 \end{aligned}
\]
The subtracted term is the unused final return to the reference configuration. Each initial placement costs at most $\Delta\sum_iw_i$, since every server position lies in $U$. Thus, with the constant $C_0:=n\Delta\sum_{i=1}^k w_i$, Lemma~\ref{lem:wlb-response-cost} gives
\begin{equation}\label{eq:wlb-total-comparison-cost}
 \sum_{x\in G_k}\cost_T(S_x)
 \le C_0+\sum_{t=1}^T\sum_{x\in G_k}e_x(t)
 \le C_0+(1+\delta)\ALG_A(\sigma_T).
\end{equation}
Here $C_0$ is independent of $T$ and of the algorithm. This yields the following intermediate lower bound for the hypercube.

\begin{lemma}\label{lem:wlb-cube-prefix}
Fix $k\ge3$, $0<\delta\le1$, and an integer $L\ge3$ with $L-1\ge2n/\delta$, and choose the weights by~\eqref{eq:wlb-weights}. For every deterministic lazy weighted $k$-server algorithm $A$ on $(U,\dc)$ starting at $\mathbf{0}$, the construction gives one infinite request sequence $\sigma\in U^\N$ with $r_1\ne0^D$ and $n$ feasible offline trajectories $(S_x)_{x\in G_k}$, all starting at $\mathbf{0}$, such that for every $T\ge1$, it holds $\ALG_A(\sigma_T)\ge T$, and
\begin{equation}\label{eq:wlb-cube-prefix-bound}
  n\OPT_U(\sigma_T)\le\sum_{x\in G_k}\cost_T(S_x)\le(1+\delta)\ALG_A(\sigma_T)+C_0,
\end{equation}
where $C_0=n\Delta\sum_{i=1}^k w_i$, and $\OPT_U$ is the offline optimum on the same weighted cube from the same initial configuration. In particular, $\ALG_A(\sigma_T)\to\infty$ as $T\to\infty$.
\end{lemma}
\begin{proof}
The rule $r_t=\rho(A(t-1))$ recursively defines a single infinite sequence because $A$ is deterministic. By construction every request is missed. Since all servers start at $0^D$, this gives $r_1\ne0^D$. Each response moves one server between distinct cube points. Then, their distance is at least $1$, and every server weight is at least $1$. Thus $\eta(t)\ge1$ and $\ALG_A(\sigma_T)\ge T$.

For each fixed $x\in G_k$, the trajectory defined in~\eqref{eq:wlb-serving-comparisons} serves every request and starts at $\mathbf{0}$. Its restriction to the first $T$ requests is therefore a feasible offline solution, so $\OPT_U(\sigma_T)\le\cost_T(S_x)$. Summing over the $n$ labels gives the first comparison-cost inequality in~\eqref{eq:wlb-cube-prefix-bound}; the second follows from~\eqref{eq:wlb-total-comparison-cost}. The same trajectories and constant apply to every prefix.
\end{proof}

\subsection{Embedding into the Line}
\label{sec:wlb-line-embedding}

We interpret each bit string as an integer written in base $L$, using only the digits $0$ and $1$. Bit $t$ then has place value $L^{t-1}$, exactly the cost of changing that bit in the cube metric. On the line, lower-bit differences may cancel part of the highest-bit difference, but their total magnitude is less than $1/(L-1)$ of that highest contribution. Consequently, large $L$ makes the line distances close to the cube distances.

Define a common encoding for all servers by
\begin{equation}\label{eq:wlb-line-encoding}
 \lambda:U\to\R,\qquad
 \lambda(p):=\sum_{t=1}^D L^{t-1}p_t,\qquad M:=\lambda(U).
\end{equation}
The set $M$ is finite and contains $\lambda(0^D)=0$. The server weights remain unchanged.

Let $K_L:=L/(L-2)$, be the distortion factor used throughout the embedding argument.
\begin{lemma}\label{lem:wlb-line-encoding}
For all $p,q\in U$,
\begin{equation}\label{eq:wlb-line-distances}
 \frac{1}{K_L}\dc(p,q)\le |\lambda(p)-\lambda(q)|\le\dc(p,q).
\end{equation}
\end{lemma}
\begin{proof}
The upper bound follows by the triangle inequality. For $p\ne q$, let $s=\ell(p,q)$, $W=L^{s-1}$, and
\[
 R:=\sum_{t<s}L^{t-1}|p_t-q_t|<\frac{W}{L-1}.
\]
Then $\dc(p,q)=W+R$. The highest differing bit contributes magnitude $W$ to $\lambda(p)-\lambda(q)$, while all lower bits can cancel at most $R$. Thus
\[
 \frac{|\lambda(p)-\lambda(q)|}{\dc(p,q)}
 \ge\frac{W-R}{W+R}
 \ge\frac{1-1/(L-1)}{1+1/(L-1)}
 =\frac{L-2}{L}.
\]
The case $p=q$ is immediate.
\end{proof}

Apply $\lambda$ coordinatewise to configurations, writing $\lambda(a)=(\lambda(a_1),\ldots,\lambda(a_k))$. To distinguish the two configuration metrics, write $d_{\R}(b,b'):=\sum_{i=1}^k w_i|b_i-b'_i|$ for the line cost and retain $d$ for the cube cost. Multiplying the bounds of Lemma~\ref{lem:wlb-line-encoding} by the server weights and summing gives
\begin{equation}\label{eq:wlb-configuration-transfer}
 d_{\R}\bigl(\lambda(a),\lambda(a')\bigr)
 \le d(a,a')
 \le K_L\,d_{\R}\bigl(\lambda(a),\lambda(a')\bigr).
\end{equation}
The positive lower bound in~\eqref{eq:wlb-line-distances} ensures that distinct cube points have distinct images. Thus $\lambda^{-1}$ is well defined on $M$, and $a_i=r$ if and only if $\lambda(a_i)=\lambda(r)$. A cube configuration therefore serves $r$ exactly when its encoding serves the single line request $\lambda(r)$. The common zero start is also preserved. Therefore, we conclude by proving the main result of the section.

\begin{proof}[Proof of Theorem~\ref{thm:lb_weighted_line}]
Fix $k\ge3$ and $\varepsilon>0$. Set
\[
 \delta:=\min\{\varepsilon,1\},\qquad
 L:=1+\left\lceil\frac{2n}{\delta}\right\rceil,
\]
choose the weights from~\eqref{eq:wlb-weights}, and let $M$ be given by~\eqref{eq:wlb-line-encoding}. These parameters satisfy all requirements of the cube construction. Since $n\ge4$ and $\delta\le1$, we also have $L-2\ge2/\delta$, so
\begin{equation}\label{eq:wlb-line-factor}
 K_L(1+\delta)
 \le(1+\delta)^2
 \le1+3\delta
 \le1+3\varepsilon.
\end{equation}

Let $A$ be any deterministic online algorithm whose servers may move anywhere on $\R$. By Lemma~\ref{lem:lazification}, it has a deterministic lazy simulation $B$ that stays in $M^k$ on requests in $M$ and costs no more than $A$ on any prefix. Define a cube algorithm $\widetilde B$ by encoding each cube request with $\lambda$, running $B$, and decoding its configuration coordinatewise with $\lambda^{-1}$. This algorithm is deterministic and lazy, serves every cube request, and starts at $\mathbf{0}$.

Applying \Cref{lem:wlb-cube-prefix} to $\widetilde B$ gives one infinite cube sequence $\widetilde\sigma$, with first request different from $0^D$, such that for every $T\ge1$,
\[
 \ALG_{\widetilde B}(\widetilde\sigma_T)\ge T,
 \qquad
 n\OPT_U(\widetilde\sigma_T)
 \le(1+\delta)\ALG_{\widetilde B}(\widetilde\sigma_T)+C_0.
\]
Let $\sigma$ be its pointwise encoding, so every request lies in $M$ and $r_1\ne0$. By~\eqref{eq:wlb-configuration-transfer} and the lazy simulation bound,
\[
 \ALG_{\widetilde B}(\widetilde\sigma_T)
 \le K_L\ALG_B(\sigma_T)
 \le K_L\ALG_A(\sigma_T).
\]
Encoding any feasible offline cube trajectory produces a serving trajectory in $M$ from the same start, with no greater cost. It is also feasible when movement anywhere on $\R$ is allowed. Therefore
\[
 \OPT_{\R}(\sigma_T)\le\OPT_U(\widetilde\sigma_T).
\]
Combining these inequalities with~\eqref{eq:wlb-line-factor} yields
\begin{equation}\label{eq:wlb-line-prefix-bound}
 \ALG_A(\sigma_T)\ge\frac{T}{K_L},\qquad
 n\OPT_{\R}(\sigma_T)
 \le(1+3\varepsilon)\ALG_A(\sigma_T)+C_0.
\end{equation}
Since $K_L$ is fixed and positive, the bound $\ALG_A(\sigma_T)\ge T/K_L$ implies $\ALG_A(\sigma_T)\to\infty$ as $T\to\infty$. Moreover, serving the first nonzero request from the all-zero start costs at least $\min_iw_i|r_1|=|r_1|>0$, even on $\R$, so every ratio below is well defined. The prefix bound gives
\[
 \frac{\ALG_A(\sigma_T)}{\OPT_{\R}(\sigma_T)}
 \ge\frac{n}{1+3\varepsilon+C_0/\ALG_A(\sigma_T)}.
\]
Taking the lower limit as $T\to\infty$ proves the claimed ratio, since $n=2\uparrow\uparrow(k-1)$.

Finally, suppose $A$ were $c$-competitive for some $0\le c<n/(1+3\varepsilon)$, with a finite additive constant $\beta$ independent of $T$. Combining $\ALG_A(\sigma_T)\le c\OPT_{\R}(\sigma_T)+\beta$ with~\eqref{eq:wlb-line-prefix-bound} would give
\[
 \left(1-\frac{c(1+3\varepsilon)}{n}\right)\ALG_A(\sigma_T)
 \le\beta+\frac{cC_0}{n}.
\]
Because $c<n/(1+3\varepsilon)$, the coefficient on the left is positive. The left-hand side therefore tends to infinity with $T$, whereas the right-hand side is a fixed finite constant, which gives a contradiction. The finite request set and weights were chosen using only $k$ and $\varepsilon$, before $A$ was fixed, while both $A$ and the offline optimum were allowed unrestricted movement throughout. Therefore, this concludes the proof.
\end{proof}

\end{document}